\documentclass[11pt,a4paper]{article}
\ifdefined\pdfoutput\pdfoutput=1\fi
\makeatletter
\IfFileExists{jheppub.sty}{%
  \usepackage{jheppub}%
}{%
\usepackage[a4paper,width=15.1cm,height=22.6cm,top=3.2cm,left=2.95cm]{geometry}%
  \usepackage{amsmath,amssymb,graphicx}%
  \usepackage{xcolor}%
  \usepackage[colorlinks=true,urlcolor=blue!55!black,anchorcolor=blue!55!black,citecolor=blue!55!black,filecolor=blue!55!black,linkcolor=blue!55!black,menucolor=blue!55!black,linktocpage=true]{hyperref}%
  \numberwithin{equation}{section}%
  \gdef\@jhep@author{}%
  \gdef\@jhep@affil{}%
  \gdef\@jhep@email{}%
  \gdef\@jhep@abstract{}%
  \gdef\@jhep@keywords{}%
  \gdef\@jhep@arxiv{}%
  \renewcommand{\author}[2][]{\g@addto@macro\@jhep@author{##2\if\relax\detokenize{##1}\relax\else\textsuperscript{##1}\fi\par}}%
  \newcommand{\affiliation}[2][]{\g@addto@macro\@jhep@affil{\if\relax\detokenize{##1}\relax\else\textsuperscript{##1}\fi ##2\par}}%
  \newcommand{\emailAdd}[1]{\g@addto@macro\@jhep@email{\textit{E-mail:} \href{mailto:##1}{\texttt{##1}}\par}}%
  \renewcommand{\abstract}[1]{\gdef\@jhep@abstract{##1}}%
  \newcommand{\keywords}[1]{\gdef\@jhep@keywords{##1}}%
  \newcommand{\arxivnumber}[1]{\gdef\@jhep@arxiv{##1}}%
  \newcommand{\acknowledgments}{\section*{Acknowledgments}}%
  \renewcommand{\maketitle}{%
    \thispagestyle{empty}%
    \noindent\rule{\textwidth}{1.2pt}\par
    \vspace{1.2em}%
    {\raggedright\LARGE\bfseries \@title\par}%
    \vspace{1.2em}%
    {\raggedright\large\bfseries \@jhep@author\par}%
    \vspace{0.5em}%
    {\raggedright\normalsize\itshape \@jhep@affil\par}%
    \vspace{0.5em}%
    {\raggedright\small \@jhep@email\par}%
    \vspace{1.5em}%
    \noindent\textsc{Abstract:} \@jhep@abstract\par
    \vspace{1.0em}%
    \ifx\@jhep@keywords\@empty\else
      \noindent\textsc{Keywords:} \@jhep@keywords\par
      \vspace{0.6em}%
    \fi
    \ifx\@jhep@arxiv\@empty\else
      \noindent\textsc{ArXiv ePrint:} \href{https://arxiv.org/abs/\@jhep@arxiv}{\@jhep@arxiv}\par
      \vspace{0.6em}%
    \fi
    \vspace{0.8em}%
    \noindent\rule{\textwidth}{0.6pt}\par
    \tableofcontents
    \vspace{1.2em}%
    \noindent\rule{\textwidth}{0.6pt}\par
    \newpage
  }%
}

\makeatother
\usepackage{orcidlink}

\usepackage{amsthm,mathtools,booktabs}
\usepackage{tikz}
\usepackage{microtype}
\usepackage{comment}

\theoremstyle{plain}

\theoremstyle{definition}

\theoremstyle{remark}

\begin{document}
\title{
Multipartite entanglement in holographic quenches:\\
formation, saturation and history dependence}
\author{Yan Liu$^{a}$, }
\emailAdd{yanliu@buaa.edu.cn}

\author{Ya-Wen Sun$^{b}$, }
\emailAdd{yawen.sun@ucas.ac.cn}

\author{Ren-Jie Ying$^{c}$, and }
\emailAdd{2400018511@stu.pku.edu.cn}

\author{Jun-Yuan Zeng$^{b}$}
\emailAdd{zengjunyuan2025@mails.ucas.ac.cn}

\affiliation{
\vspace{0.25cm}
$^a$Department of Space Science,  
and Peng Huanwu Collaborative Center for Research and Education, Beihang University, Beijing 100191, China}

\affiliation{$^b$School of Physical Sciences, University of Chinese Academy of Sciences, Beijing 100190, China}

\affiliation{$^c$Peking University, Beijing 100871, China}

\abstract{
We study the dynamics of multipartite entanglement following global quenches in a holographic CFT on a spatial circle, described by one-sided AdS$_3$–Vaidya collapse. For an instantaneous quench, both genuine multi-entropy (GM) and the Markov gap initially grow as $t^4$, in contrast to the $t^2$ growth of ordinary entanglement entropy. Depending on the partition geometry, both quantities can continue to evolve after all ordinary entanglement entropies have saturated. For an equal tripartition in the large-system limit at fixed final temperature, GM develops an extensive contribution only after ordinary entropy saturation, and its saturation time is asymptotically at least $3/2$ times that of ordinary entanglement entropy. For short finite-duration quenches with the same final energy, we further show that GM can distinguish different energy-injection histories even after all ordinary entanglement entropies have saturated at history-independent values. Nevertheless, within the symmetric radial regime, the full time evolution of GM on this plateau encodes only two independent nonlinear functionals of the injection history. Our results reveal distinct time scales for the formation of bipartite and multipartite entanglement and establish both the sensitivity and the limitations of multipartite entanglement as a probe of nonequilibrium dynamics.
}

\setlength{\parskip}{-0.08pt}
\maketitle

\setlength{\parskip}{5pt}

\addtocontents{toc}{\protect\setcounter{tocdepth}{2}}

\section{Introduction}
\label{sec:intro}

Understanding how an isolated quantum many-body system equilibrates is a fundamental question in many areas of physics~\cite{GogolinEisert}. Entanglement entropy provides a useful tool to track this process. Following a global quench, the entanglement entropies of subsystems typically grow and eventually saturate, reflecting the redistribution of quantum information throughout the system~\cite{Calabrese:2005in,CCQuenches}. However, entanglement entropy characterizes the entanglement across a bipartition. Even complete knowledge of the entanglement entropies of all unions of a given set of subsystems does not, in general, determine their multipartite entanglement structure~\cite{BennettMultipartite,Gadde,JiangLiuGHZ,AnegawaIizukaTwist}. This 
raises a fundamental question: how does the multipartite structure of entanglement evolve throughout the thermalization process, beyond what can be captured by bipartite entanglement entropies?

Holography provides a geometric framework for investigating entanglement dynamics in strongly coupled quantum systems~\cite{RT, HRT}.  A particularly useful model is the AdS--Vaidya geometry, which describes the formation of a black hole following the homogeneous injection of energy into the boundary system~\cite{BhattacharyyaMinwalla,BalasubramanianThermalization}. The evolution of holographic entanglement entropy following a  global quench has been extensively studied~\cite{Abajo-Arrastia:2010ajo,LiuSuh,HubenyMaxfield}. At early times the entropy grows quadratically, with a coefficient determined  by the injected energy density~\cite{LiuSuh,HubenyRangamaniTonni}. For sufficiently large subsystems, this is followed by a regime of linear growth after local equilibration~\cite{HartmanMaldacena}, described by the entanglement-tsunami picture, in which entanglement spreads inward from the boundary of a subsystem~\cite{Liu:2013iza,LiuSuh}. The entropy eventually saturates at a time determined by the size and geometry of the subsystem~\cite{Ziogas,MezeiSpreading}. These results, together with the quasiparticle picture in one-dimensional systems~\cite{Calabrese:2005in,AlbaCalabrese}, establish a close connection between the spatial propagation of entanglement and its equilibration time. Whether the saturation of genuine multipartite entanglement (GM) follows the same dynamical picture, however, remains much less understood.

Several information-theoretic quantities have been developed to probe entanglement structures beyond ordinary bipartite entropies~\cite{BalasubramanianSignals,AkersRath,ChuQiZhou}. In this work, we focus primarily on the GM, which is constructed from multi-entropy~\cite{Gadde} by subtracting appropriate fewer-party contributions~\cite{IizukaNishida,IizukaLinNishida,GaddeSignals}. We also consider the Markov gap, defined as the difference between the reflected entropy~\cite{DuttaFaulkner} and the mutual information~\cite{ZouTripartite,HaydenParrikarSorce}. In static holographic geometries, these quantities are associated with multipartite minimal networks~\cite{Gadde,IizukaNishida} and entanglement wedge cross sections (EWCS), respectively~\cite{TakayanagiUmemoto,NguyenEoP,DuttaFaulkner,WenBPE}. These distinct geometric constructions provide complementary probes of quantum entanglement beyond the information contained in ordinary extremal surfaces~\cite{JuLiuSunIR,ChenJiJuLiSun}. 

Multipartite entanglement dynamics following holographic quenches have been investigated using entropy combinations~\cite{AllaisTonni,BalasubramanianMutualTripartite,AlishahihaNPartite}, entanglement wedge cross-sections~\cite{EWQuench,KudlerFlamKusukiRyu,MoosaReflected}, and, more recently, entanglement membrane theory~\cite{MezeiMembrane,JiangMezeiVirrueta,BalasubramanianMembraneDynamics}. In planar AdS$_3$--Vaidya, \cite{Ju} found that multipartite correlations exhibit a rich dependence on the spatial arrangement and number of subsystems, with different entanglement observables displaying qualitatively different relaxation behaviors. Related differences have also been observed in holographic local quenches~\cite{KusukiTamaoka,FujikiTasuki}. More recently, in the two-sided BTZ geometry, genuine multi-entropy has been shown to continue growing after all ordinary entanglement entropies of a prescribed tripartition have saturated, probing the continued growth of the Einstein--Rosen bridge~\cite{AnegawaBridge, Anegawa:2026jrw}. A separation between bipartite entropy equilibration and multipartite dynamics has also been observed in quantum many-body systems~\cite{LiuSunYingZeng}.

These developments motivate us to investigate how multipartite entanglement is formed during the relaxation of a single quantum many-body system. In particular, can genuine multipartite entanglement continue to develop after all bipartite entanglement entropies of a given partition have saturated? Furthermore, if multipartite entanglement remains dynamical after ordinary entropy saturation, can it retain information about the nonequilibrium process that is no longer accessible through bipartite entropies?

To address these questions, we consider global AdS$_3$--Vaidya collapse, which describes a homogeneous quench of a CFT vacuum on a spatial circle through the formation of a one-sided BTZ black hole~\cite{Anous}. The compact spatial geometry and the purity of the full boundary state play essential roles in our analysis. In the planar boundary considered in \cite{Ju}, two adjacent finite intervals are complemented by an infinitely large region, whose entanglement entropy saturates on the time scale set by the combined length of the two finite intervals. For the adjacent tripartition considered there, GM reaches its final value earlier than the time at which the last of the ordinary entanglement entropy saturates. On a circle, however, the entire system can be divided into finite intervals. When each of the three intervals is shorter than half the circumference, global purity implies that the entropy of any two intervals is equal to that of the remaining single interval. The saturation of all ordinary entanglement entropies is thus controlled by the sizes of the individual intervals. This raises the possibility that the multipartite network continues to evolve even after all these entropies have saturated. 

Using the covariant maximin prescriptions specified in Sec.~\ref{sec:thin-shell}, we study GM for three and four parties and the Markov gap. For an instantaneous quench and an equal tripartition of the circle, the increases in GM and ordinary entanglement entropy initially scale as $t^4$ and $t^2$, respectively. Both GM and the Markov gap can continue to evolve after all ordinary entanglement entropies have saturated. In the large-system limit at fixed final temperature and subsystem fractions, GM remains subextensive until ordinary entropy saturation and acquires an extensive contribution afterwards, with its saturation time asymptotically at least $3/2$ times that of ordinary entanglement entropy. This separation arises because the Steiner tree and the entanglement wedge cross section can still probe the collapse history after ordinary HRT geodesics have entered the final BTZ exterior. The resulting multipartite entanglement dynamics depends crucially on the relative sizes of the subsystems, which can determine whether multipartite entanglement continues to evolve after ordinary entanglement entropy has saturated.

For short finite-duration quenches, the delayed multipartite dynamics persists. GM can distinguish different energy-injection histories after all ordinary entanglement entropies have reached identical values, even when the temporal moments of the energy flux agree up to any prescribed finite order. Nevertheless, for an equal tripartition within the regime where the symmetric Steiner tree is optimal, the entire GM time evolution encodes only two independent combinations of the injection history, recoverable from two exact observations. These two combinations, however, are insufficient to uniquely reconstruct the full energy-injection history. Our results thus reveal both the sensitivity of multipartite entanglement to the fine temporal structure of nonequilibrium evolution and the limitations of reconstructing its history from multipartite entanglement.

This paper is organized as follows. In Sec.~\ref{sec:setup}, we introduce the global AdS$_3$--Vaidya geometry and describe instantaneous and finite-duration quenches modeled by thin- and smooth-shell collapse, respectively. In Sec.~\ref{sec:thin-shell}, we study ordinary entanglement entropy, genuine multi-entropy and the Markov gap in the thin-shell geometry, focusing on their growth, saturation and dependence on the system size and partition configuration. In Sec.~\ref{sec:histories}, we investigate the geometric origin of multipartite memory in finite-duration collapse, the sensitivity of GM to the energy-injection history, and the encoding and reconstruction of the retained history information. We conclude in Sec.~\ref{sec:discussion}. The calculation details are collected in Apps. \ref{app:geometric-control}-\ref{app:relative-cuts}.

\section{Holographic setup}
\label{sec:setup}

In this section, we introduce the holographic setup for studying multipartite entanglement dynamics and its sensitivity to gravitational collapse histories. We first introduce the global AdS$_3$--Vaidya geometry, whose compact spatial boundary allows us to partition the entire system into finite subsystems. We then consider two types of quenches with the same initial state and final black-hole mass: the thin-shell quench provides a tractable setting for investigating the formation and saturation of multipartite entanglement, while the smooth-shell quench enables us to investigate what information about the collapse history can be extracted from multipartite entanglement.

\subsection{AdS$_3$--Vaidya geometry}
\label{sec:geometry}

A widely studied model of holographic thermalization is a global quench in which energy is injected homogeneously into the boundary field theory. In the bulk, the quench is described by the collapse of infalling matter that forms an asymptotically AdS black hole. The AdS--Vaidya geometry provides a particularly simple realization of this process and has been extensively used to study the evolution of entanglement and other nonlocal observables~\cite{BalasubramanianThermalization,AparicioLopez,HubenyMaxfield}.
In the planar case of~\cite{Ju}, the dual field theory lives on an infinite line. With the AdS radius set to one, the metric in ingoing Eddington--Finkelstein coordinates is
\begin{equation}
 ds_{\rm p}^2=-f_{\rm p}(v,r)\,dv^2+2\,dv\,dr+r^2dx_{\rm p}^2,
 \qquad f_{\rm p}(v,r)=r^2-M_{\rm p}(v),
 \qquad x_{\rm p}\in\mathbb R .
 \label{eq:planar-vaidya}
\end{equation}
The mass function $M_{\rm p}(v)$ interpolates between zero in the Poincar\'e AdS vacuum and a positive constant in the final planar BTZ geometry.

\begin{figure}[htbp]
    \centering
    \includegraphics[width=0.55\textwidth]{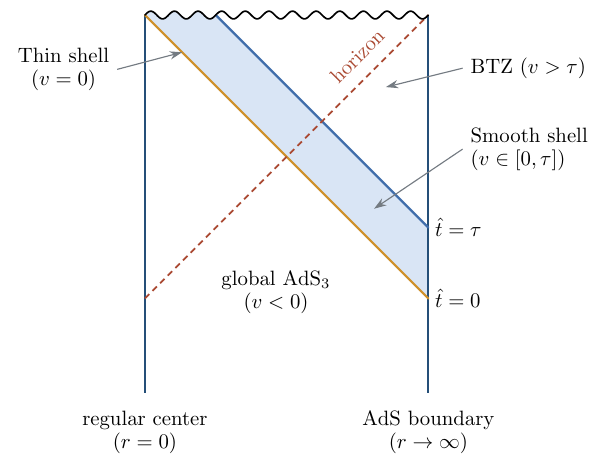}
    \caption{Schematic Penrose diagram of one-sided global AdS$_3$--Vaidya collapse from the initial global AdS$_3$ vacuum to a BTZ black hole. The blue shaded region represents the smooth shell, with energy injection supported on $v\in[0,\tau]$, separating the initial vacuum ($v<0$) from the final BTZ geometry ($v>\tau$). In the thin-shell limit $\tau\to0$, the injection layer reduces to the ingoing null shell at $v=0$ (orange line). The red dashed line denotes the event horizon, which extends into the pre-collapse AdS region.}
    \label{fig:global_vaidya}
\end{figure}

\begin{figure}[h!]
 \centering
\includegraphics[width=.98\linewidth,height=.23\textheight,keepaspectratio]{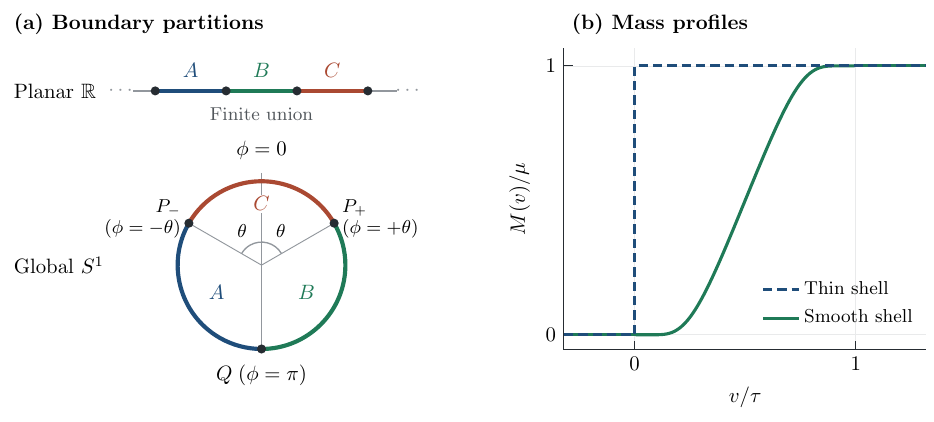}
 \caption{Spatial partitions in planar and global AdS$_3$--Vaidya and the two reference quench protocols. (a) In the planar case the intervals leave an exterior region, whereas the three arcs on the circle cover the entire system. (b) The thin and smooth shells inject the same total energy into the global geometry, with the normalized mass profiles given in \eqref{eq:profile}.}
 \label{fig:quench-protocols}
\end{figure}

In this work we mainly consider the global AdS$_3$--Vaidya geometry~\cite{HusainRadiation,HubenyMaxfield,Ziogas}, whose causal structure in the thin-shell limit is illustrated in Fig.~\ref{fig:global_vaidya}.
\begin{equation}
 ds^2=-f(v,r)\,dv^2+2\,dv\,dr+r^2d\phi^2,
 \qquad f(v,r)=1+r^2-M(v),\qquad \phi\sim\phi+2\pi.
 \label{eq:metric}
\end{equation}
An important feature of the global geometry is that the boundary spatial slice is a circle, allowing the entire system to be partitioned into a finite number of finite intervals, as illustrated in Fig.~\ref{fig:quench-protocols}(a). For a tripartition in which each interval is shorter than half the circumference, global purity implies that the saturation of all ordinary entanglement entropies is controlled by the sizes of the individual intervals. The multipartite network, however, connects the interfaces across the entire circle and may therefore continue to evolve after all ordinary entropies have saturated. 

The ingoing coordinate $v$ coincides at the boundary with the time $\hat t$ on a circle of \emph{unit} radius. The initial state is the global AdS vacuum with $M=0$, and $r=0$ is a regular center. After the injection, the mass function becomes $M=\mu=1+a^2$, where $a>0$ is the horizon radius of the final BTZ exterior~\cite{BTZOriginal}. Thus the initial and final blackening factors are $1+r^2$ and $f_{\rm B}(r)=r^2-a^2$, respectively. We will also vary the physical radius $R$ of the boundary circle at fixed final temperature. Choosing the boundary metric $-dt^2+R^2d\phi^2$, the physical time and the temperature of the final BTZ geometry are
\begin{equation}
 t=R\hat t,\qquad T_f=\frac{a}{2\pi R}.
 \label{eq:boundary-scale}
\end{equation}
Thus $a=2\pi R T_f=(2\pi R)/\ell_{\rm th}$ measures the circumference of the system in units of the thermal length $\ell_{\rm th} = T_f^{-1}$.

We emphasize that the Vaidya geometry here \eqref{eq:metric}  describes a Lorentzian collapse process at fixed total energy after the quench, rather than a system in canonical equilibrium with a heat bath. Although global AdS$_3$ exhibits a Hawking--Page transition~\cite{HawkingPage} at $a=1$, where the dominant Euclidean saddle changes from thermal AdS to BTZ~\cite{MaloneyWitten,HKS}, this transition does not restrict the existence of the Lorentzian collapse solution. The final nonrotating BTZ geometry exists for any $a>0$ and has positive specific heat. For $a<1$, it is a subdominant saddle in the canonical ensemble, but remains a valid classical solution describing the final geometry of the fixed-energy quench. In the large-system limit at fixed $T_f$, one has $a=2\pi R T_f\to\infty$, and the BTZ saddle becomes thermodynamically dominant.

\subsection{Energy-injection protocols: thin- and smooth-shell quenches}
\label{sec:protocols}

With the initial AdS vacuum and the final BTZ geometry fixed, we now turn to the collapse process itself. Our aim is to understand how multipartite entanglement evolves during gravitational collapse and what information it encodes about the temporal distribution of energy injection. To this end, we consider two types of quenches: {\em an instantaneous quench} described by a thin shell and {\em a finite-duration quench} described by a smooth shell, as illustrated in Fig.~\ref{fig:quench-protocols}(b). Both quenches start from the same initial state and lead to the same final black-hole mass. The corresponding mass functions are
\begin{equation}
 M_0(v)=\mu\Theta(v),\qquad M_\tau(v)=\mu F(v/\tau),
 \qquad \mu=1+a^2,
 \label{eq:profile}
\end{equation}
where $\tau$ is the injection duration in unit-cylinder time and $\Theta$ is the Heaviside function. For the smooth-shell geometry, we consider a class of smooth interpolation functions $F\in C^\infty(\mathbb{R})$ satisfying
\begin{equation}
 F(y)=0\quad (y\leq0),\qquad
 F(y)=1\quad (y\geq1),\qquad
 F'(y)>0\quad (0<y<1).
 \label{eq:profile-conditions}
\end{equation}
In the thin-shell geometry, the energy is carried by a single ingoing null shell at $v=0$. In the smooth-shell geometry, it is distributed over a family of ingoing null rays between $v=0$ and $v=\tau$. Since the bulk stress tensor has the component $T_{vv}=M'(v)/(16\pi G_N r)$, the null energy condition (NEC) requires $M'(v)\geq0$~\cite{HRT,Abajo-Arrastia:2010ajo}, which is satisfied by both types of energy injection. At fixed $a$ and $R$, the two types of quenches inject the same amount of energy and lead to the same final BTZ exterior, even though their intermediate geometries differ.

We first study entanglement dynamics in the thin-shell geometry in Sec.~\ref{sec:thin-shell}, and then investigate the sensitivity of multipartite entanglement to the energy-injection history in the smooth-shell geometry in Sec.~\ref{sec:histories}.

\section{Multipartite entanglement in thin-shell collapse}
\label{sec:thin-shell}

In this section, we investigate the formation and equilibration of multipartite entanglement following an instantaneous quench in a system on a spatial circle. We focus on its early-time growth, its dependence on the system size and partition configuration, and its saturation time relative to that of ordinary entanglement entropy.

\subsection{Ordinary entanglement entropy}
\label{sec:ordinary-plateau}

We first recall the evolution of ordinary entanglement entropy, which will serve as the basis for our analysis of multipartite entanglement. According to the HRT prescription~\cite{HRT,DongLewkowyczRangamani}, the entanglement entropy of a boundary interval is given by the length of the corresponding spacelike extremal geodesic divided by $4G_N$. In a thin-shell quench, the geodesic initially probes the vacuum geometry. As the boundary time increases, a growing part of the geodesic lies in the black-hole region. Once the relevant geodesic lies entirely in the final BTZ exterior, its length can take the stationary BTZ value. In planar AdS$_3$--Vaidya, an interval of physical width $W$ reaches this value at $t=W/2$~\cite{LiuSuh}. The entropies of two adjacent intervals may consequently have saturated while the entropy of their union is still increasing.

For the one-sided collapse considered here, we take the state on the full boundary circle to be pure and impose the corresponding disk homology condition. A boundary interval and its complement therefore share the same HRT geodesic, although their entanglement wedges lie on opposite sides of this geodesic~\cite{HeadrickCausality}. We take the three regions $A,B,C$ to be adjacent arcs covering the entire circle. Unless otherwise stated, the arcs have equal angular width $2\theta$, with $\theta=\pi/3$. We centre $C$ at $\phi=0$, denote its two endpoints by $P_\pm$ at $\phi=\pm\theta$, and denote the interface between $A$ and $B$ by $Q$ at $\phi=\pi$, as illustrated in Fig.~\ref{fig:quench-protocols}(a). The physical half-length of each arc is $\ell=R\theta$. Eq.~\eqref{eq:boundary-scale} then gives $a=6T_f\ell$.

Consider an interval of angular width $w$ with $0<w<\pi$. We denote its HRT geodesic by $\gamma_X$ and its renormalized length by $L_X$, using a common radial cutoff $r=\Lambda$ and subtracting $\log(2\Lambda)$ at each boundary endpoint. Its entropy in this subtraction scheme is $S_X=L_X/(4G_N)$. In the final BTZ geometry, the equal-time geodesic has turning radius $q$, length $L_{\rm BTZ}$, and minimum advanced time $v_{\min}$ given by
\begin{equation}
 q=a\,\coth\frac{aw}{2},\qquad
 L_{\rm BTZ}(w)=2\log\frac{\sinh(aw/2)}{a},\qquad
 v_{\min}=\hat t-\frac{w}{2}.
 \label{eq:cap}
\end{equation}
The last relation follows by writing $v=\hat t+r_*(r)$ on the constant BTZ time slice, where $r_*(r)=-a^{-1}\operatorname{artanh}(a/r)$ (see App.~\ref{app:thin-exact-hrt} for details). The geodesic thus becomes tangent to the infalling shell at $\hat t=w/2$ and lies entirely in the final exterior at later times. This gives a geometric explanation of the saturation time in terms of the interval size.

The availability of this static geodesic does not yet establish saturation: a geodesic extending into the pre-collapse region could in principle have a smaller length. To examine this possibility, denote the length of the part of a shell-crossing geodesic in the vacuum by $\eta$ and set $u=\tanh(\eta/2) \in (0,1)$. Matching the vacuum and BTZ geodesics across the shell gives the total renormalized length
\begin{equation}
 L_{\rm cross}(\hat t,u)=2\log\frac{\sinh(a\hat t)}{a}-\log(1-u^2),\qquad 0<u<1.
 \label{eq:crossing-length}
\end{equation}
For $\hat t\geq w/2$, this is strictly larger than the direct BTZ length in \eqref{eq:cap}. Among geodesics lying entirely in the final BTZ region, the non-winding geodesic with angular separation $w$ has the minimum length. These comparisons establish that the entropy remains at its final value for $\hat t\geq w/2$. To show that saturation cannot occur earlier, we further examine the shell-crossing geodesic as $\hat t$ approaches $w/2$ from below. At fixed angular separation $w$, the near-tangency expansion~\cite{HubenyRangamaniTonni,Ziogas} gives
\begin{equation}
 \hat t=\frac{w}{2}-\frac{u^2}{2q}-\frac{\mu u^3}{6q^3}+O(u^4), \qquad
 L_{\rm cross}(\hat t,u) -L_{\rm BTZ}(w)=-\frac{\mu u^3}{3q^2}+O(u^4) < 0.
 \label{eq:hrt-near-tangency}
\end{equation}
Thus, at times $\hat t \to (\frac{w}{2})^-$, there exists an admissible extremal geodesic whose length is strictly smaller than the final BTZ value. This excludes the possibility of earlier permanent saturation and establishes $\hat t=w/2$ as the exact saturation time. The geodesic matching and the comparison with other extremal branches are detailed in App.~\ref{app:thin-exact-hrt}.

The saturation of ordinary entanglement has an important consequence for the full circular partition. By purity,
\begin{equation}
 S_{AB}=S_C,\qquad S_{BC}=S_A,\qquad S_{CA}=S_B.
\end{equation}
In contrast to the planar configuration discussed above, the entropy of $AB$ is determined by that of the shorter complementary arc $C$, even though $AB$ occupies two thirds of the circle in the equal-arc configuration. Thus, all the ordinary entanglement entropies of the equal tripartition reach their final values at the same time,
\begin{equation}
 \hat t_{\rm EE}=\frac{2\theta}{2}=\theta=\frac{\pi}{3},\qquad
 t_{\rm EE}=R\theta=\ell .
 \label{eq:thin-ordinary-plateau}
\end{equation}
The mutual information between any pair of arcs is also stationary from this time onward. The same geodesic $\gamma_{AB}=\gamma_C$ bounds different bulk regions for $AB$ and $C$. The lengths entering their entropies are the same, but the entanglement wedge of the larger region extends to the opposite side of the geodesic. This distinction will be useful when we consider other entanglement observables below.

Before turning to multipartite entanglement, let us examine the characteristic time dependence of the ordinary entropy. In the study of holographic thermalization, \cite{LiuSuh} identified several stages of entanglement growth for large regions in planar quench geometries. The entropy increases quadratically at very early times, when the injection perturbs the initial state. For a region much larger than the thermal length, this is followed by a regime of linear growth after local equilibration, until the entropy approaches its final value. The linear growth is described by the entanglement tsunami picture: entanglement spreads inward from the boundary of a region, with a rate proportional to the final thermal entropy density and the size of that boundary~\cite{Liu:2013iza,LiuSuh}. Geodesic evolution in global Vaidya and the effects of finite spatial volume have been investigated in~\cite{HubenyMaxfield,Ziogas}. Here we establish the corresponding \emph{scaling laws} for a tripartition of the boundary circle.

To characterize the early-time growth of ordinary entanglement entropy, we consider the interval $C$ of angular width $2\theta$ and denote its HRT entropy by $S_{\rm EE}=S_C$. We define the entropy increase relative to the initial AdS vacuum as $\Delta S_{\rm EE}(t)=S_{\rm EE}(t)-S_{\rm EE}(0)$. At fixed $a$, expanding the shell-crossing geodesic about its vacuum configuration in the early-time limit $\hat t\to0$~\cite{HubenyRangamaniTonni} yields
\begin{equation}
 4G_N\Delta S_{\rm EE}(t)
 =\frac{\mu}{2}\hat t^2
 -\frac{\mu(a^2+3+6J_0^2)}{48}\hat t^4
 +O(\hat t^6),
 \label{eq:ordinary-short-time}
\end{equation}
where $J_0=\cot\theta$ is the conserved angular momentum of the corresponding geodesic in the initial AdS vacuum. The leading quadratic term agrees with the result of~\cite{Ziogas}. Its coefficient is independent of the interval size and is determined by the injected energy density, reflecting the fact that at sufficiently early times the shell-crossing geodesic encounters the newly injected matter only near the boundary. The dependence on the interval size first enters at quartic order through $J_0$. The derivation is presented in App.~\ref{app:thin-exact-hrt}, and the quartic correction will be essential for determining the leading early-time growth of GM.

A distinct regime of linear growth emerges when the subsystem size is much larger than the thermal length. To describe this regime, we take the \emph{large-system limit} $R\to\infty$ at fixed final temperature $T_f$ and fixed angular partition, so that $\ell=R\theta\gg T_f^{-1}$. The entropy density of the final BTZ geometry is $s_{\rm th}=a/(4G_N R)$. Writing $\tilde t=t/\ell=\hat t/\theta$, we recover the familiar linear growth and saturation of entanglement entropy \cite{LiuSuh,Ziogas,MezeiSpreading} in the following scaling form:
\begin{equation}
 \lim_{a\to \infty}\frac{\Delta S_{\rm EE}(\tilde t\ell)}{2s_{\rm th}\ell}
 = \min\{\tilde t,1\}
 \qquad \text{with }\tilde t\geq0\ \text{fixed}.
 \label{eq:ordinary-macroscopic-time}
\end{equation}
The detailed derivation for \eqref{eq:ordinary-macroscopic-time} is given in App.~\ref{app:large-system-limit}. At leading order in the large-system limit, the entropy grows linearly as $\Delta S_{\rm EE}\simeq s_{\rm th}v_E\mathcal{A}_{\partial C}t=2s_{\rm th}t$ and saturates at $t=\ell$, in agreement with the entanglement tsunami picture. Here the entangling surface consists of two boundary points, so that $\mathcal{A}_{\partial C}=2$, and the entanglement velocity in the holographic two-dimensional CFT is $v_E=1$.

The early-time quadratic growth and the macroscopic linear growth arise in distinct limits. The former describes the initial response to energy injection in the short-time limit $T_ft\to0$, while the latter describes the effective propagation of entanglement in the opposite limit $T_ft\to\infty$ before saturation. For a sufficiently large system with $T_f\ell\gg1$, the entropy evolution therefore exhibits three successive regimes,
\begin{equation}
 \underbrace{\Delta S_{\rm EE}\propto t^2}_{t\ll T_f^{-1}}
 \quad\Longrightarrow\quad
 \underbrace{\Delta S_{\rm EE}\propto t}_{T_f^{-1}\ll t<\ell}
 \quad\Longrightarrow\quad
 \underbrace{\Delta S_{\rm EE}=\mathrm{const}}_{t\geq\ell}.
\end{equation}
In terms of the rescaled time $\tilde t$, the initial quadratic-growth regime occupies a window of width $\tilde t_{\rm early}\sim(T_f\ell)^{-1}$, which vanishes in the large-system limit. This explains why the quadratic growth is absent from the macroscopic scaling function $\min(\tilde t,1)$. The bipartite entanglement dynamics obtained here will be compared with the GM dynamics investigated in the next subsection, with the comparison summarized in Fig.~\ref{fig:scale-bounds}. 

The two scaling regimes and the common saturation time established above provide a reference for the dynamics of multipartite entanglement. We next turn to genuine multi-entropy and examine how its early-time growth and its approach to equilibrium differ from those of ordinary entanglement entropy.

\subsection{Tripartite genuine multi-entropy}
\label{sec:geo-thin-gm}

The preceding analysis gives us two characteristic features of the ordinary entanglement dynamics: the entropy grows quadratically at early times and reaches its final value at a time determined by the size of the subsystem. For regions much larger than the thermal length, there is also an extensive regime of linear growth. We now investigate how the growth and saturation of multipartite entanglement differ from those of ordinary entanglement entropy.  In particular, does it take a longer time to establish the correlations shared among several regions than to establish the ordinary entropies of the individual regions and their unions?

A quantity particularly suited to this question is the genuine multi-entropy. Multi-entropy generalizes the replica construction of entanglement entropy to a pure state with several parties \cite{Gadde,GKSClassification}. For a normalized $q$-party pure state $|\psi\rangle$, consider $n^{q-1}$ replicas labelled by points of $(\mathbb Z_n)^{q-1}$. Let $g_i$ translate the replicas by one unit in the $i$-th direction, for $i=1,\ldots,q-1$, and let $g_q$ be the identity. The replica invariant and the associated R\'enyi multi-entropy~\cite{IizukaLinNishida} are
\begin{equation}
 Z_n^{(q)}=\langle\psi|^{\otimes n^{q-1}}
       \left[\prod_{i=1}^q P_i(g_i)\right]
       |\psi\rangle^{\otimes n^{q-1}},\qquad
 S_n^{(q)}=\frac{\log Z_n^{(q)}}{(1-n)n^{q-2}},
 \label{eq:multi-entropy-replica}
\end{equation}
where $P_i(g_i)$ permutes the replicas of party $i$. The multi-entropy $S^{(q)}$ is defined by continuation to $n=1$. For $q=2$ this recovers the ordinary entanglement entropy. For $q=3$, however, two independent replica directions are needed, so the invariant probes the joint structure of the three parties. When one party is trivial, it reduces to the ordinary entropy of the remaining bipartite state~\cite{PeningtonWalterWitteveen,IizukaLinNishida}. The genuine multi-entropy is obtained by subtracting a combination of the ordinary entropies from the multi-entropy~\cite{HarperTakayanagiTsuda,IizukaNishida},
\begin{equation}
 GM^{(3)}(A:B:C)=S^{(3)}(A:B:C)
             -\frac12\bigl[S(A)+S(B)+S(C)\bigr].
 \label{eq:gm3-definition}
\end{equation} 
This quantity is designed to probe genuinely tripartite entanglement~\cite{ChenJiSunMultipartite}.

In holography, the static geometric prescription for $S^{(3)}$ is given by the length of a minimal interface separating the three bulk regions, divided by $4G_N$~\cite{Gadde}. For a complete partition of the boundary circle into three adjacent arcs, the minimal network is a Steiner tree connecting the three endpoints of the arcs. On a smooth static slice, a nondegenerate Steiner junction has three geodesic legs meeting at angles of $2\pi/3$~\cite{HarperTakayanagiTsuda}. For time-dependent geometries, both the minimal extremal soap-film prescription~\cite{Ju} and the multiway maximin prescription~\cite{AnegawaTime} remain conjectural, and their equivalence has not been established. In this work, we adopt the latter, following the same order of optimization as ordinary HRT maximin~\cite{Wall}. On a complete achronal disk $\Sigma$ anchored on the boundary at time $\hat t$, we first minimize the length of a geodesic network $\mathcal T$ separating the three prescribed regions and then maximize over the admissible achronal bulk disks:
\begin{equation}
 \Gamma_{\rm mm}(\hat t)=
   \lim_{\Lambda\to\infty}
   \left[\sup_{\Sigma}\inf_{\mathcal T\subset\Sigma}
         \operatorname{len}(\mathcal T)-3\log(2\Lambda)\right].
 \label{eq:gm-mm-definition}
\end{equation}
The corresponding genuine multi-entropy is then defined as
\begin{equation} 
 4G_N GM^{(3)}(t)
 =\Gamma_{\rm mm}(\hat t)
 -\frac12\bigl[L_A(\hat t)+L_B(\hat t)+L_C(\hat t)\bigr],
 \qquad \hat t=t/R.
 \label{eq:gm3-geometric-definition}
\end{equation}
The UV divergences cancel in this combination, rendering the genuine multi-entropy UV finite~\cite{IizukaLinNishida}. In the following, we refer to this geometric construction as the Steiner tree. 

For planar AdS$_3$--Vaidya~\cite{Ju}, the dynamics of GM were found to depend on the configuration of the boundary regions. For the equal adjacent intervals, the genuine multi-entropy evolves nonmonotonically and eventually returns to its vacuum value. It can still change after the entropies of the individual intervals have saturated, when the entropy of their union is still evolving. The complete circular partition considered here allows us to sharpen the question, since all of the ordinary entropies of this partition can attain their final values together. We begin with three equal arcs, for which the rotational symmetry makes much of the calculation analytic, and subsequently examine how breaking the partition symmetry affects the dynamics.

\subsubsection{Tripartite entanglement dynamics at finite system size}

We first investigate the dynamics of GM at finite system size for an equal tripartition of the boundary circle. Starting from the geometric construction of the symmetric Y-shaped geodesic network, we derive the early-time growth of GM and investigate its continued evolution after ordinary entanglement saturation. We then determine its final saturation value and establish bounds on its saturation time.

\begin{figure}[h!]
    \centering
    \includegraphics[width=.96\textwidth]{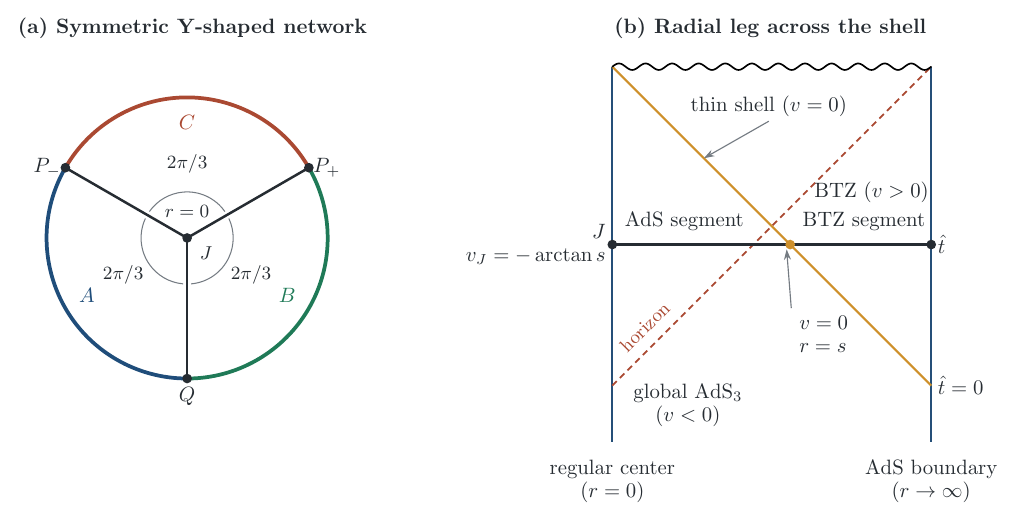}
    \caption{(a) Symmetric Y-shaped geodesic network for three equal boundary arcs. (b) Penrose diagram showing a representative radial leg extending from the junction at $r=0$ to the boundary at time $\hat t$ and crossing the infalling shell at $v=0$ and $r=s_Y$.}
    \label{fig:y-steiner-network}
\end{figure}

For this equal tripartition, the three boundary anchors are separated by $2\pi/3$. The rotational symmetry of the partition naturally suggests an extremal configuration in the form of a \emph{symmetric Y-shaped geodesic network} with its junction at the center ($r=0$) of the AdS vacuum region, as illustrated in Fig.~\ref{fig:y-steiner-network}(a). The three legs are related by rotational symmetry, and the balance of their outgoing tangents ensures stationarity with respect to the junction position. As shown in Fig.~\ref{fig:y-steiner-network}(b), each leg follows a radial geodesic at constant Killing time in the initial AdS region, crosses the shell at $v=0$ and $r=s_Y$, and continues as a radial geodesic in the BTZ region. The advanced time of the junction is therefore $v_J=-\arctan s_Y$.

The length of each radial leg is obtained by matching the AdS and BTZ geodesic segments across the shell~\cite{HubenyRangamaniTonni,Ziogas}. We parametrize the geodesic by its proper length $\sigma$, increasing from the junction towards the boundary, with a dot denoting $d/d\sigma$. On the AdS side of the shell ($r=s_Y$), the radial geodesic at constant Killing time satisfies $\dot r_-=b$ and $\dot v_-=1/b$, where $b=\sqrt{1+s_Y^2}$. The shell-crossing conditions determine the conserved momentum in the BTZ region,
\begin{equation}
 p_v=\dot r-(r^2-a^2)\dot v
 \equiv e=\frac{\mu}{2b},
 \qquad \dot r_+=b-e.
\end{equation}
The unit-speed condition then gives the radial geodesic equation in the BTZ region,
\begin{equation}
 \dot r^2=r^2-a^2+e^2.
\end{equation}
To determine the relation between the shell-crossing radius $s_Y$ and the boundary time $\hat t$, it is convenient to use the advanced time $v$ as the evolution parameter. Introducing $\chi=d\sigma/dv$ and the auxiliary variable $X=r+\chi$, the geodesic equations reduce to a first-order Riccati equation,
\begin{equation}
 \frac{dX}{dv}=\frac{X^2-a^2}{2},\qquad
 X(0)=s_Y+b,\qquad X(v)\rightarrow\infty
 \quad\text{as}\quad v\rightarrow\hat t .
\end{equation}
The AdS vacuum segment from the junction to the shell has length $L_{\rm vac}=\operatorname{arsinh}s_Y$, while the BTZ segment from the shell to the boundary has renormalized length $L_{\text{BTZ,ren}}=-\log(s_Y+b-e)$. Solving the Riccati equation and combining the lengths of the two segments, we obtain
\begin{equation}
 \begin{aligned}
 s_Y+b&=a\coth(\frac{a\hat t}{2}),&\qquad
 L_{\rm leg}&=\log F_Y(\hat t),\\
 F_Y(\hat t)&=1+\frac{\mu}{a^2}\sinh^2(\frac{a\hat t}{2}),&\qquad
 \partial_{\hat t}L_{\rm leg}&=e >0.
 \end{aligned}
 \label{eq:geo-FY}
\end{equation}
The last relation is the boundary variation of the geodesic length (see App.~\ref{app:radial-dynamics} for details). In particular, the length increases while the regular radial leg continues to cross the infalling shell.

The symmetric Y-shaped geodesic network is an extremal network, but stationarity alone does not establish that its length gives the maximin value. Two comparisons allow us to establish the time range over which the maximin network length is given by $\Gamma_{\rm mm}(\hat t)=3L_{\rm leg}(\hat t)$. On any admissible disk, the three fixed-angle radial sections form a trial tree whose length is bounded above by $3L_{\rm leg}$ due to the concavity of the radial length functional. This establishes the upper bound $\Gamma_{\rm mm}\leq 3L_{\rm leg}$. For the reverse comparison, we rotate the extremal radial leg about the axis to construct a disk with induced metric $d\sigma^2+r(\sigma)^2d\phi^2$, where $\sigma=0$ at the junction. If $r(\sigma)\geq\sigma$, the three functions $H_i=\sigma\cos(\phi-\phi_i)$ associated with the anchor angles $\phi_i$ satisfy $|\nabla H_i|\leq1$ on this disk. Since their values at any common branch point sum to zero, integrating their gradients along the paths from the branch point to the anchors bounds the length of any spanning tree from below by $3L_{\rm leg}$. This establishes the lower bound $\Gamma_{\rm mm}\geq3L_{\rm leg}$. Combining the upper and lower bounds, we obtain $\Gamma_{\rm mm}=3L_{\rm leg}$ whenever the condition $r(\sigma)\geq\sigma$ holds along the entire radial leg. The condition $r(\sigma)\geq\sigma$ holds at sufficiently early times for every fixed $a>0$ and, for the reference value $a=1/4$, throughout the interval $0<\hat t\leq1.083$. The detailed derivation of the two bounds and their domain of validity is given in App.~\ref{app:radial-dynamics}. This distinction between an extremal candidate and the optimized Steiner tree will be important when we discuss the later stages of the evolution.

Having established the symmetric solution, we now turn to the early-time growth of GM. Before the quench, the symmetric Steiner tree consists of three radial geodesics in the AdS vacuum, while the ordinary entropies are determined by the vacuum geodesics anchored on intervals of angular width $2\theta$. In our subtraction scheme, the initial value is $4G_N GM^{(3)}(0)=\delta_Y$, where $\delta_Y=3\log(2/\sqrt{3})$. Expanding \eqref{eq:geo-FY} in the early-time limit $\hat t\to0^+$ at fixed $a$, we obtain
\begin{equation}
 \Delta L_{\rm leg}
 =\frac{\mu}{4}\hat t^2
 -\frac{\mu(a^2+3)}{96}\hat t^4
 +O(\hat t^6),
 \label{eq:gm-radial-early}
\end{equation}
where $\Delta$ denotes the change relative to the AdS vacuum. For comparison, the early-time expansion of the ordinary HRT entropy in \eqref{eq:ordinary-short-time} gives
\begin{equation}
 \Delta(L_X/2)
 =\frac{\mu}{4}\hat t^2
 -\frac{\mu(a^2+3+6J_0^2)}{96}\hat t^4
 +O(\hat t^6), \qquad X=A,B,C,
 \label{eq:gm-ordinary-early-comparison}
\end{equation}
where $J_0=\cot\theta$ is the angular momentum of the corresponding vacuum geodesic. The identical quadratic terms reflect the near-boundary nature of the initial response, which is insensitive to the angular separation of the boundary endpoints at leading order. These terms cancel in the genuine multi-entropy, leaving a quartic contribution controlled by $J_0$. Using $J_0^2=1/3$ for the equal tripartition, we obtain
\begin{equation}
 4G_N\bigl[GM^{(3)}(t)-GM^{(3)}(0)\bigr]
 =3\bigl[\Delta L_{\rm leg}-\Delta(L_X/2)\bigr]
 =\frac{\mu}{16}\hat t^4+O(\hat t^6).
 \label{eq:geo-gm-quartic}
\end{equation}
For the derivation, see App.~\ref{app:radial-dynamics}. Thus, although the multi-entropy itself responds at quadratic order, the increase of the genuine tripartite contribution starts at quartic order. The two powers are compared in Fig.~\ref{fig:scale-bounds}(a). The cancellation explains why genuine multipartite entanglement builds up more slowly than ordinary entanglement in this configuration. Note that the vacuum already possesses nonzero genuine multipartite entanglement, and the quartic law describes its growth relative to the vacuum value.

\begin{figure}[h!]
\centering
\includegraphics[width=.53\linewidth]{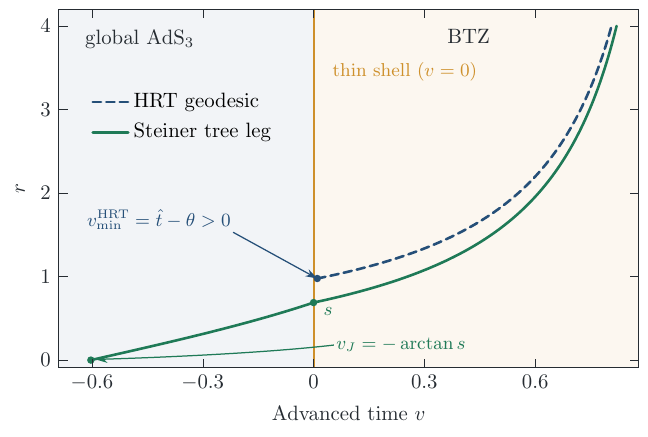}
\caption{Projection of the ordinary HRT geodesic (dashed blue) and the symmetric Steiner tree (solid green) onto the $(v,r)$ plane for an equal tripartition with $\theta=\pi/3$ and $a=1/4$. The green line represents the geodesic shown in black in Fig.~\ref{fig:y-steiner-network}(b). The thin shell at $v=0$ separates the initial global AdS$_3$ vacuum from the final BTZ geometry. At $\hat t=\theta+0.01$, all ordinary entanglement entropies of the tripartition have saturated. The HRT geodesic lies entirely in the BTZ region, with $v_{\min}^{\rm HRT}=\hat t-\theta>0$, whereas the Steiner tree still crosses the shell and reaches the junction at $v_J=-\arctan s_Y<0$. Both curves are displayed up to $r=4$.}
\label{fig:geo-support}
\end{figure}

The growth of GM extends beyond the early-time quartic regime. As shown in App.~\ref{app:radial-dynamics}, whenever the ordinary HRT geodesic and the radial solution lie on the larger-root branch of the matching equation and the symmetric Y-shaped geodesic network remains maximin optimal, each radial leg grows faster than half of the corresponding HRT geodesic, $\partial_{\hat t}L_{\rm leg}>\partial_{\hat t}(L_X/2)$. Consequently, GM increases monotonically before ordinary entanglement saturation. For instance, both conditions are satisfied throughout $0<\hat t<\theta$ for the reference value $a=1/4$, giving
\begin{equation}
 4G_N\partial_{\hat t}GM^{(3)}
 =3\left[\partial_{\hat t}L_{\rm leg}-\partial_{\hat t}(L_X/2)\right]>0,
 \qquad 0<\hat t<\theta.
 \label{eq:before-sat}
\end{equation}
At $\hat t=\theta$, the ordinary HRT geodesics become entirely contained in the BTZ exterior, and the corresponding entanglement entropies reach their equilibrium values. Whenever the symmetric Y-shaped geodesic network remains maximin optimal beyond ordinary entanglement saturation, GM continues to grow. For values of $a$ satisfying $\hat t_{\rm cal}(a)>\theta$, the calibration condition derived in App.~\ref{app:radial-dynamics} establishes a finite time window $\theta<\hat t\leq\hat t_{\rm cal}(a)$ beyond ordinary entanglement saturation, where $\hat t_{\rm cal}(a)$ denotes the upper endpoint of the interval over which the radial network is guaranteed to be maximin optimal. During this interval, the ordinary entropy contribution to GM is constant, giving
\begin{equation}
 4G_N\partial_{\hat t}GM^{(3)}
 =\frac{3\mu\sinh(a\hat t)}{2a F_Y(\hat t)}
 =3e=\frac{3\mu}{2\sqrt{1+s_Y^2}}>0,
 \qquad \theta<\hat t\leq\hat t_{\rm cal}(a),
 \label{eq:geo-G1}
\end{equation}
where $s_Y$ is the shell-crossing radius of each radial leg of the symmetric Y-shaped geodesic network. This continued growth of GM within this post-saturation interval has a direct geometric origin. As illustrated in Fig.~\ref{fig:geo-support}, each ordinary HRT geodesic lies entirely in the final BTZ region, with minimum advanced time $v_{\min}=\hat t-\theta>0$. In contrast, the Steiner junction remains in the initial AdS vacuum region at $v_J=-\arctan s_Y<0$, and its radial legs continue to cross the infalling shell. The tripartite network therefore remains sensitive to the collapse geometry even after the ordinary HRT geodesics probe only the stationary BTZ region. This difference in the spacetime regions probed by the two geometric constructions allows GM to continue evolving while all ordinary entanglement entropies associated with the prescribed tripartition remain constant.

Late growth of genuine multi-entropy after ordinary entropy saturation has also been found in the two-sided BTZ geometry \cite{AnegawaBridge}. In that setting, each CFT remains in its thermal reduced state~\cite{Maldacena} throughout the evolution, while the entanglement structure between subregions of the two CFTs evolves with the growth of the Einstein--Rosen bridge. Here we study the formation of multipartite entanglement during the relaxation of a single CFT following a quench from the vacuum. In both cases, the additional growth of GM reflects the ability of the Steiner tree to probe regions of spacetime that are no longer accessed by the ordinary HRT geodesics. In the collapse geometry, this further allows GM to probe the history of energy injection, as we will demonstrate in Sec.~\ref{sec:histories}.

\begin{figure}[h!]
    \centering
    \includegraphics[width=0.98\linewidth]{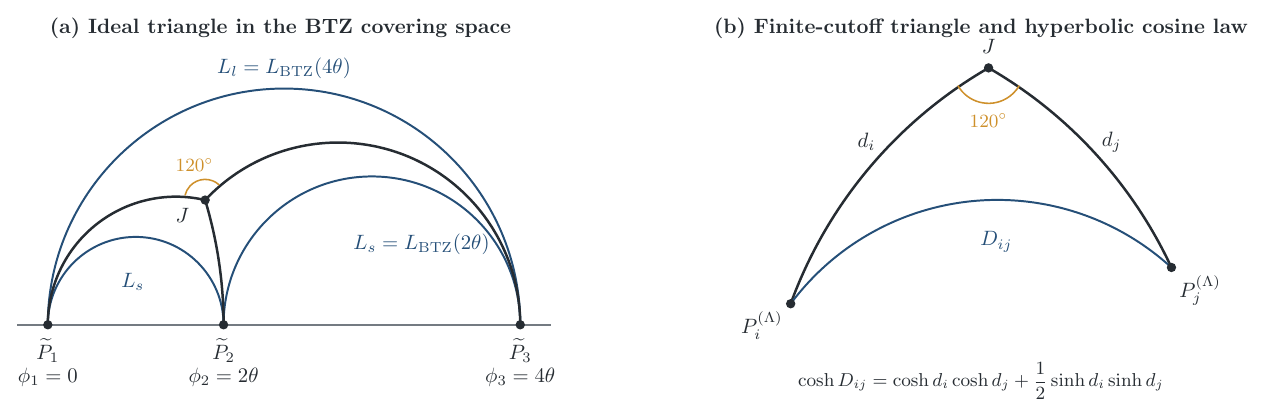}
    \caption{(a) Ideal hyperbolic triangle formed by three consecutive boundary anchors in the covering space of the BTZ exterior. The blue curves represent the geodesic sides with renormalized lengths $L_s=L_{\rm BTZ}(2\theta)$ and $L_l=L_{\rm BTZ}(4\theta)$, while the black curves represent the Steiner tree whose three legs meet at the $120^\circ$ junction $J$. (b) Finite-cutoff hyperbolic triangle formed by two Steiner legs of lengths $d_i$ and $d_j$ and the geodesic connecting their endpoints, of length $D_{ij}$. 
    }
    \label{fig:static-steiner-triangle}
\end{figure}

To determine how long the additional growth of GM can persist after ordinary entanglement saturation, we first calculate its late-time value. The static Steiner tree in the BTZ exterior can break the rotational symmetry of the equal tripartition. In the hyperbolic covering space of the BTZ exterior, minimizing the network length over different angular lifts selects three consecutive boundary anchors. As illustrated in Fig.~\ref{fig:static-steiner-triangle}(a), these anchors form an ideal hyperbolic triangle with two sides of angular span $2\theta$ and one of span $4\theta$. Applying the hyperbolic cosine law to each pair of legs meeting at the $120^\circ$ junction, as shown in Fig.~\ref{fig:static-steiner-triangle}(b) (see App.~\ref{app:gm-saturation} for details), we find that the total renormalized length of the Steiner tree is given by half the sum of the renormalized lengths of the three sides of the ideal triangle, plus a universal geometric constant $\delta_Y=3\log(2/\sqrt{3})$. Defining $L_s=L_{\rm BTZ}(2\theta)$ and $L_l=L_{\rm BTZ}(4\theta)$, We derive the half-perimeter formula and use it to determine the late-time saturation value of $\Gamma_{\rm mm}$
\begin{equation}
 \Gamma_\infty=L_s+\frac12 L_l+\delta_Y,\qquad
 4G_N GM_\infty^{(3)}=\Gamma_\infty-\frac32 L_s=\log[2\cosh(a\theta)]+\delta_Y .
 \label{eq:geo-gm-final}
\end{equation}
The increase in GM relative to its vacuum value is therefore $\log[2\cosh(a\theta)]/(4G_N)$, which approaches $S_{\rm BH}/6$ at leading order in the large-$a$ limit. The late-time value of GM also depends on the partition geometry. Both the large-$a$ behavior and the fact that GM returns to its vacuum value when one of the three subsystems exceeds half the boundary circumference are consistent with the static BTZ results of \cite{Anegawa}. The latter is also consistent with the return of GM to its vacuum value during the evolution of the adjacent planar tripartition studied in \cite{Ju}. We will examine how breaking the partition symmetry affects GM dynamics in Sec.~\ref{sec:partition}.

Determining the \emph{exact saturation time of GM} is generally difficult, since the time at which the static Steiner tree first lies entirely within the final BTZ region does not necessarily coincide with the time at which it becomes the optimal network. We therefore seek \emph{lower and upper bounds} on the saturation time $t_{\rm GM}$, defined as the earliest physical time after which $GM^{(3)}$ remains at its final value $GM_\infty^{(3)}$. Determining the exact saturation time requires identifying the globally optimal geodesic network throughout the evolution and resolving possible transitions between competing network configurations. How to accomplish this remains an open question. We first consider finite $a>0$ and subsequently investigate the large-system limit $a\to\infty$. For every finite $a>0$, we establish that GM saturates at a finite time. Projecting the static Steiner tree onto any admissible disk gives the upper bound $\Gamma_{\rm mm}\leq\Gamma_\infty$. At sufficiently late times, one can construct an admissible disk on which extending the network into the interior cannot reduce its length below $\Gamma_\infty$. This gives the complementary lower bound $\Gamma_{\rm mm}\geq\Gamma_\infty$ and hence establishes finite-time saturation. The detailed geometric construction is presented in Apps.~\ref{app:geometric-bounds} and \ref{app:gm-saturation}.

A lower bound on the saturation time follows from the symmetric radial network. As long as the radial trial tree remains regular, the maximin length satisfies $\Gamma_{\rm mm}\leq3\log F_Y(\hat t)$. After ordinary entanglement entropy has saturated, GM cannot reach its final value while $3\log F_Y(\hat t)<\Gamma_\infty$. Defining $\hat t_{\rm c}$ by $3\log F_Y(\hat t_{\rm c})=\Gamma_\infty$, we obtain
\begin{equation}
 \hat t_{\rm c}(a)=\frac1a\operatorname{arcosh}\!\left[
 \frac{1-a^2+(4a/\sqrt{3})\sinh(a\theta)
 [2\cosh(a\theta)]^{1/3}}{1+a^2}\right].
 \label{eq:gm-contact-main}
\end{equation}
As shown in App.~\ref{app:gm-saturation}, the radial trial tree remains regular up to $\hat t_{\rm c}$, and $\hat t_{\rm c}(a)>\theta$ for every finite $a>0$. Since ordinary entanglement entropy saturates at $t_{\rm EE}=R\theta$, we obtain
\begin{equation}
 t_{\rm GM}\geq R\hat t_{\rm c}(a)>t_{\rm EE}.
\end{equation}
This establishes delayed saturation of GM for the entire equal-tripartition family, without requiring the symmetric radial network to remain optimal throughout the evolution.

For the reference black hole with $a=1/4$, the lower and upper bounds yield (see App.~\ref{app:gm-saturation})
\begin{equation}
 1.442<\frac{t_{\rm GM}}{R}<3.291,
 \qquad \frac{t_{\rm EE}}{R}=\frac{\pi}{3}.
 \label{eq:gm-reference-saturation-main}
\end{equation}
The static Steiner tree lies entirely within the BTZ region as early as $\hat t\simeq1.389$, but it is not yet optimal. Although the precise saturation time requires further comparison of competing network configurations, the delayed saturation of GM is already established by the above bounds.

\subsubsection{Tripartite entanglement dynamics in the large-system limit}

Having established the delayed saturation of GM at finite system size, we now investigate whether this behavior persists in the large-system limit and how an extensive contribution to GM develops. To this end, we increase the physical radius $R$ of the boundary circle at fixed final temperature $T_f$ and fixed angular partition. The subsystem size $\ell=R\theta$ then increases, with $a=6T_f\ell\to\infty$, while the ordinary entanglement saturation time remains exactly $t_{\rm EE}=\ell$. Physically, this corresponds to increasing the system size at fixed energy density rather than increasing the injected energy density on a circle of fixed radius.

We first consider the evolution on the thermal time scale $t\sim T_f^{-1}$ by keeping $\xi=2\pi T_f t=a\hat t$ fixed. Expanding the geodesic matching equations in the large-$a$ limit gives (see App.~\ref{app:large-system-limit})
\begin{equation}
 4G_N\bigl[GM^{(3)}(t)-GM^{(3)}(0)\bigr]
 =\frac{1}{a^2}\frac{\sinh^4(\xi/2)}{\cosh^2(\xi/2)}
 +O_\xi(a^{-4}).
 \label{eq:gm-thermal-time-main}
\end{equation}
For $\xi\ll1$, this result reproduces the large-$a$ limit of the quartic growth law in \eqref{eq:geo-gm-quartic}. More generally, at any fixed thermal time, the growth of GM is suppressed as $a^{-2}$. While ordinary entanglement already exhibits a finite response to the quench on the thermal time scale, the increase in GM vanishes in the large-system limit. 

To understand how GM develops its extensive contribution, we now turn to the macroscopic time scale $t\sim\ell$, where the fixed-$\xi$ expansion is no longer valid. As in the ordinary entanglement entropy analysis, we use the dimensionless time $\tilde t=t/\ell=\hat t/\theta$ and normalize GM by the extensive entropy scale $s_{\rm th}\ell$,
\begin{equation}
 G_a(\tilde t)=\frac{GM^{(3)}(\tilde t \ell)}{s_{\rm th}\ell}= \frac{4G_NGM^{(3)}(\tilde t \ell)}{a\theta}.
 \label{eq:geo-gm-scaled}
\end{equation}
The late-time result \eqref{eq:geo-gm-final} gives $G_a(\infty)\to1$ as $a\to\infty$, while the vacuum contribution vanishes under this normalization. For $0\leq\tilde t\leq1$, both the maximin network length $\Gamma_{\rm mm}$ and the ordinary entropy subtraction grow linearly as $3a\theta\tilde t$ at leading order (see App.~\ref{app:large-system-limit}). Their extensive contributions therefore cancel, giving
\begin{equation}
 \lim_{a\to\infty}G_a(\tilde t)
 =\lim_{a\to\infty}
 \frac{\Gamma_{\rm mm}-\frac12(L_A+L_B+L_C)}{a\theta}
 =3\tilde t-3\tilde t=0,
 \qquad 0\leq\tilde t\leq1.
 \label{eq:gm-pre-saturation-scaling}
\end{equation}
Thus, while ordinary entanglement entropy develops an extensive contribution through linear growth before $t_{\rm EE}$, the extensive contribution to GM develops only after ordinary entanglement saturation. At finite $a$, GM can still evolve during this interval, but its growth remains \emph{subextensive} in the large-system limit.

\begin{figure}[h!]
 \centering
 \includegraphics[width=\linewidth] {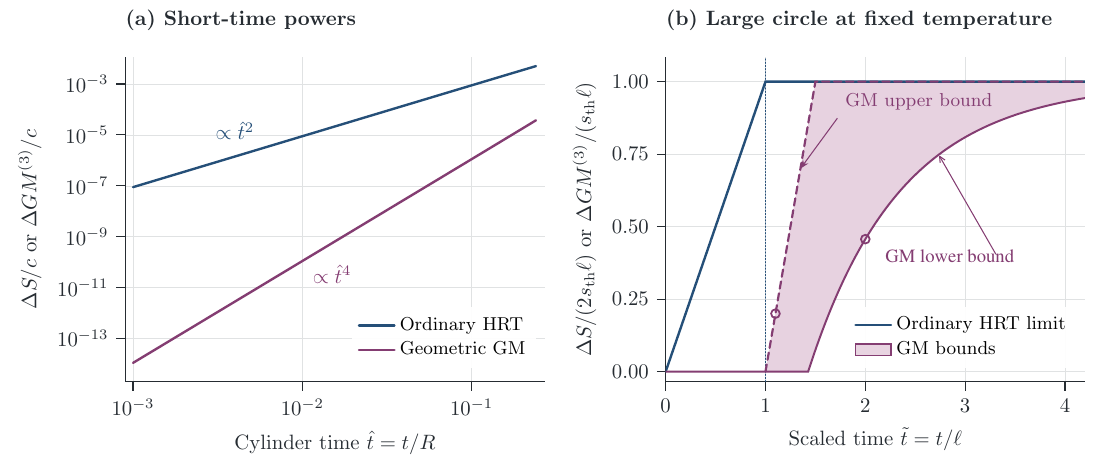}
 \caption{Comparison of ordinary HRT entropy and GM for three equal boundary arcs, with $\Delta X=X(t)-X_{\rm vac}$. (a) Early-time growth at $a=1/4$. Ordinary entanglement entropy grows quadratically, while GM grows quartically. (b) Large-system limit at fixed final temperature $T_f$, i.e. $a\to\infty$,  with normalized time $\tilde t=t/\ell$. The blue curve shows the linear growth and saturation of ordinary entanglement entropy. The purple shaded region indicates the allowed range of GM between its analytical upper (dashed) and lower (solid) bounds. The two open circles mark the upper bound at $\tilde t=1.1$ and the lower bound at $\tilde t=2$, demonstrating that GM continues to develop an extensive contribution after ordinary entanglement saturation.}
 \label{fig:scale-bounds}
\end{figure}

For $\tilde t>1$, the ordinary entanglement entropies have saturated, and their contribution to the subtraction in $4G_N GM^{(3)}$ is fixed at $3a\theta$ at leading order. The subsequent evolution of GM is therefore governed entirely by the Steiner network, whose optimal configuration may no longer be the symmetric radial tree. To characterize this evolution without assuming a specific network configuration, we establish upper and lower bounds on the maximin network length. An upper bound is obtained by constructing a trial tree on each admissible disk, in which two legs share a common radial segment before branching into separate arms. This gives a leading-order upper bound of $a\theta(2\tilde t+1)$. The static Steiner tree provides a second upper bound of $4a\theta$. To establish a lower bound, we construct a family of comparison disks on which any network connecting the three boundary anchors must pay a minimum length cost for its radial and angular extensions. The graded-disk construction developed in App.~\ref{app:large-system-limit} gives
\begin{equation}
 \liminf_{a\to\infty}
 \frac{\Gamma_{\rm mm}(\theta\tilde t)}{a\theta}
 \geq B_{\rm gr}(\tilde t)
 \equiv
 \frac{4\sinh(\tilde t/2)}
 {\sqrt{\sinh^2(\tilde t/2)+(13/19)^2}}.
 \label{eq:geo-gm-scaled-graded}
\end{equation}
Combining this result with the upper bounds obtained above (see App.~\ref{app:large-system-limit}), we find that the normalized GM for $\tilde t>1$ satisfies
\begin{equation}
 \begin{aligned}
 \mathcal L(\tilde t)
 &\leq\liminf_{a\to\infty}G_a(\tilde t)
 \leq\limsup_{a\to\infty}G_a(\tilde t)
 \leq\mathcal U(\tilde t),\\
 \mathcal L(\tilde t)
 &=\max\{0,B_{\rm gr}(\tilde t)-3\},\\
 \mathcal U(\tilde t)
 &=\min\{1,2(\tilde t-1)\}.
 \end{aligned}
 \label{eq:geo-gm-scale-band}
\end{equation}
These bounds are illustrated in Fig.~\ref{fig:scale-bounds}(b), together with the ordinary entanglement entropy scaling function.

The lower bound becomes positive when
\begin{equation}
 \tilde t>\tilde t_*
 \equiv2\operatorname{arsinh}
 \left(\frac{39}{19\sqrt{7}}\right)
 \simeq1.427>1,
 \label{eq:geo-gm-extensive-onset}
\end{equation}
establishing the emergence of an extensive contribution to GM after ordinary entanglement saturation. To quantify this additional growth, we compare GM at $\tilde t=1.1$ and $\tilde t=2$. Combining the upper bound at the earlier time with the lower bound at the later time gives
\begin{equation}
 \begin{aligned}
 \liminf_{a\to\infty}
 \left[G_a(2)-G_a(1.1)\right]
 \geq\mathcal L(2)-\mathcal U(1.1)
 \simeq0.257>0.
 \end{aligned}
 \label{eq:geo-gm-scale-increment}
\end{equation}
Thus, even after all ordinary entanglement entropies have saturated, GM undergoes a further increase of order $s_{\rm th}\ell$. This additional multipartite dynamics therefore persists in the large-system limit and carries an extensive contribution.

The upper bound in \eqref{eq:geo-gm-scale-band} also provides a lower bound on the saturation time of GM. In the large-system limit, the final value of the normalized GM is $G_a(\infty)\to1$. Since $\mathcal U(\tilde t)=2(\tilde t-1)<1$ for $1<\tilde t<3/2$, GM cannot reach its final value before $\tilde t=3/2$ in this limit. Recalling that $t_{\rm EE}=\ell$, we obtain
\begin{equation}
 \liminf_{\ell\to\infty}
 \frac{t_{\rm GM}}{t_{\rm EE}}\geq\frac32,
 \qquad
 \liminf_{\ell\to\infty}
 \frac{t_{\rm GM}-t_{\rm EE}}{\ell}\geq\frac12
 \qquad (T_f\ \text{fixed}).
 \label{eq:geo-gm-saturation-delay}
\end{equation}
The additional time required for GM saturation therefore grows at least linearly with the subsystem size, independently of the optimal Steiner network configuration. Although the exact scaling function remains undetermined between the bounds in \eqref{eq:geo-gm-scale-band}, a stronger lower bound can be obtained by constructing an achronal disk adapted to an angular calibration, yielding $G_a(\tilde t)\to1$ as $a\to\infty$ for every fixed $\tilde t\geq8/3$. This gives
\begin{equation}
 \frac32\leq\tilde t_{\rm GM}^{\rm ext}\leq\frac83,
 \label{eq:gm-extensive-saturation}
\end{equation}
where $\tilde t_{\rm GM}^{\rm ext}$ denotes the saturation time of the leading extensive contribution to GM in units of $\ell$.

The equal-tripartition calculation thus reveals a hierarchy of dynamical time scales. GM exhibits quartic growth immediately after the quench, remains subextensive throughout the ordinary entanglement growth regime in the large-system limit, and develops its extensive contribution after ordinary entanglement saturation. Its saturation is delayed by a time at least of order the subsystem size. A natural question is whether this delayed saturation is a generic feature of tripartite entanglement dynamics or depends on the relative sizes of the subsystems.

\subsection{Dependence of delayed saturation on the relative sizes of the subsystems}
\label{sec:partition}

For the equal tripartition, the delayed saturation of $GM^{(3)}$ persists even in the large-system limit. This differs from the adjacent tripartition in planar AdS$_3$--Vaidya studied in \cite{Ju}, where $GM^{(3)}$ returns to its vacuum value around the saturation time of $S(AB)$. An important difference between the two configurations lies in the \emph{relative sizes} of the subsystems. In the large-circle limit studied above, all three subsystems grow at fixed relative sizes, whereas in the planar configuration the complement $C$ is infinite and $A$ and $B$ remain finite.

This difference directly affects the saturation times of ordinary entanglement entropies. By purity, $S(C)=S(AB)$, whose saturation time on the circle is determined by the shorter of the two complementary arcs:
\begin{equation}
 t_C=\frac{1}{2}\min(l_C,l_A+l_B)
 =R\min(\theta_C,\theta_A+\theta_B),
\end{equation}
where $l_X=2R\theta_X$ and $\theta_X$ is the half-angular width of subsystem $X$. When $C$ covers more than half the circle, we recover the same ordinary entropy saturation times as in the planar configuration. To understand how the persistence of multipartite entanglement dynamics depends on the subsystem configuration, we now vary the relative sizes of the three arcs at fixed circumference and final temperature.

We first determine the ordinary entanglement saturation time for a general tripartition. Let $w_A,w_B,w_C$ be the angular widths of three consecutive arcs, with $w_A+w_B+w_C=2\pi$ and all widths positive. The ordinary entanglement entropy of each arc is determined by its shorter side, of angular width $d(w)=\min(w,2\pi-w)$. As shown in Sec.~\ref{sec:ordinary-plateau}, the entanglement entropy of an arc of angular width $w\leq\pi$ saturates at $\hat t=w/2$. The time at which all three ordinary entanglement entropies have saturated is therefore
\begin{equation}
 \hat t_{\rm EE}(\mathbf w)=\frac12\max_{i=A,B,C}d(w_i),
 \qquad t_{\rm EE}(\mathbf w)=R\,\hat t_{\rm EE}(\mathbf w).
 \label{eq:shape-tee}
\end{equation}
We use this time as the reference for each partition, since on the ordinary entanglement plateau, changes in the genuine multi-entropy are entirely due to changes in the optimized Steiner length. To understand how the relative sizes of the three subsystems affect the final value of $GM^{(3)}$, we order the angular widths as $x\leq y\leq z$ and define
\begin{equation}
 f(b)=\log\frac{\sinh(ab/2)}{a},
 \qquad \delta_Y=3\log\frac{2}{\sqrt{3}}.
\end{equation}
Following the static Steiner construction in App.~\ref{app:gm-saturation}, we choose the boundary lifts with consecutive angular separations $x$ and $y$. Applying the half-perimeter formula \eqref{eq:half-perimeter}~\cite{HarperTakayanagiTsuda,Anegawa} to the ideal triangle with angular spans $x$, $y$ and $x+y$, and using the general late-time convergence established in App.~\ref{app:geometric-bounds}, we obtain
\begin{equation}
 \Gamma_\infty=\delta_Y+f(x)+f(y)+f(x+y).
 \label{eq:shape-tree}
\end{equation}
In contrast, the ordinary entanglement entropy of the largest subsystem is determined by the shorter of the two complementary arcs, $z$ and $x+y$. The final HRT lengths of the three subsystems are therefore $2f(x)$, $2f(y)$ and $2f(d(z))$, respectively, where $d(z)=\min(z,x+y)$. Substituting these lengths into \eqref{eq:gm3-geometric-definition}, we obtain
\begin{equation}
 4G_N GM_\infty^{(3)}=\delta_Y+f(x+y)-f(d(z)).
 \label{eq:shape-gm-final}
\end{equation}
If $z<\pi$, all three arcs are shorter than a semicircle, and the last ordinary saturation time is $\hat t_{\rm EE}=z/2$. Since $x+y=2\pi-z>z$, the last two terms of \eqref{eq:shape-gm-final} give a strictly positive contribution. If $z\geq\pi$, on the other hand, $d(z)=x+y$, and the stationary GM reduces to its vacuum value $\delta_Y/(4G_N)$.\footnote{In the global AdS vacuum, $L_{\rm vac}(w)=2\log\sin(w/2)$, so the half-perimeter formula gives $4G_N GM_{\rm vac}^{(3)}=\delta_Y+\log[\sin((x+y)/2)/\sin(z/2)]=\delta_Y$, independently of the partition geometry.} Thus the change in GM between the initial and stationary geometries can be read directly from the relative sizes of the three regions. The transition between these two cases also suggests why a partition with one very large complement can behave differently from the equal-arc partition. 

The stationary value alone, however, does not determine when it is reached. We next examine how the relative sizes of the subsystems affect the saturation time of $GM^{(3)}$. Unlike the equal tripartition, where rotational symmetry fixes the early-time junction at the centre of AdS, unequal partitions lack this rotational symmetry, making the full time evolution of the optimal Steiner tree more difficult to determine. To establish delayed saturation, however, it is sufficient to show that GM remains below its final value after all three ordinary entanglement entropies have saturated.

On any complete achronal disk, connecting the three boundary endpoints through the regular centre provides a trial tree. The radial comparison developed in App.~\ref{app:radial-dynamics} therefore applies to unequal partitions, yielding the upper bound
\begin{equation}
 \Gamma_{\rm mm}(\hat t)\leq U(\hat t),
 \qquad U(\hat t)=3\log F_Y(\hat t),
\end{equation}
within its domain of validity. If the radial comparison remains valid in a neighbourhood of $\hat t_{\rm EE}$, a sufficient condition for delayed saturation is
\begin{equation}
 \Gamma_{\rm mm}(\hat t_{\rm EE})\leq U(\hat t_{\rm EE}(\mathbf w))<\Gamma_\infty.
\end{equation}
By continuity of $U(\hat t)$, there exists a time $\hat t_1>\hat t_{\rm EE}$ at which $\Gamma_{\rm mm}(\hat t_1)\leq U(\hat t_1)<\Gamma_\infty$. Since all three ordinary entanglement entropies have already saturated, we obtain
\begin{equation}
 4G_N\left[GM_\infty^{(3)}-GM^{(3)}(\hat t_1)\right]
 \geq\Gamma_\infty-U(\hat t_1)>0.
\end{equation}
This establishes continued growth of GM after ordinary entanglement saturation for unequal partitions satisfying the above condition.

An alternative geometric criterion for delayed saturation can be obtained directly from the geometry of the final static Steiner tree, without determining the time evolution of the optimal network. Recall that on a constant-time slice of the BTZ geometry, the advanced time is given by $v=\hat t+r_*(r)$. Let $\mathcal T_\infty$ denote the minimal Steiner tree in the final static BTZ geometry. We define its maximum tortoise depth as
\begin{equation}
 D_{\rm tree}=\max_{p\in\mathcal T_\infty}[-r_*(r(p))],
\end{equation}
which determines the earliest boundary time at which the entire static Steiner tree can lie within the final BTZ region. If $D_{\rm tree}>\hat t_{\rm EE}$, part of the static Steiner tree still lies in the region $v=\hat t_{\rm EE}+r_*(r)<0$ when all three ordinary entanglement entropies have saturated.

To translate this geometric observation into a rigorous bound on $\Gamma_{\rm mm}$, we apply the exterior projection method developed in App.~\ref{app:geometric-bounds}. Projecting the static Steiner tree onto an arbitrary admissible disk necessarily produces a length deficit. For every $\hat t<D_{\rm tree}$, part of the static Steiner tree still lies in the region $v=\hat t+r_*(r)<0$. The resulting length deficit admits a strictly positive lower bound $\epsilon_L(\hat t)$ that is uniform over all admissible disks.
\begin{equation}
 \Gamma_{\rm mm}(\hat t)\leq\Gamma_\infty-\epsilon_L(\hat t)<\Gamma_\infty.
\end{equation}
Since the ordinary entanglement contributions are already stationary for $\hat t\geq\hat t_{\rm EE}$, we obtain
\begin{equation}
 4G_N\left[GM_\infty^{(3)}-GM^{(3)}(\hat t)\right]\geq\epsilon_L(\hat t)>0,
 \qquad \hat t_{\rm EE}\leq\hat t<D_{\rm tree}.
\end{equation}
We therefore establish the geometric criterion
\begin{equation}
 D_{\rm tree}>\hat t_{\rm EE}
 \quad\Longrightarrow\quad
 t_{\rm GM}\geq RD_{\rm tree}>t_{\rm EE}.
\end{equation}
This criterion reveals that delayed GM saturation can arise from the different radial depths probed by ordinary HRT geodesics and multipartite Steiner networks. In particular, a deeper static Steiner tree remains sensitive to the collapse geometry for a longer time, allowing genuine multipartite correlations to continue developing after ordinary entanglement saturation.

To understand more generally \emph{which partitions exhibit delayed saturation}, we order the three angular widths as $x\leq y\leq z$. In the upper-half-plane representation of the BTZ exterior, obtained through the coordinate transformations $r=a\cosh\rho$, $\chi=a\phi$, $\xi=e^\chi\tanh\rho$, and $\eta=e^\chi\operatorname{sech}\rho$, the constant-time spatial metric takes the form $ds_\Sigma^2=(d\xi^2+d\eta^2)/\eta^2$, with $r/a=\sqrt{\xi^2+\eta^2}/\eta$. At the asymptotic boundary, $(\xi,\eta)\to(e^{a\phi},0)$. The perimeter-minimizing lift therefore has ideal vertices $(1,X,XY)$, where $X=e^{ax}$ and $Y=e^{ay}$. The turning point of the Steiner tree lies on the leg anchored at $XY$, whose geodesic extension has the second ideal endpoint
\begin{equation}
 e'=\frac{XY(1+X)-2X}{2XY-1-X}.
\end{equation}
The maximum tortoise depth is therefore
\begin{equation}
 D_{\rm tree}
 =\frac{1}{2a}\log\frac{XY}{e'}
 =\frac{1}{2a}\log\frac{Y(2XY-X-1)}{XY+Y-2}.
 \label{eq:shape-general-depth}
\end{equation}
Since $1<e'<X$ for any partition with nonzero arc widths, we immediately obtain
\begin{equation}
 \frac{y}{2}<D_{\rm tree}<\frac{x+y}{2}.
\end{equation}
We now consider two different cases: $z<\pi$ and $z\geq\pi$.

For partitions with $z<\pi$, all three subsystems are smaller than a semicircle, and the last ordinary entanglement saturation time is $\hat t_{\rm EE}=z/2$. The depth criterion provides a sufficient condition for delayed GM saturation, which can be expressed explicitly in terms of the subsystem sizes as
\begin{equation}
 D_{\rm tree}>\frac{z}{2}
 \quad\Longleftrightarrow\quad
 z-y<
 \frac{1}{a}\log\left[
 1+\frac{(X-1)(Y-1)}{XY+Y-2}
 \right].
 \label{eq:shape-general-criterion}
\end{equation}
This condition is always satisfied when the two largest subsystems have equal angular widths, $y=z$, since $D_{\rm tree}>y/2=z/2=\hat t_{\rm EE}$. More generally, at fixed $z$, increasing the difference between $x$ and $y$ increases the depth of the Steiner tree without changing the ordinary entanglement saturation time $\hat t_{\rm EE}=z/2$, making the depth criterion easier to satisfy. However, the condition $z<\pi$ alone does not guarantee $D_{\rm tree}>z/2$. The depth criterion provides a sufficient condition for delayed saturation. While delayed saturation has been established for the equal tripartition with three arcs of length $2\pi/3$, its validity for general tripartitions with $z<\pi$ remains to be established.

For partitions with $z\geq\pi$, the last ordinary entanglement saturation time becomes $\hat t_{\rm EE}=(x+y)/2$. Since $D_{\rm tree}<(x+y)/2=\hat t_{\rm EE}$, the depth criterion is no longer satisfied. In this case, however, a different geometric mechanism allows us to establish an upper bound on the saturation time of GM. All three boundary endpoints now lie within a single arc of angular width
\begin{equation}
 W=x+y=2\pi-z\leq\pi.
\end{equation}
The final Steiner tree is entirely contained in the region bounded by this arc and its HRT geodesic, which we refer to as short cap. Once the ordinary entanglement entropies have saturated, the entire short cap lies within the final BTZ region. As shown in App.~\ref{app:partition-cap-bounds}, one can construct an admissible achronal disk $\widetilde\Sigma$ on which the short cap is static and its bounding HRT geodesic is globally minimizing. Any competing subtree extending outside the cap can then be replaced by segments of the HRT geodesic without increasing its length. The optimization of the Steiner tree is therefore confined to the static cap, yielding
\begin{equation}
 4G_N GM^{(3)}(t)
 =4G_N GM_\infty^{(3)}
 =\delta_Y,
 \qquad t>t_{\rm EE}.
 \label{eq:shape-freeze}
\end{equation}
Consequently, for partitions with $z\geq\pi$, we obtain
\begin{equation}
 t_{\rm GM}\leq t_{\rm EE}.
 \label{eq:shape-cap-saturation}
\end{equation}
The same geometric confinement mechanism can apply to smooth-shell collapse when the short cap lies entirely within the final BTZ region. Under these conditions, the saturation of the bounding HRT geodesic confines the Steiner optimization to the static exterior, preventing GM from retaining additional dependence on the collapse history after ordinary entanglement saturation. The adjacent planar tripartition studied in \cite{Ju} admits precisely such a short cap associated with $AB$, providing a geometric explanation for the return of GM to its vacuum value around the saturation time of $S(AB)$.

In contrast, for partitions with $z<\pi$ that satisfy the depth criterion in \eqref{eq:shape-general-criterion}, the multipartite network remains sensitive to the collapse geometry after all ordinary HRT geodesics are entirely contained in the final BTZ region. The contrast between these partition configurations identifies the geometric origin of the additional history dependence of GM: the multipartite network and the ordinary HRT geodesics can probe different regions of the bulk spacetime. Whether GM retains additional sensitivity to the collapse history after ordinary entanglement saturation therefore depends on the geometry of the partition.

\subsection{Four-party genuine multi-entropy}
\label{sec:four-partite-dynamics}

The preceding analysis reveals distinct dynamical laws governing the formation and saturation of tripartite GM. A natural question is whether these laws persist when the number of parties is increased. We now investigate the early-time growth and saturation of four-party GM, focusing on how the additional junction in the bulk network and the emergence of different bipartite saturation times affect its dynamics.

We consider four consecutive arcs $A,B,C,D$ covering the boundary circle. We denote by $\Gamma_4$ the maximin length of the network separating the four regions, with one subtraction per anchor as in \eqref{eq:gm-mm-definition}. To isolate the genuine four-party contribution, we also need the six tripartitions obtained by merging two regions $i,j$, whose optimized network lengths are denoted by $Y_{ij}$. Merging adjacent arcs removes their common interface and leaves a three-terminal tree, while merging opposite arcs retains all four anchors and also allows two disjoint geodesics bounding the unmerged arcs~\cite{Anegawa}.

Writing $L_X=4G_NS(X)$, we group the ordinary bipartitions into
\begin{equation}
 B_{31}=L_A+L_B+L_C+L_D,\qquad
 B_{22}=L_{AB}+L_{AC}+L_{AD}.
\end{equation}
The geometric four-party genuine multi-entropy is then given by~\cite{IizukaLinNishida}
\begin{equation}
 \widehat G_\kappa\equiv4G_N GM^{(4)}_{\kappa}
 =\Gamma_4-\frac13\sum_{i<j}Y_{ij}
 +\kappa B_{22}+\left(\frac13-\kappa\right)B_{31}.
 \label{eq:fourdefinition}
\end{equation}
By purity, $B_{31}-B_{22}=4G_N I_3(A:B:C)$, so varying $\kappa$ changes the weight of the ordinary tripartite information~\cite{HaydenHeadrickMaloney,Anegawa}. We choose $\kappa=1/3$~\cite{FourConstraints}, for which the single-arc term $B_{31}$ drops out, and denote the resulting quantity by $\widehat G_*$.

\begin{figure}[h!]
    \centering
    \includegraphics[width=0.76\linewidth]{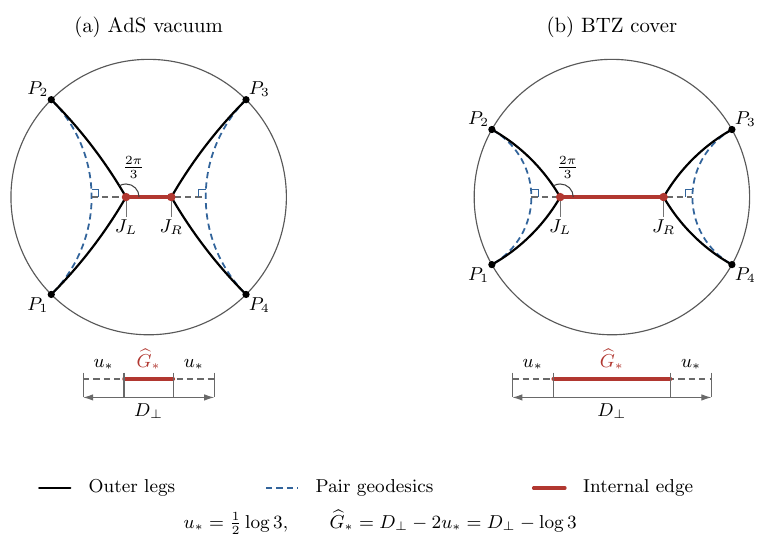}
    \caption{Geometric interpretation of four-party GM for four equal arcs in (a) the AdS vacuum and (b) the final BTZ geometry, shown in its hyperbolic cover. The four-party genuine multi-entropy $\widehat G_*$ equals the length of the internal edge (red), which is larger in BTZ than in the AdS vacuum.}
    \label{fig:four-party-static}
\end{figure}

To compare with the equal tripartition, we focus on four equal arcs, $w_A=w_B=w_C=w_D=\pi/2$. In both the initial AdS vacuum and the final static BTZ geometry, $\widehat G_*$ has a simple geometric interpretation. The shortest static tree groups the four anchors into two neighboring pairs, with the two bulk junctions lying on the common perpendicular of the geodesics joining the anchors of each pair, as illustrated in Fig.~\ref{fig:four-party-static}. Denoting the length of this perpendicular by $D_\perp$, the $2\pi/3$ junction angles fix the distance between each junction and its corresponding geodesic to $\tfrac12\log 3$. As shown in App.~\ref{app:four-static}, the bipartite and tripartite contributions in \eqref{eq:fourdefinition} cancel precisely the four outer legs, leaving the length of the internal edge connecting the two junctions,
\begin{equation}
 \widehat G_*=D_\perp-\log 3=2\operatorname{arcosh}X-\log 3,
 \qquad
 X=\begin{cases}
 \sqrt{2} & \text{in vacuum AdS},\\
 2\cosh(a\pi/4) & \text{in BTZ}.
 \end{cases}
 \label{eq:fourequalend}
\end{equation}
The quench thus leads to a net increase in four-party GM, geometrically reflected in a larger separation between the two bulk junctions.

We first examine the early-time dynamics. At early times, the shell intersects only the outer legs, whose directions already encode the positions of the bulk junctions. As in the tripartite case, the quadratic contribution $\mu\hat t^2/4$ common to all boundary ends cancels in the genuine combination, while the leading direction-dependent contribution is determined by the vacuum angular momenta of the legs. With $\mu=1+a^2$ and $a$ fixed, App.~\ref{app:four-early-time} gives
\begin{equation}
 \Delta\widehat G_*
 \equiv\widehat G_*(\hat t)-\widehat G_*(0)
 =\frac{\mu(\sqrt2-1)}{4}\,\hat t^4+O_a(\hat t^6),
 \qquad \hat t\to0^+ .
 \label{eq:four-early-main}
\end{equation}
Four-party GM therefore exhibits the same quartic growth as tripartite GM. The additional bulk junction modifies the coefficient of the leading response but leaves its power unchanged.

We next turn to the saturation dynamics. Unlike the equal tripartition, for which all ordinary entanglement entropies saturate simultaneously, the equal four-party partition introduces two distinct bipartite saturation times. Let $L_{\rm q}=L_{\rm BTZ}(\pi/2)$ and $L_{\rm h}=L_{\rm BTZ}(\pi)$ denote the stationary geodesic lengths for a quarter-circle and a semicircle, respectively. Using the results of Sec.~\ref{sec:ordinary-plateau}, we obtain the saturation times for the different bipartitions:
\begin{equation}
 \setlength{\arraycolsep}{5pt}
 \renewcommand{\arraystretch}{1.15}
 \begin{array}{c|c|c}
 \text{ordinary cuts} & \text{stationary length}
                      & \text{saturation time }\hat t\\ \hline
 A|BCD,\ B|ACD,\ C|ABD,\ D|ABC & L_{\rm q} & \pi/4\\
 AC|BD & 2L_{\rm q} & \pi/4\\
 AB|CD,\ AD|BC & L_{\rm h} & \pi/2
 \end{array}
 \label{eq:four-ordinary-times}
\end{equation}
For the reference quench with $a=1/4$, both $\Gamma_4$ and $\widehat G_*$ saturate at finite time.

To examine delayed saturation, we first compare four-party GM with the ordinary entanglement entropies that saturate at $\hat t=\pi/4$. Assuming that the three HRT lengths of each merged tripartition can be realized on a common stable disk, we derive a lower bound on the saturation deficit in App.~\ref{app:four-deficit}:
\begin{equation}
 \widehat G_*(\infty)-\widehat G_*(\hat t)
 \geq \widehat G_*(\infty)-4\log F_Y(\hat t)+2L_{\rm q}>0,
 \qquad a=\frac14,\quad \frac{\pi}{4}<\hat t\leq\frac45 .
 \label{eq:fourdeficit}
\end{equation}
Thus, four-party GM remains strictly below its final value after all four single-arc entropies and $S(AC)$ have saturated, demonstrating delayed saturation relative to the first bipartite saturation time. However, whether four-party GM continues to evolve beyond $\hat t=\pi/2$, when all ordinary entanglement entropies have saturated, remains an open question.

As in the tripartite case, the dynamical response of four-party GM also depends on the relative sizes of the subsystems. In particular, varying the relative sizes of $A$, $B$ and $C$ while keeping the combined region $ABC$ fixed can reverse the net change in four-party GM under the same quench, even though the ordinary entanglement entropy $S(ABC;\hat t)$ follows exactly the same evolution.

\subsection{Markov gap}
\label{sec:geo-thin-gap}

Having investigated the dynamical evolution of genuine multi-entropy, we now turn to the Markov gap and examine whether it exhibits a similar separation of time scales from ordinary entanglement entropy. While the Steiner tree treats the three regions $A$, $B$ and $C$ on an equal footing, the Markov gap characterizes the correlation structure of the reduced state $\rho_{AB}$ after tracing out $C$. Its holographic description involves the entanglement wedge cross section (EWCS), which probes the interior geometry of the entanglement wedge of $AB$. We are particularly interested in whether the EWCS continues to evolve after the mutual information has saturated.

The reflected entropy $S_R(A:B)$ is the entropy of $AA^*$ in the canonical purification $|\sqrt{\rho_{AB}}\rangle$ on $ABA^*B^*$, where $A^*$ and $B^*$ are copies of $A$ and $B$~\cite{DuttaFaulkner}. The Markov gap is defined as the difference between the reflected entropy and the mutual information~\cite{ZouTripartite,HaydenParrikarSorce},
\begin{equation}
 h(A:B)=S_R(A:B)-I(A:B)=I(A:B^*|B).
 \label{eq:markov-cmi}
\end{equation}
The last equality follows from $S(BB^*)=S(AA^*)$ and $S(ABB^*)=S(A^*)=S(A)$ in the canonical purification. At leading semiclassical order, we use $S_R=2L_{\rm EW}/(4G_N)$~\cite{DuttaFaulkner}, where $L_{\rm EW}$ is the renormalized length of the EWCS with the same cutoff as the ordinary geodesics. The resulting Markov gap is
\begin{equation}
 h(A:B)=\frac{2L_{\rm EW}-L_A-L_B+L_{AB}}{4G_N}.
\end{equation}
Once the mutual information has saturated, the subsequent evolution of the Markov gap is entirely governed by that of the EWCS.

\begin{figure}[h!]
 \centering
 \includegraphics[width=0.38\textwidth]{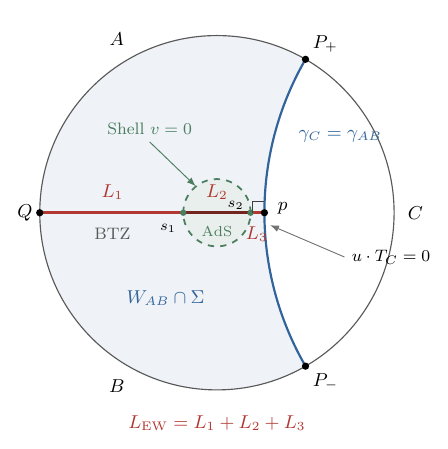}
 \caption{Geometric illustration of the entanglement wedge cross section (red) for adjacent regions $A$ and $B$. The cross section extends from their common boundary endpoint $Q$ to a point $p$ on the HRT geodesic $\gamma_{AB}=\gamma_C$ (blue), satisfying the orthogonality condition at $p$. The two intersections $s_1$ and $s_2$ with the infalling shell (green dashed curve) divide the cross section into three segments, with $L_{\rm EW}=L_1+L_2+L_3$, where $L_1$ and $L_3$ lie in the BTZ region and $L_2$ lies in the vacuum AdS region.}
 \label{fig:ewcs-geometry}
\end{figure}

Following the relative maximin prescription~\cite{HeadrickHubeny}, we first minimize the length of a cut separating $A$ from $B$ on each achronal Cauchy slice of the entanglement wedge and then maximize this minimum over the slices. Assuming a stable relative maximin surface and preservation of relative homology under null projection, $L_{\rm EW}$ is given by the length of the shortest regular extremal cut. As illustrated in Fig.~\ref{fig:ewcs-geometry}, for adjacent arcs, the cut starts at their common boundary endpoint $Q$ and ends freely on the HRT geodesic $\gamma_{AB}=\gamma_C$. Extremizing with respect to the position of the free endpoint requires the cut to meet $\gamma_C$ orthogonally~\cite{HaydenParrikarSorce}.

For three equal arcs at $a=1/4$, we will show that the EWCS continues to grow after the mutual information has saturated, and explain how this delayed saturation arises from its two intersections with the infalling shell.

\subsubsection{Early-time growth and delayed saturation for three equal arcs}

We first examine the early-time growth of the Markov gap for three equal arcs, for which all choices of the pair are equivalent. Purity and cyclic symmetry give $I(A:B)=S(C)$. Writing $L_C=4G_NS(C)$, we obtain
\begin{equation}
 4G_N h=2L_{\rm EW}-L_C.
 \label{eq:quantities}
\end{equation}
At early times, the universal quadratic contributions to $2L_{\rm EW}$ and $L_C$ cancel, while the radial position of the turning point of $\gamma_C$ first changes at fourth order. Defining $\Delta h=h(\hat t)-h(0)$, we obtain on the branch continuous from the vacuum
\begin{equation}
 4G_N\Delta h
 =\frac{5\mu}{24}\hat t^4+O_a(\hat t^6),
 \label{eq:markov-early-growth}
\end{equation}
as derived in App.~\ref{app:gap-early}. The Markov gap thus exhibits the same quartic growth law as GM, originating from the cancellation of the universal quadratic response of the near-boundary geometry.

We next investigate the evolution of the Markov gap beyond the saturation of ordinary entanglement entropy. For three equal arcs, the mutual information saturates at $\hat t=\theta=\pi/3$, after which
\begin{equation}
 L_C=L_s=L_{\rm BTZ}(2\theta),\qquad \hat t\geq\theta.
\end{equation}
Any subsequent evolution of the Markov gap is therefore entirely governed by the reflected entropy. The geometry on the two sides of $\gamma_C$ explains why the EWCS can continue to grow after the mutual information has saturated. On the $C$ side, the short cap is already static. On the $AB$ side, the symmetric cut runs from $Q$ through the center of vacuum AdS and back out to the turning point of $\gamma_C$. For $\hat t>\theta$, both endpoints lie in BTZ, at advanced times $\hat t$ and $\hat t-\theta$, respectively. Nevertheless, a segment of the cut still lies in the vacuum as long as the radial solution crosses the shell twice. Matching the three segments across the two shell crossings, as detailed in App.~\ref{app:relative-optimality}, we obtain
\begin{equation}
 \begin{aligned}
 L_{\rm rad}(\hat t)&=\log\frac{N_+(\hat t)N_-(\hat t)}{2a^3\sinh U},\qquad U=a\theta,\\
 N_\pm(\hat t)&=\mu\cosh(a\hat t\pm U/2)-(1-a^2)\cosh(U/2).
 \end{aligned}
 \label{eq:geo-ew-closed}
\end{equation}
For $a=1/4$, the comparison with competing cuts ending away from the turning point of $\gamma_C$ establishes that the radial cut remains optimal throughout the interval $\pi/3<\hat t<13/10$ (App.~\ref{app:relative-optimality}). Since the cut meets $\gamma_C$ orthogonally, sliding its endpoint along this geodesic gives no first-order change in length. The time derivative of its length arises from the two shell crossings, whose contributions are both positive despite the opposite signs of $dv/d\sigma$, as shown in App.~\ref{app:relative-optimality}. We therefore obtain
\begin{equation}
 L_{\rm EW}=L_{\rm rad},\qquad
 4G_N\partial_{\hat t}h=2\partial_{\hat t}L_{\rm rad}>0,
 \qquad \frac{\pi}{3}<\hat t<\frac{13}{10}.
 \label{eq:geo-gap-window}
\end{equation}
Thus, the Markov gap continues to grow after the mutual information has saturated, reflecting the continued evolution of the geometry probed by the EWCS. The growth of $S_R(A:B)$ distinguishes reduced states with identical $S(A)$, $S(B)$ and $S(AB)$ that cannot be related by local unitary (LU) transformations $U_A\otimes U_B$, since such transformations act locally across $AA^*|BB^*$ in the canonical purification and hence preserve the reflected entropy. The continued growth of the EWCS thus reveals the evolution of LU-invariant correlation properties that remain invisible to ordinary entanglement entropies.

Finally, we examine the saturation value and saturation time of the Markov gap. In the final BTZ geometry, the EWCS is given by the shortest perpendicular from $Q$ to a lift of $\gamma_C$ on the $AB$ side. The two endpoints of this lift are at angular separations $2\theta$ and $4\theta$ from $Q$, yielding the static length $L_{\rm stat}=\log[2\sinh(2U)/a]$. Substituting this result into the geometric expression for the Markov gap, we obtain the saturation value
\begin{equation}
 4G_N h_\infty =2\log(4\cosh U).
 \label{eq:geo-gap-final}
\end{equation}
Relative to the vacuum value $4G_N h_{\rm vac}=2\log 2$~\cite{ZouTripartite}, the net increase satisfies $h_\infty-h_{\rm vac}=2(GM^{(3)}_\infty-GM^{(3)}_{\rm vac})$ and scales as $S_{\rm BH}/3$ in the large-$a$ limit.

To bound the saturation time $t_h$ of the Markov gap, we employ the same geometric strategy as for tripartite GM. By constructing a radial trial cut on every admissible slice of the entanglement wedge, we obtain an upper bound $L_{\rm EW}\leq L_{\rm rad}$. As long as this upper bound lies below the static length, the Markov gap cannot reach its saturation value. The first contact of the upper bound with the static length therefore gives a lower bound on the saturation time,
\begin{equation}
 L_{\rm rad}(\hat t_c)=L_{\rm stat},\qquad
 t_h\geq R\hat t_c.
 \label{eq:gap-contact-main}
\end{equation}
For $a=1/4$, we obtain $\hat t_c\simeq1.451$. Although the static perpendicular first lies entirely in the BTZ region at $\hat t\simeq1.389$, the radial trial cut provides a strictly smaller upper bound on the EWCS until $\hat t_c$. At sufficiently late times, the static perpendicular becomes the minimizing cut on a suitable wedge slice, establishing finite-time saturation. Both the Markov gap and tripartite GM therefore saturate later than ordinary entanglement entropy, while their relative saturation times remain undetermined.

\subsubsection{Relative subsystem sizes and the entanglement wedge transition}

For unequal arcs, permuting the three regions leaves $GM^{(3)}$ unchanged but changes which wedge we probe~\cite{IizukaNishida}. To see how this affects $h(A:B)$, we vary the width $w_C$ of the region traced out and denote the larger of $w_A,w_B$ by $y_s$.

If $w_C>\pi$, the wedge of $AB$ is a short cap and the Markov gap returns to its vacuum value by $t_{\rm EE}$. If $w_C<\pi$, the cross section lies on the long side of $\gamma_C$. Its length then involves the span $2\pi-y_s$, whereas the ordinary entropy of the larger member of the pair uses $\min(y_s,2\pi-y_s)$. Using $f(w)=\log[\sinh(aw/2)/a]$ from Sec.~\ref{sec:partition}, the contributions associated with the other angular spans cancel in the Markov gap, leaving
\begin{equation}
 4G_N h_\infty(A:B)
 =2\left[\log 2+f(2\pi-y_s)-f\bigl(\min(y_s,2\pi-y_s)\bigr)\right],
 \qquad w_C<\pi.
 \label{eq:shape-gap-static}
\end{equation}
The two remaining spans differ only for $y_s<\pi$. Subtracting the vacuum value $4G_N h_{\rm vac}=2\log 2$, we obtain the net change $\Delta_\infty h=h_\infty-h_{\rm vac}$,
\begin{equation}
 4G_N\Delta_\infty h(A:B)=
 \begin{cases}
 2\bigl[f(2\pi-y_s)-f(y_s)\bigr],&w_C<\pi,\quad y_s<\pi,\\[5pt]
 0,&w_C>\pi\ \text{or}\ y_s\geq\pi.
 \end{cases}
 \label{eq:shape-gap-final-general}
\end{equation}

The change of wedge is particularly sharp at $w_C=\pi$. As $w_C$ increases through $\pi$ with $w_A=w_B$, the two competing HRT lengths agree at the transition, but the larger angular separation from $Q$ to the lifted endpoints changes from $3\pi/2$ to $\pi/2$. The final GM remains continuous across $w_C=\pi$, whereas the Markov gap exhibits a \emph{discontinuous transition} associated with the change of entanglement wedge,
\begin{equation}
 \lim_{w_C\to\pi^-}4G_N h_\infty
 =2\log\!\left[\frac{2\sinh(3a\pi/4)}{\sinh(a\pi/4)}\right],
 \qquad
 \lim_{w_C\to\pi^+}4G_N h_\infty=2\log 2.
 \label{eq:shape-halflimits}
\end{equation}
At $w_C=\pi$, the two degenerate HRT geodesics define distinct entanglement wedges with different EWCS lengths. Resolving the value of the Markov gap at the transition requires a careful treatment of the competition between the corresponding replica saddles~\cite{AkersReflectedPage}.

\begin{figure}[h!]
 \centering
 \includegraphics[width=.90\linewidth]{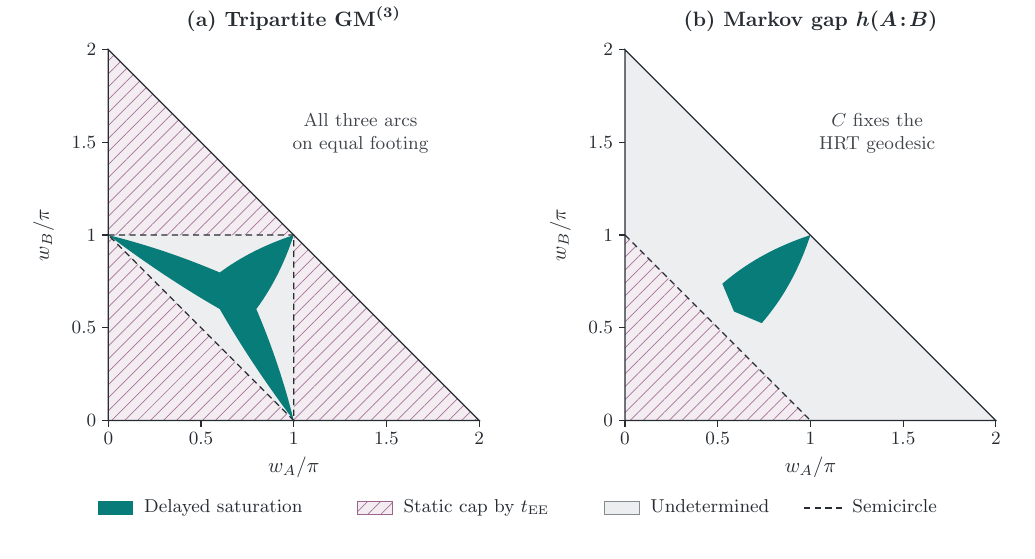}
 \caption{Dependence of delayed saturation on the relative sizes of the three regions for (a) tripartite GM and (b) the Markov gap $h(A:B)$ at $a=1/4$, with $w_C=2\pi-w_A-w_B$. Teal regions indicate partitions for which the corresponding quantity saturates later than ordinary entanglement entropy, while hatched regions indicate partitions for which it saturates no later than $t_{\rm EE}$. Gray regions indicate partitions for which our geometric criteria do not determine which of $t_{\rm EE}$, $t_{\rm GM}$, and $t_h$ is the latest saturation time. Dashed lines correspond to partitions in which one of the three regions is a semicircle.}
 \label{fig:partition-memory}
\end{figure}

Figure~\ref{fig:partition-memory} summarizes the dependence of delayed saturation on the relative sizes of the three regions for both tripartite GM and the Markov gap. The distinct regions of delayed saturation reflect the different ways in which their associated geometric configurations probe the evolving bulk geometry.

\section{Multipartite geometric memory of black hole formation}
\label{sec:histories}

The thin-shell results show that, depending on the relative sizes of the subsystems, multipartite entanglement can continue to evolve after all ordinary entanglement entropies have saturated. While the HRT geodesics are confined to the final BTZ exterior, the Steiner tree and the EWCS can still probe the collapse geometry. This provides a new setting for exploring how nonlocal boundary observables~\cite{BalasubramanianRoss1999,Fidkowski2003} encode information about the dynamical bulk geometry beyond the final static black hole exterior \cite{HubenyMaxfield,AnousChannels}. We are thus led to a more fundamental question: how much information about the formation of the black hole is retained in multipartite entanglement, and how is this information encoded?

To address this question, we vary the time profile of energy injection while keeping the initial state and final black-hole mass fixed. We first establish that delayed saturation persists for finite-duration quenches and identify its geometric origin. We then develop a geometric response framework for GM to determine which features of the injection history remain distinguishable after ordinary entanglement entropy saturation. Finally, we investigate how this history information is encoded in the GM time evolution, how much independent information can be reconstructed, and what limits the reconstruction of the underlying injection profile.

\subsection{Finite-duration quenches: geometric mechanism of delayed saturation}
\label{sec:smooth-dynamics}

We first investigate whether the delayed saturation of multipartite entanglement persists when energy is injected over a finite time interval. For a given collapse history described by $M_\tau(v)$, our aim is to determine the time evolution of GM after ordinary entanglement entropy saturation and identify the geometric mechanism underlying its continued sensitivity to the collapse geometry. Following the studies of finite-thickness shells in AdS--Vaidya geometries~\cite{Abajo-Arrastia:2010ajo, HubenyMaxfield}, we consider the smooth mass function $M_\tau(v)=\mu F(v/\tau)$ introduced in \eqref{eq:profile}, with energy injection confined to the interval $0<v<\tau$.
 
We define the normalized energy flux and its mean as
\begin{equation}
 \rho(v)\,dv=\frac{dM(v)}{\mu},\qquad
 \int\rho(v)\,dv=1,\qquad
 \bar v=\int v\rho(v)\,dv .
 \label{eq:history-flux-moments}
\end{equation}
The corresponding physical mean injection time and duration are $R\bar v$ and $R\tau$, respectively. For a smooth injection profile, $\rho_{\rm sm}(v)=F'(v/\tau)/\tau$, so that integration by parts gives $\bar v=\tau\left[1-\int_0^1F(y)\,dy\right]$. We first focus on centered injection profiles satisfying
\begin{equation}
 \int_0^1F(y)\,dy=\frac12,
 \qquad \bar v=\frac{\tau}{2}.
\end{equation}
This condition is satisfied, in particular, by reflection-symmetric profiles with $F(1-y)=1-F(y)$. To focus on the effects of the temporal distribution of energy injection without changing the subsystem geometry, we retain the equal tripartition with angular widths $2\theta=2\pi/3$ used in the thin-shell calculation.

For a finite-duration quench, the geometry becomes static outside the shell at $v=\tau$. Recall that the minimum advanced time along the static HRT geodesic is $v_{\min}=\hat t-\theta$. The entire geodesic therefore lies in the final BTZ region once $\hat t\geq\theta+\tau$. To determine the actual saturation time, we compare the static geodesic with competing geodesics that still extend into the time-dependent geometry. Let $\eta$ be the proper length of such a geodesic between its two crossings of $v=\tau$. As shown in App.~\ref{app:hrt-smooth}, its renormalized length satisfies
\begin{equation}
 L_{\rm cross}^{\rm ren}\geq
 2\log\frac{\sinh[a(\hat t-\tau)]}{a}
 +2\log\cosh(\eta/2).
\end{equation}
For $\hat t\geq\theta+\tau$, this length is strictly greater than that of the shortest static BTZ geodesic whenever $\eta>0$. At earlier times, projecting the static geodesic onto the admissible maximin slices gives a strictly smaller length, as demonstrated in App.~\ref{app:geometric-bounds}. The entanglement entropy therefore reaches its final value precisely at $\hat t=\theta+\tau$:
\begin{equation}
 L_X=L_s=2\log\frac{\sinh(a\theta)}{a},
 \qquad
 \hat t\geq\hat t_{\rm EE}=\theta+\tau,
 \qquad X=A,B,C .
 \label{eq:smooth-ordinary-plateau}
\end{equation}
By purity, all bipartite entanglement entropies of the tripartition and the mutual information between any two subsystems remain constant thereafter. The physical saturation time is thus
\begin{equation}
 t_{\rm EE}=\ell+R\tau,
\end{equation}
where $\ell=R\theta$ is half the subsystem length. This agrees with the saturation-time relation obtained in the linear-response regime in \cite{LokhandeOlingPedraza}. For the class of mass profiles considered here, the saturation time depends only on the end of energy injection and the subsystem size. Relative to an instantaneous quench at $v=0$, the finite injection duration delays EE saturation by $R\tau$. This simple shift does not necessarily apply to GM, whose saturation dynamics exhibit a more complex dependence on the temporal distribution of energy injection within the shell.

\begin{figure}[htbp]
 \centering
 \includegraphics[width=0.90\linewidth]{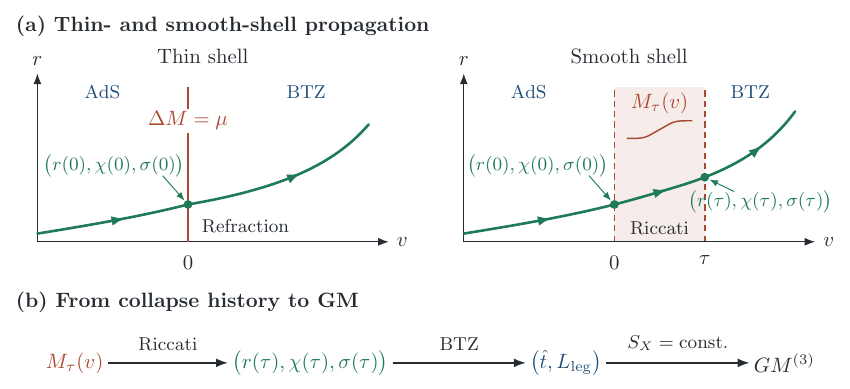}
 \caption{Geometric mechanism underlying the history dependence of GM. (a) Instantaneous refraction across a thin shell and continuous propagation of radial geodesic data through a smooth shell. (b) The collapse history determines the terminal geodesic data for fixed initial data, which are subsequently related to the boundary time and renormalized leg length.}
 \label{fig:shell-mechanism}
\end{figure}

We now examine whether GM continues to grow after ordinary entanglement entropy saturation when the energy is injected over a finite time interval. As in the thin-shell geometry, the rotationally symmetric Steiner tree consists of three radial legs meeting at the centre of the pre-quench AdS geometry. While the ordinary HRT geodesics lie entirely in the final BTZ region after $\hat t_{\rm EE}=\theta+\tau$, the radial legs of the Steiner tree can still extend through the entire injection layer. To determine the evolution of this configuration, we integrate the radial geodesic equations through the injection layer and match the solution to the initial AdS and final BTZ geometries. Let $\sigma$ denote the proper length measured from the junction along one leg, and parametrize the leg by the advanced time $v$. Defining
\begin{equation}
 \chi=\frac{d\sigma}{dv}=\sigma'
 =\sqrt{2r'-r^2-1+M_\tau(v)},
\end{equation}
where a prime denotes differentiation with respect to $v$, the radial geodesic equations become
\begin{equation}
 r'=\frac12\bigl(r^2+\chi^2+1-M_\tau(v)\bigr),\qquad
 \chi'=r\chi.
 \label{eq:geo-thick-radial}
\end{equation}
Introducing the auxiliary variables $X_\pm(v)=r\pm\chi$, we decouple the radial geodesic equations into two independent Riccati equations of the same form,
\begin{equation}
 X_\pm'(v)=\frac12\bigl(X_\pm^2+1-M_\tau(v)\bigr).
 \label{eq:geo-thick-riccati}
\end{equation}
The leg in the initial AdS region lies at constant global AdS time. Denoting the radius at which the radial leg enters the injection layer by $s$, we have the following initial data at the entrance of the injection layer ($v=0$):
\begin{equation}
 r(0)=s,\qquad \chi(0)=\sqrt{1+s^2},\qquad
 \sigma(0)=\operatorname{arsinh}s,\qquad X_{\pm}(0)= s \pm \sqrt{1+s^2}.
\end{equation}
The Riccati equations govern the propagation of the radial geodesic data through the smooth shell, evolving the initial data $\{s,\sqrt{1+s^2},\operatorname{arsinh}s\}$ at the entrance of the injection layer ($v=0$) to the corresponding data $\{r_\tau,\chi_\tau,\sigma_\tau\}$ at its exit ($v=\tau$). As illustrated in Fig.~\ref{fig:shell-mechanism}(a), this continuous evolution through the injection layer replaces the discontinuous shell-crossing matching conditions \eqref{eq:thin-shell-refraction} used in the thin-shell geometry. In the thin-shell geometry, the matching conditions across the shell are determined by the instantaneous mass jump $\mu=1+a^2$ and the geodesic data at the crossing. In the smooth-shell geometry, the propagation of geodesic data through the injection layer depends on the entire mass profile $M_\tau(v)$. For fixed initial geodesic data at $v=0$, the effects of different collapse histories on the radial leg are \emph{fully encoded} in its terminal data at $v=\tau$.\footnote{Although the effects of the collapse history on the subsequent geodesic evolution are fully encoded in the terminal data at $v=\tau$, this does not imply that the entire collapse history (i.e., the full mass profile $M_\tau(v)$) can be uniquely reconstructed from these data. This naturally motivates our subsequent transfer-matrix analysis of how much information about the collapse history can be extracted from GM.} Consequently, even for collapse processes with the same initial AdS geometry and final black-hole mass, different temporal distributions of energy injection can lead to different terminal geodesic data. The subsequent analytical evolution in the final BTZ region relates these data to the boundary time $\hat t$ and the renormalized leg length $L_{\rm leg}$. Unlike the ordinary HRT geodesics after saturation, the radial legs of the Steiner tree can retain information about the collapse geometry through their propagation across the injection layer. Within the regime of maximin optimality of the symmetric radial network, this difference in geometric support provides the basis for the continued evolution of GM after ordinary entropy saturation, as schematically illustrated in Fig.~\ref{fig:shell-mechanism}(b).

Once the radial leg enters the final BTZ region at $v=\tau$, its remaining length and the corresponding boundary time can be obtained analytically. In the final BTZ region, we introduce
\begin{equation}
 T(X_+(v))=\frac1a\log\frac{X_+(v)+a}{X_+(v)-a},\qquad
 z(v)=\frac{X_+^2(v)-a^2}{2\chi(v)}=r+\frac{dr}{d\sigma}.
\end{equation}
Integrating the Riccati equation for $X_+$ and using $dz/d\sigma=z$, we obtain the boundary time and renormalized leg length in terms of the geodesic data at the end of energy injection ($v=\tau$):
\begin{equation}
 \hat t=\tau+T(X_+(\tau)),\qquad
 L_{\rm leg}=\sigma(\tau)-\log z(\tau).
 \label{eq:smooth-leg-matching}
\end{equation}
Here $T(X_+(\tau))$ is the advanced-time interval required for the radial leg to reach the asymptotic boundary from the end of the injection layer, and $-\log z(\tau)$ is the renormalized length of the corresponding BTZ segment. Since the boundary time $\hat t$ decreases monotonically with the entry radius $s$ along the regular radial branch, the radial leg at a prescribed boundary time can be determined by a one-dimensional shooting method using \eqref{eq:smooth-leg-matching}.

As in the thin-shell calculation, the radial comparison on arbitrary admissible achronal disks gives $\Gamma_{\rm mm}\leq 3L_{\rm leg}$, while the opposite inequality is obtained by angular calibration on the disk constructed by rotating the radial leg, provided that $r(\sigma)\geq\sigma$ (see App.~\ref{app:radial-dynamics}). For centered smooth injection profiles with $\bar v=\tau/2$, taking $a=1/4$ and $\tau=1/200$, this condition is satisfied throughout the time interval $\theta+\tau<\hat t<217/200$ beyond ordinary entropy saturation. Within this interval, the genuine multi-entropy is given by
\begin{equation}
 4G_N GM^{(3)}
 =3L_{\rm leg}-\frac32 L_s, \qquad L_s=L_{\rm BTZ}(2\theta) =2\log\frac{\sinh(a\theta)}{a}.
\end{equation}
Having established the maximin optimality of the symmetric radial network, we can now determine the time evolution of GM for a fixed collapse history $M_\tau(v)$. In particular, its growth rate after ordinary entropy saturation has a direct relation to the infalling energy flux. To see this, consider a shift of the boundary time by $\delta\hat t$, which is equivalent to replacing $M_\tau(v)$ by $M_\tau(v+\delta\hat t)$ while keeping the boundary endpoints fixed. Since the Steiner tree extremizes the total length, only the metric variation contributes at first order. For each radial leg, we obtain
\begin{equation}
 \partial_{\hat t}L_{\rm leg}
 =\frac12\int_0^\tau
 \frac{M_\tau'(v)}{\chi(v;\hat t)}\,dv
 \equiv e_\tau>0.
\end{equation}
Since the ordinary entanglement entropies are already constant, the growth rate of GM under a fixed collapse history $M_\tau(v)$ is therefore \footnote{Here we study the time evolution of GM for a fixed collapse history, characterized by $\left.\partial_{\hat t}GM^{(3)}\right|_{M_\tau}$. This should be distinguished from the functional response $\left.\delta GM^{(3)}(\hat t)/\delta M(v)\right|_{\hat t}$, which characterizes the sensitivity of GM to different collapse histories at a fixed boundary time and will be investigated in the next subsection.}
\begin{equation}
 4G_N\left.\frac{\partial GM^{(3)}}{\partial\hat t}\right|_{M_\tau}
 =3e_\tau
 =\frac32\int_0^\tau
 \frac{M_\tau'(v)}{\chi(v;\hat t)}\,dv>0,
 \qquad \theta+\tau<\hat t<\frac{217}{200}.
 \label{eq:geo-G2}
\end{equation}
Thus, GM can continue to grow after all ordinary entanglement entropies have saturated, even when the energy injection takes place over a finite time interval. More importantly, the continued growth of GM originates from the portion of the Steiner tree that still probes the infalling matter, whereas the ordinary HRT geodesics are already confined to the final BTZ region. This reveals the geometric mechanism through which GM can remain sensitive to the collapse history after ordinary entanglement entropies have lost their sensitivity to it.

In smooth-shell collapse, the Markov gap, like GM, continues to grow after ordinary entanglement entropy has saturated. Under the relative-maximin assumptions stated in Sec.~\ref{sec:geo-thin-gap}, we establish its strict monotonic growth over a finite time interval following entropy saturation. For $a=1/4$ and $\tau=1/200$, we obtain
\begin{equation}
 h(\hat t_2)>h(\hat t_1),\qquad \theta+\tau<\hat t_1<\hat t_2<\frac{217}{200}.
 \label{eq:geo-G4}
\end{equation}
Thus, both GM and the Markov gap can continue to evolve after all ordinary entanglement entropies have saturated. Their continued access to the collapse geometry provides the geometric basis for probing the formation history of the black hole beyond ordinary entanglement entropies.

The above analysis focuses on the time evolution of GM for a fixed collapse history, characterized by $\left.\partial_{\hat t}GM^{(3)}\right|_M$. It provides a qualitative geometric understanding of why GM remains sensitive to the collapse history after ordinary entropy saturation. However, the nature and amount of the history information accessible through GM remain to be determined. This motivates two further questions:
\begin{itemize}
 \item \textbf{History sensitivity:} Which features of the energy-injection history can GM distinguish when different collapse histories are compared at a fixed boundary time? To answer this question, we study the functional response $\left.\delta GM^{(3)}(\hat t)/\delta M(v)\right|_{\hat t}$.
 \item \textbf{History reconstruction:} How much independent information about the collapse history can be reconstructed from the full time evolution of GM, and what are the limitations of such reconstruction?
\end{itemize}
We address these two questions in the next two subsections, respectively. An analogous response analysis can be developed for the Markov gap.

\subsection{Geometric response and history sensitivity of GM}
\label{sec:history-matched}

The preceding analysis identifies the geometric mechanism by which GM can continue to evolve after ordinary entropy saturation for a given collapse history. We now vary the collapse history at fixed boundary time and ask which properties of the energy-injection history remain accessible through GM. Our approach is to derive the response of GM to variations in the injection profile and then identify how the mathematical structure of the response kernel determines its sensitivity to different aspects of the injection history.

\subsubsection{Geometric response to energy redistribution}
\label{sec:history-response}

We fix the initial AdS vacuum, the final black-hole mass, the boundary radius $R$ and the equal tripartition, while varying the nondecreasing mass profile $M(v)$. All energy injection takes place within a common interval $[0,\tau]$, with $M(v)=0$ before this interval and $M(v)=\mu$ after it. The actual injection duration $\tau_{\rm inj}\leq\tau$, defined as the length of the smallest interval containing the support of the energy flux, may differ between histories. For $\hat t\geq\theta+\tau$, the ordinary entanglement entropies have reached their common final values, as established in App.~\ref{app:hrt-smooth}. Thus, for two different collapse histories $M_1$ and $M_2$,
\begin{equation}
 S_{1,X}(\hat t)=S_{2,X}(\hat t)=S_X^{\rm final},
 \qquad X\subseteq\{A,B,C\},
 \label{eq:history-common-entropies}
\end{equation}
where $S_{i,X}$ is the entropy of the union of the subsystems in $X$ for history $i$. We introduce the normalized GM $g=GM^{(3)}/c$, where $c=3/(2G_N)$ is the Brown--Henneaux central charge~\cite{BrownHenneaux}, and denote the difference between histories at fixed boundary time by $\Delta_{\rm hist}g=g_2-g_1$, in contrast to $\Delta_t g$, which describes the time evolution of a single history.

To determine how the collapse geometry enters $\Delta_{\rm hist}g$, we first consider an infinitesimal variation of $M(v)$ at fixed boundary time on the common ordinary entropy plateau. We work within the regime in which the symmetric radial Steiner tree is maximin optimal. Since the network extremizes its total length, the first-order contribution from its displacement vanishes at fixed boundary anchors. The ordinary entropy subtraction is also unchanged. The response of GM therefore follows from the explicit metric variation along the unperturbed network, yielding the \emph{mass response kernel}:\footnote{An analogous response formula holds for the Markov gap along a regular extremal cross-section branch, $4G_N\delta h=\int_{\gamma_{\rm EW}}\delta M(v)(dv/d\sigma)^2d\sigma$.}
\begin{equation}
 \delta g(\hat t)=\frac14\int_0^\tau\frac{\delta M(v)}{\chi(v;\hat t)}\,dv,\qquad
 K_M(v;\hat t)=\left.\frac{\delta g(\hat t)}{\delta M(v)}\right|_{\hat t}=\frac{1}{4\chi(v;\hat t)}.
 \label{eq:history-kernel}
\end{equation}
Here $K_M$ describes the geometric sensitivity of the optimized GM to changes in the cumulative mass at different advanced times along the Steiner tree.

The mass function records the cumulative energy, whereas the information of interest is the temporal distribution of the injected energy itself. We therefore express the response in terms of the normalized energy flux $\rho(v)=M'(v)/\mu$ defined in \eqref{eq:history-flux-moments}, with $\int_0^\tau\rho(v)\,dv=1$. Instantaneous injections are also included, with $\rho(v)=\delta(v-v_0)$. Since energy deposited at time $y$ changes the mass at all subsequent advanced times, a redistribution at fixed total energy gives $\delta M(v)=\mu\int_0^v\delta\rho(y)\,dy$. Substituting into \eqref{eq:history-kernel} and exchanging the order of integration, we obtain
\begin{equation}
 \delta g(\hat t)=\frac{\mu}{4}\int_0^\tau H(y;\hat t)\,\delta\rho(y)\,dy,\qquad
 H(y;\hat t)=\int_y^\tau\frac{dv}{\chi(v;\hat t)}=4\int_y^\tau K_M(v;\hat t)\,dv.
 \label{eq:history-weight}
\end{equation}
The \emph{energy-injection response kernel} $H(y;\hat t)$ is the cumulative geometric weight assigned to energy deposited at time $y$. Its dependence on $y$ encodes how redistributing energy changes the geometry sampled by the Steiner tree. In particular, the radial equation $\chi'=r\chi$ in \eqref{eq:geo-thick-radial} gives
\begin{equation}
 H'(y;\hat t)=-\frac{1}{\chi(y;\hat t)}<0,
 \qquad H''(y;\hat t)=\frac{r(y;\hat t)}{\chi(y;\hat t)}>0,
 \label{eq:history-convexity}
\end{equation}
where primes on $H$ denote derivatives with respect to the injection time $y$ at fixed observation time $\hat t$. These properties follow directly from the geometry of the radial leg and will be used below to order different injection histories.

To extend this infinitesimal response to histories that differ by a finite amount, we interpolate between their mass profiles,
\begin{equation}
 M_\lambda(v)=(1-\lambda)M_1(v)+\lambda M_2(v),
 \qquad 0\leq\lambda\leq1,
\end{equation}
with $\rho_\lambda=(1-\lambda)\rho_1+\lambda\rho_2$. This interpolation preserves the nonnegativity of the flux, the initial and final masses and the common ordinary entropy plateau. To apply the response formula to the optimized GM throughout the interpolation, the symmetric radial tree must remain maximin optimal. For the admissible histories considered here, there exists a common calibrated regime in which the symmetric radial tree remains maximin optimal throughout the interpolation.\footnote{For $a=1/4$ and $\tau\leq0.03$, the uniform calibration holds within $1.06\leq\hat t\leq1.08$, subject to $\hat t\geq\theta+\tau$.} Denoting by $g_\lambda$ and $H_\lambda$ the GM and the kernel evaluated on the interpolating geometry, respectively, and writing $\Delta\rho=\rho_2-\rho_1$, we obtain from \eqref{eq:history-weight} 
\begin{equation}
 \frac{dg_\lambda(\hat t)}{d\lambda}=\frac{\mu}{4}\int_0^\tau H_\lambda(y;\hat t)\Delta\rho(y)\,dy,\qquad
 H_\lambda(y;\hat t)=\int_y^\tau\frac{dv}{\chi_\lambda(v;\hat t)}.
 \label{eq:hist-fluxder}
\end{equation}
Integrating along the interpolation yields the exact finite-history response
\begin{equation}
 \Delta_{\rm hist}g(\hat t)=g_2(\hat t)-g_1(\hat t)=\frac{\mu}{4}\int_0^1d\lambda\int_0^\tau dy\,H_\lambda(y;\hat t)\Delta\rho(y).
 \label{eq:history-finite-difference}
\end{equation}
The dependence of $H_\lambda$ on the interpolating geometry retains the nonlinear response to changes in the collapse history. Eq.~\eqref{eq:history-finite-difference} thus provides a common framework for relating the mathematical properties of the geometric kernel $H_\lambda(y;\hat t)$ to the history information accessible through GM.

\subsubsection{History sensitivity from the structure of the response kernel}
\label{sec:history-kernel-consequences}

We now examine which features of the injection history can be distinguished through this geometric response. The monotonicity of the kernel controls the ordering of injection times, its strict convexity controls mean-preserving changes in temporal spread, and its nonpolynomial structure determines the sensitivity to redistributions that preserve any prescribed finite set of moments. Throughout this analysis we remain on the common ordinary entropy plateau within the calibrated regime, so every nonzero difference in GM distinguishes different histories with identical ordinary entanglement entropies.

\paragraph{Monotonicity: ordering of injection times.}
The negative derivative $H'(y;\hat t)<0$ assigns a larger response weight to earlier energy deposition. Energy injected earlier modifies the geometry along a longer advanced-time interval of the Steiner tree, producing a greater cumulative response. To turn this observation into a comparison of finite histories, consider two mass profiles satisfying $M_2(v)\geq M_1(v)$ throughout $[0,\tau]$. This condition means that at every intermediate time, the cumulative energy deposited in the second history is no smaller than that in the first, so that energy is injected earlier in the second history. Along the interpolation, the infinitesimal mass variation is given by
\begin{equation}
 \delta M_\lambda(v)=[M_2(v)-M_1(v)]\,d\lambda.
\end{equation}
Substituting this variation into the mass response formula \eqref{eq:history-kernel}, we obtain
\begin{equation}
 \frac{dg_\lambda}{d\lambda}=\frac14\int_0^\tau\frac{M_2(v)-M_1(v)}{\chi_\lambda(v;\hat t)}\,dv\geq0.
 \label{eq:history-timing-order}
\end{equation}
Since $\chi_\lambda>0$, integration over $\lambda$ gives $g_2(\hat t)>g_1(\hat t)$ for distinct histories satisfying this ordering. A simple realization is obtained by shifting an entire injection pulse to earlier times while preserving its shape, duration and total injected energy. Specifically, for an advance $\Delta v>0$ such that both pulses still remain within the common interval $[0,\tau]$, we have
\begin{equation}
 \rho_2(v)=\rho_1(v+\Delta v),\qquad
 M_2(v)=M_1(v+\Delta v)\geq M_1(v),
\end{equation}
where the inequality follows from the monotonicity of the mass profile. Eq.~\eqref{eq:history-timing-order} therefore implies $g_2(\hat t)>g_1(\hat t)$. More generally, an injection history with a pointwise larger cumulative energy injection yields a larger GM. This establishes an exact ordering between histories that differ by a finite amount, without invoking a fixed-background linear-response approximation.

\paragraph{Convexity: temporal spread at fixed mean injection time.}
The preceding ordering compares histories whose cumulative mass functions are ordered pointwise. To isolate temporal redistributions without changing the mean injection time, we define the moments of the normalized flux,
\begin{equation}
 \begin{gathered}
 m_k=\int_0^\tau v^k\rho(v)\,dv,\qquad m_0=1,\\
 \bar v=m_1,\qquad \operatorname{Var}(v)=m_2-m_1^2,
 \end{gathered}
 \label{eq:history-moments}
\end{equation}
and consider histories with identical $m_0$ and $m_1$. Matching these moments eliminates the response to constant and linear weights in \eqref{eq:history-finite-difference}. The leading structural property that can distinguish such redistributions is therefore the curvature of the response kernel.

\begin{figure}[h!]
 \centering
 \includegraphics[width=.75\linewidth]{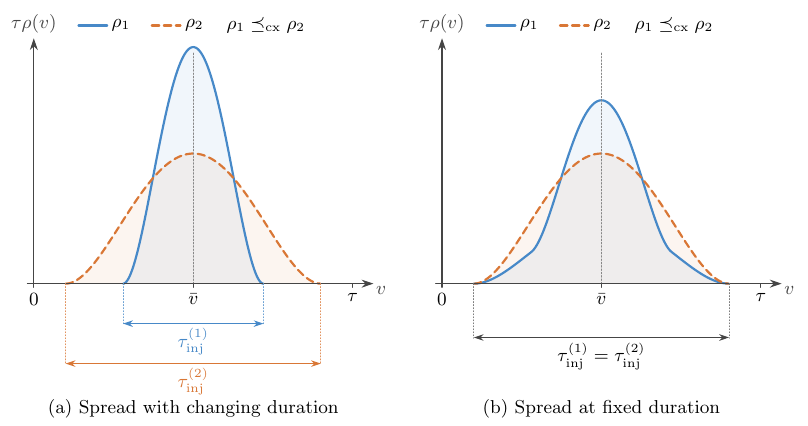}
 \caption{Mean-preserving spreads of the normalized energy-injection flux. In both panels, $\rho_1\preceq_{\rm cx}\rho_2$, with identical total injected energy and mean injection time $\bar v$. (a) Temporal spread with an increased injection duration, $\tau_{\rm inj}^{(1)}<\tau_{\rm inj}^{(2)}$. (b) Temporal spread at fixed injection duration, $\tau_{\rm inj}^{(1)}=\tau_{\rm inj}^{(2)}$.}
 \label{fig:temporal-spread}
\end{figure}

To formulate a general ordering under changes in the temporal spread, we consider \emph{mean-preserving spreads} of the normalized flux. Physically, a mean-preserving spread redistributes energy over earlier and later injection times while keeping the total energy and mean injection time unchanged (with $m_0=1$ and $m_1=\bar v$ held fixed), as illustrated in Fig.~\ref{fig:temporal-spread}(a). More precisely, $\rho_2$ is a mean-preserving spread of $\rho_1$, denoted $\rho_1\preceq_{\rm cx}\rho_2$, if $\int_0^\tau f(v)\rho_2(v)\,dv\geq\int_0^\tau f(v)\rho_1(v)\,dv$ for every convex function $f$~\cite{ShakedShanthikumar}. This convex order is stronger than an increase in variance alone. Since the response kernel is strictly convex ($H_\lambda''>0$) throughout the interpolation, Eq.~\eqref{eq:history-finite-difference} implies
\begin{equation}
 \rho_1\preceq_{\rm cx}\rho_2,\quad \rho_1\neq\rho_2
 \quad\Longrightarrow\quad
 g_1(\hat t)<g_2(\hat t),\quad S_{1,X}(\hat t)=S_{2,X}(\hat t).
 \label{eq:history-spread-order}
\end{equation}
Thus, within the calibrated regime, every nontrivial mean-preserving spread strictly increases GM while leaving all ordinary entanglement entropies unchanged.

While the strict convexity of the response kernel determines the \emph{sign} of the GM difference, its geometric curvature also controls the \emph{magnitude} of this difference. To quantify this response, we express the convex order directly in terms of the cumulative mass profiles. For normalized histories with the same mean $m_1=\bar v$, the condition $\rho_1\preceq_{\rm cx}\rho_2$ is equivalent to
\begin{equation}
 \begin{gathered}
 B(v)\equiv\int_0^v[M_2(u)-M_1(u)]\,du\geq0,
 \qquad \forall v\in[0,\tau],\\
 B(0)=B(\tau)=0.
 \end{gathered}
\end{equation}
This equivalence follows from writing $B(v)=\mu\int_0^\tau(v-y)_+[\rho_2(y)-\rho_1(y)]\,dy$, where $(v-y)_+=\max\{v-y,0\}$ is convex in $y$. Applying the mass response \eqref{eq:history-kernel} along the interpolation and integrating by parts, we find
\begin{equation}
 \frac{dg_\lambda}{d\lambda}=\frac14\int_0^\tau B(v)\frac{r_\lambda(v;\hat t)}{\chi_\lambda(v;\hat t)}\,dv=\frac14\int_0^\tau B(v) H_\lambda''(v;\hat t)\,dv.
 \label{eq:history-spread-response}
\end{equation}
$H_\lambda''=r_\lambda/\chi_\lambda>0$ makes the ordering explicit. Moreover, since the means are equal,
\begin{equation}
 \int_0^\tau B(v)\,dv=\frac{\mu}{2}\Delta_{\rm hist}\operatorname{Var}(v),
\end{equation}
where $\Delta_{\rm hist}\operatorname{Var}(v)=\operatorname{Var}_2(v)-\operatorname{Var}_1(v)$. Since the radial solutions remain regular throughout the interpolation, the kernel curvature $H_\lambda''(v;\hat t)=r_\lambda(v)/\chi_\lambda(v)$ is continuous and strictly positive on the compact domain $(\lambda,v)\in[0,1]\times[0,\tau]$. It therefore admits uniform bounds
\begin{equation}
 0<c_-\leq H_\lambda''(v;\hat t)\leq c_+<\infty.
 \label{eq:history-curvature-bounds}
\end{equation}
Using these bounds together with $B(v)\geq0$ and integrating over $\lambda$, we obtain
\begin{equation}
 \frac{\mu c_-}{8}\Delta_{\rm hist}\operatorname{Var}(v)
 \leq\Delta_{\rm hist}g(\hat t)
 \leq\frac{\mu c_+}{8}\Delta_{\rm hist}\operatorname{Var}(v).
 \label{eq:history-spread-bound}
\end{equation}
Thus, for a mean-preserving spread, the change in GM is bounded above and below by the change in variance, with coefficients controlled by the curvature of the geometric response kernel. Conversely, under the same convex-order condition, a measurement of the GM difference constrains the variance difference between the two injection histories,
\begin{equation}
 \frac{8}{\mu c_+}\Delta_{\rm hist}g(\hat t)
 \leq\Delta_{\rm hist}\operatorname{Var}(v)
 \leq\frac{8}{\mu c_-}\Delta_{\rm hist}g(\hat t).
 \label{eq:history-inverse-spread-bound}
\end{equation}
GM therefore provides quantitative information about the temporal spread of energy injection even after ordinary entanglement entropies have lost their sensitivity to the collapse history.

A direct consequence is obtained by comparing an arbitrary normalized flux $\rho$ with an instantaneous injection at the same mean time $\bar v$,
\begin{equation}
 M_\delta(v)=\mu\Theta(v-\bar v),
 \qquad \rho_\delta(v)=\delta(v-\bar v).
 \label{eq:history-matched-step}
\end{equation}
Jensen's inequality gives $\rho_\delta\preceq_{\rm cx}\rho$. The general convex-order result therefore implies that for any nondegenerate injection profile $\rho$,
\begin{equation}
 g_\rho(\hat t)>g_\delta(\hat t),
 \qquad S_X^\rho(\hat t)=S_X^\delta(\hat t).
 \label{eq:history-mean}
\end{equation}
Thus, instantaneous injection \emph{minimizes} GM among histories with the same total energy and mean injection time within the calibrated class. More generally, the temporal spread of energy injection can vary even when the injection duration is held fixed, as illustrated in Fig.~\ref{fig:temporal-spread}(b). GM therefore probes the redistribution of energy within a fixed injection interval.

\paragraph{Nonpolynomiality: sensitivity beyond finite-order moments.}
The convexity of the response kernel establishes an ordering of GM under mean-preserving spreads. However, distinct histories with identical mean and variance cannot be ordered by convex order~\cite{ShakedShanthikumar}, leaving open whether GM can distinguish their finer temporal structures. More generally, we ask whether GM is determined by a finite set of injection moments.

Consider two normalized fluxes with identical moments through order $K$,
\begin{equation}
 \Delta_{\rm hist}m_k
 =\int_0^\tau v^k\Delta\rho(v)\,dv=0,
 \qquad 0\leq k\leq K,
\end{equation}
where $\Delta\rho=\rho_2-\rho_1$. Suppose that the response kernel is a polynomial of degree at most $K$ throughout the interpolation,
\begin{equation}
 H_\lambda(v;\hat t)=\sum_{k=0}^K c_k(\lambda;\hat t)v^k.
\end{equation}
Substituting this expression into Eq.~\eqref{eq:history-finite-difference} gives
\begin{equation}
 \Delta_{\rm hist}g(\hat t)=\frac{\mu}{4}\int_0^1d\lambda
 \sum_{k=0}^K c_k(\lambda;\hat t)
 \int_0^\tau dv\,v^k\Delta\rho(v)=0.
\end{equation}
A finite-degree polynomial kernel is therefore insensitive to differences between histories with the corresponding moments held fixed. To establish sensitivity beyond any prescribed finite order, we need to examine whether the geometric response kernel is \emph{nonpolynomial}.

To probe this structure, we construct a deformation of the injection history that preserves all moments through a prescribed finite order $K$. Take a smooth reference flux $\rho_{\rm ref}$ that is positive in $(0,\tau)$, and define
\begin{equation}
 \rho_\epsilon(v)=\rho_{\rm ref}(v)+\epsilon\psi^{(K+1)}(v),
 \qquad \psi\in C_c^\infty((0,\tau)).
\end{equation}
Here $C_c^\infty((0,\tau))$ denotes the space of infinitely differentiable functions with compact support in the open interval $(0,\tau)$. Since $\psi$ vanishes in neighborhoods of both endpoints, all its derivatives vanish at $v=0$ and $v=\tau$. Repeated integration by parts therefore transfers all $K+1$ derivatives from $\psi$ to the polynomial weight $v^k$ without generating boundary terms, giving
\begin{equation}
 m_k(\epsilon)-m_k(0)
 =\epsilon(-1)^{K+1}\int_0^\tau
 \psi(v)\frac{d^{K+1}v^k}{dv^{K+1}}\,dv=0,\qquad 0\leq k\leq K.
\end{equation}
Thus, this deformation leaves all moments through order $K$ exactly unchanged. For sufficiently small $|\epsilon|$, the deformed flux remains nonnegative and retains the same support. This construction therefore redistributes energy within the injection interval while preserving the total injected energy, injection duration and all prescribed moments.

The corresponding change in the mass profile is $M_\epsilon-M_{\rm ref}=\mu\epsilon\psi^{(K)}$.\footnote{This also explicitly shows that the deformation preserves the final black hole mass, since $M_\epsilon(\tau)-M_{\rm ref}(\tau)=\mu\epsilon\psi^{(K)}(\tau)=0$ by the compact support of $\psi$.} Evaluating the geometric response \eqref{eq:history-kernel} at the reference history ($\epsilon=0$) and integrating by parts gives
\begin{equation}
 \left.\frac{\partial g}{\partial\epsilon}\right|_0
 =\frac{\mu}{4}\int_0^\tau q(v)\psi^{(K)}(v)\,dv=\frac{\mu(-1)^K}{4}\int_0^\tau q^{(K)}(v)\psi(v)\,dv,
 \label{eq:history-higher-moments}
\end{equation}
where $q(v)=1/\chi_{\rm ref}(v;\hat t)=-H_{\rm ref}'(v;\hat t)$. If $q^{(K)}$ is not identically zero on $(0,\tau)$, i.e., $q^{(K)}\not\equiv0$, its continuity ensures the existence of a subinterval on which it has a definite nonzero sign. Since the support of $\psi$ can be freely chosen within the injection interval, we can choose a nonnegative, nonzero $\psi$ supported in this subinterval such that $g_\epsilon-g_{\rm ref}=\epsilon\left.\frac{\partial g}{\partial\epsilon}\right|_0+o(\epsilon)\neq0$. Thus, the existence of a nonzero first-order GM response to deformations preserving all moments through order $K$ reduces to the geometric condition
\begin{equation}
 q^{(K)}\not\equiv0
 \quad\Longleftrightarrow\quad
 H_{\rm ref}^{(K+1)}\not\equiv0.
\end{equation}
To establish sensitivity beyond any prescribed finite order, it therefore suffices to prove
\begin{equation}
 H_{\rm ref}\notin\mathbb P_K,
 \qquad \text{for every finite } K,
\end{equation}
where $\mathbb P_K$ denotes the space of polynomials of degree at most $K$. The original question of history sensitivity is thus reduced to establishing the nonpolynomiality of the response kernel from the radial geodesic geometry.

To establish this nonpolynomiality, it suffices to examine the derivatives of the response kernel at the entrance of the injection layer, where the geometry is smoothly matched to the AdS vacuum. Since $M_{\rm ref}^{(n)}(0)=0$ for all $n\geq0$, the radial geodesic equations imply that the derivatives of $q$ at the entrance coincide with those of the incoming vacuum leg,
\begin{equation}
 q^{(K)}(0)=q_{\rm vac}^{(K)}(0).
\end{equation}
In the vacuum region, the radial equations preserve $\chi^2-r^2=1$, yielding
\begin{equation}
 r_{\rm vac}(v)=\tan(v+\arctan s),
 \qquad q_{\rm vac}(v)=\cos(v+\arctan s),
\end{equation}
where $s=r(0)$ is the entrance radius. Consequently,
\begin{equation}
 q^{(K)}(0)=\cos\left(\arctan s+\frac{K\pi}{2}\right)\neq0
\end{equation}
for every finite $K$ and $0<s<\infty$. By continuity, $q^{(K)}$ cannot vanish identically on $(0,\tau)$. Hence,
\begin{equation}
 q^{(K)}\not\equiv0
 \quad\Longrightarrow\quad
 H_{\rm ref}\notin\mathbb P_K,\quad \forall K < \infty.
\end{equation}
The required nonpolynomiality is therefore established directly from the geometry of the incoming AdS vacuum leg, independently of the particular smooth reference pulse shape.

Combining the above results, for any prescribed finite integer $K\geq0$, we can construct two injection histories
\begin{equation}
 \rho_1=\rho_{\rm ref},
 \qquad
 \rho_2=\rho_{\rm ref}+\epsilon\psi^{(K+1)},
\end{equation}
satisfying
\begin{equation}
 \begin{aligned}
 &\Delta_{\rm hist}m_k=0,\qquad \tau_{\rm inj}^{(1)}=\tau_{\rm inj}^{(2)},\\
 &S_X^{(1)}(\hat t)=S_X^{(2)}(\hat t),\qquad g_1(\hat t)\neq g_2(\hat t).
 \end{aligned}
 \label{eq:history-moment-matched}
\end{equation}
where $0\leq k\leq K$. In particular, $K=2$ demonstrates sensitivity to the internal temporal structure of energy injection at fixed mean and variance. More generally, there exists no finite $K$ for which GM admits a representation of the form $g(\hat t)=\mathcal F_{\hat t}(m_0,m_1,\ldots,m_K)$ valid for all histories within the calibrated class. Thus, no fixed finite set of injection moments suffices to determine GM. 

Taken together, the monotonicity, convexity and nonpolynomiality of the response kernel reveal distinct aspects of the energy-injection history accessible through GM at a fixed observation time. Sensitivity beyond any prescribed finite set of moments, however, does not establish how many independent combinations of the history can be recovered. We next address this question by examining the information encoded in the full GM time evolution.

\subsection{History encoding and reconstruction from GM}
\label{sec:history-recovery}

The preceding subsection establishes that GM at a fixed observation time is sensitive to the injection history beyond any prescribed finite set of moments. As the observation time varies, the Steiner tree samples the same injection layer with different geometric weights. In the broader context of bulk metric reconstruction from boundary entanglement data~\cite{JiJuSunWangZhou}, we now ask how many independent combinations of the injection history are accessible through the full GM time evolution, and whether they suffice to reconstruct the injection profile. We work with the equal tripartition and the common calibrated regime of Sec.~\ref{sec:history-matched}, where the ordinary entropies have reached their common final values and the radial Steiner tree remains maximin optimal for all admissible profiles.

\subsubsection{Exact two-parameter geometric encoding}
\label{sec:history-exact-encoding}

To identify the independent history information encoded in GM, we first separate its dependence on the observation time from that on the mass profile. Although radial legs at different observation times have different entry data, their propagation through the injection layer is governed by the same Riccati equations \eqref{eq:geo-thick-riccati}, with $M_\tau$ replaced by the general mass profile $M$. The substitution $X_\pm=-2u'/u$ reduces these equations to a common linear equation,
\begin{equation}
 4u''=(M(v)-1)u.
 \label{eq:history-linear-ode}
\end{equation}
The propagation of arbitrary radial entry data can therefore be described by a single transfer matrix. Let $C(v)$ and $S(v)$ be two linearly independent solutions of \eqref{eq:history-linear-ode} satisfying the initial conditions $C(0)=1$, $C'(0)=0$ and $S(0)=0$, $S'(0)=1/2$, respectively. We define
\begin{equation}
 \begin{pmatrix}u(v)\\2u'(v)\end{pmatrix}
 =\mathcal A(v)\begin{pmatrix}u(0)\\2u'(0)\end{pmatrix},
 \qquad
 \mathcal A(v)=
 \begin{pmatrix}
 C(v)&S(v)\\
 2C'(v)&2S'(v)
 \end{pmatrix}.
 \label{eq:history-transfer-matrix}
\end{equation}
Equivalently, the transfer matrix satisfies
\begin{equation}
 \mathcal A'=B(v)\mathcal A,\qquad
 B(v)=\frac12
 \begin{pmatrix}
 0&1\\
 M(v)-1&0
 \end{pmatrix},
 \qquad \mathcal A(0)=\mathbf1.
  \label{eq:history-transfer-evolution}
\end{equation}
Thus, $\mathcal A(\tau)$ is a nonlinear functional of the entire mass profile $M(v)$. The conserved Wronskian $CS'-SC'=1/2$ implies $\det\mathcal A(v)=1$.

After energy injection ends, $M(v)=1+a^2$, and \eqref{eq:history-linear-ode} reduces to $4u''=a^2u$. The corresponding solutions are linear combinations of $e^{\pm av/2}$, giving
\begin{equation}
 \mathcal A(v)=T_a(v-\tau)\mathcal A(\tau),
 \qquad
 T_a(d)=\begin{pmatrix}
 \cosh(ad/2)&a^{-1}\sinh(ad/2)\\
 a\sinh(ad/2)&\cosh(ad/2)
 \end{pmatrix},
 \qquad v\geq\tau.
 \label{eq:history-exterior-transfer}
\end{equation}
The effect of the injection history on the propagation of radial data into the final BTZ region is therefore encoded in $\mathcal A(\tau)\in SL(2,\mathbb R)$, which contains at most three independent real parameters. We next determine which of these parameters are accessible through the Steiner-tree length.

Matching to the initial AdS geometry gives
\begin{equation}
 X_+(0)=x,\qquad X_-(0)=-\frac1x,
 \qquad x=s+\sqrt{1+s^2},
\end{equation}
where $s$ is the radius at which the radial leg enters the injection layer. Defining $F_\xi(v)=C(v)-\xi S(v)$, the corresponding Riccati solutions are
\begin{equation}
 X_+(v)=-2\frac{F_x'(v)}{F_x(v)},
 \qquad
 X_-(v)=-2\frac{F_{-1/x}'(v)}{F_{-1/x}(v)}.
\end{equation}
The proper length density is therefore
\begin{equation}
 \chi(v)=\frac{X_+-X_-}{2}
 =\frac{d}{dv}\log\frac{F_{-1/x}(v)}{F_x(v)}.
 \label{eq:history-linear-density}
\end{equation}
As the radial leg approaches the AdS boundary at $v=\hat t$, the radial coordinate $r$ diverges, and hence $X_+=r+\chi\to+\infty$. Since $X_+=-2F_x'/F_x$, this divergence occurs when $F_x$ reaches its first zero,
\begin{equation}
 F_x(\hat t)=C(\hat t)-xS(\hat t)=0,
 \qquad x=\frac{C(\hat t)}{S(\hat t)}.
\end{equation}
Introducing a radial cutoff $r=\Lambda$ at the corresponding advanced time $v_\Lambda$, the regulated leg length is
\begin{equation}
 L_{\rm leg}^{\rm reg}
 =\log x+\int_0^{v_\Lambda}\chi(v)\,dv
 =\log\left[x\frac{F_{-1/x}(v_\Lambda)}{F_x(v_\Lambda)}\right],
\end{equation}
where $\log x=\operatorname{arsinh}s$ is the length of the incoming vacuum segment. The conserved Wronskian gives
\begin{equation}
 F_x'(\hat t)
 =C'(\hat t)-\frac{C(\hat t)}{S(\hat t)}S'(\hat t)
 =-\frac{1}{2S(\hat t)}.
\end{equation}
Since $r(v)\sim(\hat t-v)^{-1}$ near the boundary, we have $F_x(v_\Lambda)=[2\Lambda S(\hat t)]^{-1}+o(\Lambda^{-1})$. Subtracting the ultraviolet divergence $\log(2\Lambda)$ and taking $\Lambda\to\infty$ yields
\begin{equation}
 e^{L_{\rm leg}(\hat t)}
 =xS(\hat t)F_{-1/x}(\hat t)
 =C(\hat t)^2+S(\hat t)^2.
 \label{eq:history-leg-length}
\end{equation}

This expression allows us to directly identify the history information accessible through the Steiner-tree length. From the first row of \eqref{eq:history-exterior-transfer},
\begin{equation}
 \bigl(C(\hat t),S(\hat t)\bigr)
 =b(\hat t)\mathcal A(\tau),
 \qquad
 b(\hat t)=\bigl(\cosh z,a^{-1}\sinh z\bigr),
 \qquad z=\frac{a(\hat t-\tau)}2.
\end{equation}
Substituting into \eqref{eq:history-leg-length}, we obtain
\begin{equation}
 e^{L_{\rm leg}(\hat t)}
 =b(\hat t)\mathcal H b(\hat t)^{\mathsf T},
 \qquad
 \mathcal H\equiv\mathcal A(\tau)\mathcal A(\tau)^{\mathsf T}.
\end{equation}
Using $L_{\rm leg}=2g+L_s/2$ for the symmetric radial tree on the ordinary entropy plateau, we arrive at an exact representation of the GM time evolution,
\begin{equation}
 g(\hat t)=\frac12\log\left[b(\hat t)\mathcal H b(\hat t)^{\mathsf T}\right]-\frac14L_s,
 \qquad L_s=L_{\rm BTZ}(2\theta).
 \label{eq:history-information}
\end{equation}
Equation~\eqref{eq:history-information} separates the observation-time dependence from the injection-history dependence. At fixed final mass and common injection window, $b(\hat t)$ and $L_s$ are independent of the injection profile, while \emph{all history dependence enters through $\mathcal H$}. Since $\mathcal H=\mathcal A(\tau)\mathcal A(\tau)^{\mathsf T}$ is symmetric, positive definite and has unit determinant, it can be parametrized as
\begin{equation}
 \mathcal H=
 \left.
 \begin{pmatrix}
 C^2+S^2&2(CC'+SS')\\
 2(CC'+SS')&4(C'^2+S'^2)
 \end{pmatrix}
 \right|_{v=\tau}
 =
 \begin{pmatrix}
 \mathcal H_{11}&\mathcal H_{12}\\
 \mathcal H_{12}&(1+\mathcal H_{12}^2)/\mathcal H_{11}
 \end{pmatrix},
 \label{eq:history-two-parameters}
\end{equation}
where $\mathcal H_{11}>0$. Thus, although the injection profile $M(v)$ has infinitely many functional degrees of freedom, the entire GM curve within the radial regime depends on \emph{at most two} independent combinations of the injection history, which can be chosen as $\mathcal H_{11}$ and $\mathcal H_{12}$. Geometrically, this reduction originates from the squared-norm structure of the Steiner-leg length in \eqref{eq:history-leg-length}, which makes $\mathcal H$ invariant under the right action $\mathcal A\to\mathcal A O$ with $O\in SO(2)$:
\begin{equation}
 (\mathcal A O)(\mathcal A O)^{\mathsf T}
 =\mathcal A\mathcal A^{\mathsf T}.
\end{equation}
The resulting space of transfer matrices modulo this invariance is therefore the quotient $SL(2,\mathbb R)/SO(2)$, of dimension $3-1=2$. To establish that both history parameters are independently accessible, we return to the mass response kernel \eqref{eq:history-kernel}. Using the conserved Wronskian, the kernel can be decomposed into two geometric response functions, $U(v)=C(v)^2-S(v)^2$ and $W(v)=C(v)S(v)$. By the same vacuum-matching argument used in the preceding subsection, no nontrivial linear combination of $U$ and $W$ can be a finite-degree polynomial, ensuring that the two response directions remain independent under moment-preserving deformations. Consequently, the map from the injection profile to $(g(\hat t_1),g(\hat t_2))$ has local rank two at a smooth reference history with positive interior flux, even when all injection moments through any prescribed finite order $K$ are held fixed. Together with the exact representation \eqref{eq:history-information}, this establishes that the GM time evolution encodes \emph{precisely two} locally independent combinations of the injection history, both of which retain sensitivity to the temporal structure of energy injection beyond any prescribed finite set of moments.

\subsubsection{History reconstruction and its limits}
\label{sec:history-reconstruction-limits}

Having identified the two independent history parameters, we now determine whether both can be recovered from GM measurements. Consider two exact observations at distinct times $\hat t_2>\hat t_1$ within the common radial regime, and define
\begin{equation}
 V\mathcal H V^{\mathsf T}
 =
 \begin{pmatrix}
 b_1\mathcal H b_1^{\mathsf T}&b_1\mathcal H b_2^{\mathsf T}\\
 b_2\mathcal H b_1^{\mathsf T}&b_2\mathcal H b_2^{\mathsf T}
 \end{pmatrix}
 =
 \begin{pmatrix}
 n_1&\eta\\
 \eta&n_2
 \end{pmatrix}, \qquad 
 V=\begin{pmatrix}
 b(\hat t_1)\\
 b(\hat t_2)
 \end{pmatrix},
\end{equation}
where $b_i\equiv b(\hat t_i)$ and $\eta=b_1\mathcal H b_2^{\mathsf T}=b_2\mathcal H b_1^{\mathsf T}$ by the symmetry of $\mathcal H$. Since $\hat t_2>\hat t_1$, we have $\det V=a^{-1}\sinh[a(\hat t_2-\hat t_1)/2]>0$. Using $\det\mathcal H=1$, the off-diagonal entry satisfies
\begin{equation}
 \eta^2=n_1n_2-(\det V)^2.
\end{equation}
Its sign follows directly from the radial geometry. Using the definition of $\mathcal H$, we have
\begin{equation}
 \eta=C(\hat t_1)C(\hat t_2)+S(\hat t_1)S(\hat t_2).
\end{equation}
For a regular radial leg, $F_x$ reaches its first simple zero at the boundary with $F_x'(\hat t)<0$. Together with $F_x'(\hat t)=-1/[2S(\hat t)]$ and $C(\hat t)=xS(\hat t)$, this implies $C(\hat t),S(\hat t)>0$. Hence $\eta>0$, and the history matrix is \emph{uniquely reconstructed} as
\begin{equation}
 \mathcal H=V^{-1}
 \begin{pmatrix}
 n_1&\sqrt{n_1n_2-(\det V)^2}\\
 \sqrt{n_1n_2-(\det V)^2}&n_2
 \end{pmatrix}
 (V^{\mathsf T})^{-1}.
 \label{eq:history-two-times}
\end{equation}
Substituting the reconstructed matrix into \eqref{eq:history-information} determines GM at every other time within the common radial regime. This establishes an exact reconstruction theorem,
\begin{equation}
 \{g(\hat t_1),g(\hat t_2)\}
 \longrightarrow \mathcal H
 \longrightarrow g(\hat t),
\end{equation}
without requiring either an approximate fit to the GM curve or prior knowledge of the injection profile $M(v)$. Thus, two exact observations contain all the independent history information accessible through the entire GM curve in this regime.\footnote{As the two observation times approach each other, $\det V\simeq(\hat t_2-\hat t_1)/2\to0$, making the matrix inversion increasingly sensitive to measurement errors. Exact reconstructibility and numerical stability are therefore distinct issues. Further observations can improve reconstruction accuracy, but provide no additional independent history parameters.}

The reconstruction of $\mathcal H$ from two exact GM observations, however, does not imply that the underlying injection profile $M(v)$ can be uniquely reconstructed. To demonstrate this nonuniqueness explicitly, we extend the moment-preserving construction to three linearly independent flux perturbations,
\begin{equation}
 \rho_{\boldsymbol\epsilon}(v)
 =\rho_{\rm ref}(v)+\sum_{i=1}^3\epsilon_i\psi_i^{(K+1)}(v),
 \qquad \psi_i\in C_c^\infty((0,\tau)).
\end{equation}
For sufficiently small $|\epsilon_i|$ ($i=1,2,3$), these profiles remain admissible and preserve the total injected energy, injection duration and all moments through order $K$. Consider the smooth map
\begin{equation}
 \Phi:\boldsymbol\epsilon\longmapsto
 \bigl(\mathcal H_{11}(\boldsymbol\epsilon),
       \mathcal H_{12}(\boldsymbol\epsilon)\bigr).
\end{equation}
The local rank-two result above allows the first two perturbations to be chosen such that
\begin{equation}
 \left.
 \det\frac{\partial(\mathcal H_{11},\mathcal H_{12})}
 {\partial(\epsilon_1,\epsilon_2)}
 \right|_{\boldsymbol\epsilon=0}\neq0.
\end{equation}
By the implicit function theorem, there exist functions $\epsilon_1=f_1(\epsilon_3)$ and $\epsilon_2=f_2(\epsilon_3)$ in a neighborhood of the reference history such that
\begin{equation}
 \Phi\bigl(f_1(\epsilon_3),f_2(\epsilon_3),\epsilon_3\bigr)
 =\Phi(\mathbf0).
\end{equation}
As $\epsilon_3$ varies, the linear independence of the three perturbations ensures that the corresponding injection profiles are distinct, while their history matrix $\mathcal H$ remains unchanged. Geometrically, the rank-two condition on the map $\Phi$ implies that its level set through the reference history is locally one-dimensional,
\begin{equation}
 \dim_{\mathbf0}\Phi^{-1}(\Phi(\mathbf0))=3-2=1.
\end{equation}
More generally, introducing $N\geq3$ independent moment-preserving perturbations with a rank-two response yields a local $(N-2)$-dimensional family of distinct injection histories with the same $\mathcal H$. Since $N$ can be arbitrarily large, this reveals the extensive freedom in the injection history that remains inaccessible through GM.

Consequently, for any prescribed finite $K$, there exist distinct injection histories satisfying the following conditions,
\begin{equation}
 \begin{gathered}
 \rho_1\neq\rho_2,\\
 \Delta_{\rm hist}m_{0\leq k\leq K}=0,\qquad
 \tau_{\rm inj}^{(1)}=\tau_{\rm inj}^{(2)},\qquad
 \mathcal H^{(1)}=\mathcal H^{(2)},\\
 S_X^{(1)}(\hat t)=S_X^{(2)}(\hat t),\qquad g_1(\hat t)=g_2(\hat t)
 \qquad\text{for all }\hat t\in I_{\rm radial},
 \end{gathered}
 \label{eq:history-nonunique-reconstruction}
\end{equation}
where $I_{\rm radial}$ denotes the common calibrated radial regime. The information structure of the reconstruction can therefore be summarized as
\begin{equation}
 \rho(v)
 \xrightarrow[\text{no unique reconstruction}]{\text{many-to-one}}
 \mathcal H
 \xleftrightarrow[\text{unique reconstruction}]{\text{one-to-one}}
 g(\hat t)\big|_{I_{\rm radial}}.
\end{equation}
Sensitivity beyond every prescribed finite set of moments is thus compatible with an exact two-parameter information limit: the entire GM curve uniquely determines two independent nonlinear geometric functionals of the injection history, but leaves infinitely many history deformation directions unresolved.

What physical information do these two nonlinear functionals encode? Their physical meaning becomes particularly transparent in the limit of a short injection layer ($\tau \ll 1$). Using the transfer-matrix evolution equation \eqref{eq:history-transfer-evolution}, the matrix $\mathcal H(v)=\mathcal A(v)\mathcal A(v)^{\mathsf T}$ obeys
\begin{equation}
 \mathcal H'=B\mathcal H+\mathcal H B^{\mathsf T},
 \qquad \mathcal H(0)=\mathbf1.
\end{equation}
In components,
\begin{equation}
 \mathcal H_{11}'=\mathcal H_{12},\qquad
 2\mathcal H_{12}'=\mathcal H_{22}+(M-1)\mathcal H_{11},\qquad
 \mathcal H_{22}'=(M-1)\mathcal H_{12}.
\end{equation}
For bounded $M$ and small $\tau$, the initial conditions imply $\mathcal H_{12}(v)=O(v)$ and $\mathcal H_{ii}(v)=1+O(v^2)$. Integrating the resulting equations gives
\begin{equation}
 \begin{aligned}
 \mathcal H_{12}(\tau)
 &=\frac12\int_0^\tau M(v)\,dv+O(\tau^3),\\
 \mathcal H_{11}(\tau)
 &=1+\frac12\int_0^\tau(\tau-v)M(v)\,dv+O(\tau^4).
 \end{aligned}
\end{equation}
Substituting $M(v)=\mu\int_0^v\rho(y)\,dy$ and exchanging the order of integration, we obtain the relation between the two independent entries of $\mathcal H$ and the injection moments:
\begin{equation}
 \begin{aligned}
 \mathcal H_{12}
 &=\frac{\mu}{2}(\tau-\bar v)+O(\tau^3),\\
 \mathcal H_{11}
 &=1+\frac{\mu}{4}
 \bigl[(\tau-\bar v)^2+\operatorname{Var}(v)\bigr]
 +O(\tau^4).
 \end{aligned}
 \label{eq:history-transfer-moments}
\end{equation}
The mean injection time and its variance can therefore be extracted at leading order from the reconstructed geometric parameters,
\begin{equation}
 \begin{aligned}
 \bar v
 &=\tau-\frac{2\mathcal H_{12}}{\mu}+O(\tau^3),\\
 \operatorname{Var}(v)
 &=\frac{4(\mathcal H_{11}-1)}{\mu}
 -\frac{4\mathcal H_{12}^2}{\mu^2}+O(\tau^4).
 \end{aligned}
\end{equation}
These relations connect the exact geometric encoding to the timing and temporal-spread sensitivities established in the preceding subsection. At finite injection duration, $\mathcal H_{11}$ and $\mathcal H_{12}$ retain their full nonlinear dependence on the mass profile and remain sensitive to information beyond any prescribed finite set of moments. Thus, the mean and variance \emph{emerge} as the leading-order physical content of the general two-parameter geometric encoding in the short-injection-duration limit.

\section{Conclusions}
\label{sec:discussion}

We have investigated the formation and equilibration of multipartite entanglement during one-sided black hole formation in global AdS$_3$--Vaidya. For an instantaneous quench and an equal tripartition, genuine multi-entropy initially grows as $t^4$, in contrast to the $t^2$ growth of ordinary entanglement entropy. More importantly, both GM and the Markov gap can continue to evolve after all ordinary entanglement entropies have saturated. In the large-system limit at fixed final temperature and partition ratios, GM remains subextensive throughout the growth of ordinary entanglement entropy and develops an extensive contribution only after ordinary entropy saturation. Its saturation time is asymptotically at least $3/2$ times that of ordinary entanglement entropy.

The separation of entanglement time scales originates from the different regions of the collapse geometry probed by ordinary HRT geodesics and multipartite geometric networks. Whether delayed saturation occurs depends crucially on the relative sizes of the subsystems. When one subsystem occupies at least half of the circle, the tripartite Steiner network becomes confined to a static cap upon ordinary entropy saturation, losing its sensitivity to the ongoing collapse. Similarly, when the traced-out subsystem $C$ occupies more than half of the circle, the entanglement wedge of $AB$ is confined to a static cap by ordinary entropy saturation, and the Markov gap returns to its vacuum value.

The delayed growth of GM persists for short finite-duration quenches, with its growth rate governed by the energy flux weighted by the local geometry along the Steiner tree. Within the common calibrated regime, the monotonicity, convexity and nonpolynomiality of the geometric response kernel reveal the sensitivity of GM to the timing, temporal spread and finer temporal structure of energy injection. In particular, GM can distinguish injection histories whose moments agree through any prescribed finite order, even after all ordinary entanglement entropies have reached identical final values.

Despite this sensitivity, the entire GM time evolution in the symmetric radial regime encodes precisely two locally independent nonlinear functionals of the injection history, recoverable from two exact observations. Infinitely many distinct injection histories can produce identical GM time evolutions, establishing an intrinsic limit on history reconstruction. In the short-injection-duration limit, the mean injection time and its variance emerge as the leading-order physical content of this general two-parameter geometric encoding.

Our results reveal a geometric connection between the formation of multipartite entanglement, its delayed equilibration and the retention of information about nonequilibrium evolution. An important direction for future work is to understand how these distinct entanglement time scales arise in more general nonequilibrium processes, particularly in systems with additional relaxation modes. It would also be interesting to investigate whether different subsystem configurations and entanglement observables provide complementary history information, and whether their combined information can overcome the reconstruction limits identified here.

\acknowledgments
This work was supported by the National Natural Science Foundation of China Grants No. 12375041, 12575046 
and 12575068. AI was used to assist with numerical computations, code development, and manuscript preparation. All scientific ideas, physical interpretations, and conclusions are those of the authors, who independently verified the reported results and take full responsibility for the manuscript.

\clearpage
\appendix
\addtocontents{toc}{\protect\setcounter{tocdepth}{1}}

\section{HRT geodesics and methods for bounding geometric networks}
\label{app:geometric-control}

In this appendix, we derive the ordinary HRT geodesic lengths and establish the exact saturation times of ordinary entanglement entropy for thin-shell and smooth-shell collapse. We then develop two complementary geometric comparison methods to establish upper and lower bounds on the maximin length of general multipartite networks and investigate their late-time saturation. These methods provide the geometric basis for the subsequent network and relative-cut comparisons.

\subsection{HRT geodesics in thin-shell collapse}
\label{app:thin-exact-hrt}

We first derive the static and shell-crossing geodesic lengths and establish the exact HRT saturation time in the thin-shell geometry. We then obtain the early-time expansion and identify the unique pre-saturation branch for the reference equal arcs.

\paragraph{Geodesic equations and shell matching.}
We parametrize a spacelike geodesic by its proper length $\sigma$, with dots denoting derivatives with respect to $\sigma$. The geodesic Lagrangian and unit-speed condition are
\begin{equation}
 \mathcal L_{\rm geo}=\frac12\bigl(-f\dot v^2+2\dot v\dot r+r^2\dot\phi^2\bigr),\qquad
 -f\dot v^2+2\dot v\dot r+r^2\dot\phi^2=1.
\end{equation}
Rotational symmetry implies that $J=r^2\dot\phi$ is conserved throughout the geometry. In each static region the Killing energy $E=f\dot v-\dot r$ is also conserved, and the radial equation is
\begin{equation}
 \dot r^2=E^2+f(r)\left(1-\frac{J^2}{r^2}\right).
\end{equation}
The Euler--Lagrange equation for $r$ gives
\begin{equation}
 \ddot v=-r\dot v^2+\frac{J^2}{r^3}.
 \label{eq:hrt-advanced-time}
\end{equation}
For $J\ne0$, every stationary point of $v$ is a strict minimum. Consequently, a geodesic connecting two boundary points at the same positive time and extending into the initial AdS region crosses the shell exactly twice, consisting of two BTZ segments joined by a single AdS vacuum segment. A regular geodesic passing through the center $r=0$ connects antipodal boundary points and is therefore excluded for $0<w<\pi$.

\begin{figure}[htbp]
    \centering
    \includegraphics[width=0.75\textwidth]{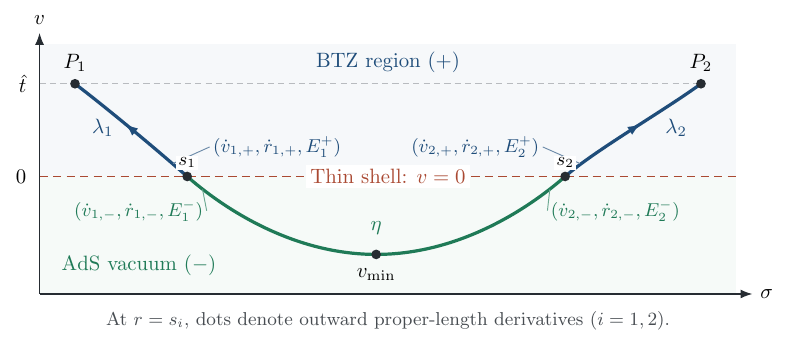}
    \caption{Schematic illustration of a shell-crossing geodesic in the $(\sigma,v)$ plane. Two BTZ legs of lengths $\lambda_1$ and $\lambda_2$ are joined by an AdS vacuum segment of length $\eta$. The superscripts $+$ and $-$ denote quantities evaluated on the BTZ and AdS sides of the shell, respectively.}
    \label{fig:shell-refraction}
\end{figure}

Orienting each leg outward from the vacuum into the final BTZ region, as illustrated in Fig.~\ref{fig:shell-refraction}, the continuity of $\dot v$ and $J$, together with the unit-speed condition and $f_+-f_-=-\mu$, gives the shell-crossing matching conditions~\cite{HubenyRangamaniTonni,Ziogas}
\begin{equation}
 \dot v_+=\dot v_-,\qquad J_+=J_-,\qquad
 \dot r_+-\dot r_-=-\frac{\mu}{2}\dot v,\qquad
 E^+-E^-=-\frac{\mu}{2}\dot v.
 \label{eq:thin-shell-refraction}
\end{equation}
These refraction conditions will also be used in the subsequent calculations of Steiner networks and entanglement wedge cross sections.

\paragraph{Vacuum AdS geodesics.}
In the initial global AdS$_3$ geometry, the metric function is $f_{\rm AdS}=1+r^2$. For a spacelike geodesic anchored at equal boundary times, the conserved Killing energy vanishes, $E=0$. Denoting its turning radius by $q_0$, the unit-speed condition gives $J_0=q_0$, where $J_0>0$ is the conserved angular momentum of the vacuum geodesic. The radial equation becomes
\begin{equation}
 \dot r^2=(1+r^2)\left(1-\frac{q_0^2}{r^2}\right).
\end{equation}
For a boundary interval of angular width $0<w<\pi$, the half-angle and regulated geodesic length are
\begin{align}
 \frac w2&=\int_{q_0}^{\infty}\frac{q_0\,dr}{r\sqrt{(1+r^2)(r^2-q_0^2)}}
 =\arctan\frac{1}{q_0},\\
 L_\Lambda^{\rm AdS}&=2\int_{q_0}^{\Lambda}\frac{r\,dr}{\sqrt{(1+r^2)(r^2-q_0^2)}}
 =2\operatorname{arsinh}\sqrt{\frac{\Lambda^2-q_0^2}{1+q_0^2}}.
\end{align}
Subtracting $2\log(2\Lambda)$ and taking $\Lambda\to\infty$, we obtain
\begin{equation}
 q_0=J_0=\cot\frac w2,\qquad
 L_{\rm AdS}(w)=-\log(1+q_0^2)=2\log\sin\frac w2.
 \label{eq:vacuum-geodesic}
\end{equation}
For the equal tripartition with $w=2\theta$ and $\theta=\pi/3$, these relations reduce to $J_0=\cot\theta=1/\sqrt{3}$ and $L_{\rm AdS}(2\theta)=2\log\sin\theta$~\cite{CCEntropy}. The vacuum geodesic provides the initial reference configuration for the subsequent calculation of entanglement dynamics.

\paragraph{Static BTZ geodesics.}
For a geodesic lying entirely outside the final horizon, equal boundary times imply $E=0$, since $\dot T=E/f_B$ has a fixed sign for $f_B>0$. Its turning radius $q$ therefore satisfies $J^2=q^2$. Choosing $J=q>0$, the half-angle and regulated length of the shortest angular lift are
\begin{align}
 \frac w2&=\int_q^\infty\frac{q\,dr}{r\sqrt{(r^2-a^2)(r^2-q^2)}}=\frac1a\operatorname{artanh}\frac aq,\\
 L_\Lambda&=2\int_q^\Lambda\frac{r\,dr}{\sqrt{(r^2-a^2)(r^2-q^2)}}=2\operatorname{arsinh}\sqrt{\frac{\Lambda^2-q^2}{q^2-a^2}}.
\end{align}
Along the constant Killing-time slice, $v=\hat t+r_*(r)$ with $r_*(r)=-a^{-1}\operatorname{artanh}(a/r)$, so the minimum advanced time occurs at $r=q$. Subtracting $2\log(2\Lambda)$ and removing the cutoff gives the three relations in \eqref{eq:cap}~\cite{HRT}:
\begin{equation}
 q=a\coth\frac{aw}{2},\qquad
 L_{\rm BTZ}(w)=2\log\frac{\sinh(aw/2)}{a},\qquad
 v_{\min}=\hat t-\frac w2.
\end{equation}
The static BTZ geodesic lies entirely in the final region for $\hat t\geq w/2$, becoming tangent to the shell at $\hat t=w/2$. It satisfies the disk homology condition, since the static slice can be extended into the AdS vacuum and closed at the regular center.

\paragraph{Exact length of shell-crossing geodesics.}
To determine whether a shell-crossing geodesic can compete with the static candidate, we introduce the embedding components
\begin{equation}
 Y(v,r)=\cos v+r\sin v,\qquad X_B(v,r)=\cosh(av)+\frac ra\sinh(av).
 \label{eq:hrt-embedding-components}
\end{equation}
In their respective constant-curvature regions, the embedding functions satisfy
\begin{equation}
 \frac{d^2Y}{d\sigma^2}=Y,\qquad
 \frac{d^2X_B}{d\lambda^2}=X_B,
\end{equation}
where $\sigma$ and $\lambda$ are the proper length parameters along the AdS vacuum segment and each BTZ leg, respectively. Let $\eta$ denote the total proper length of the vacuum segment, parametrized by $\sigma\in[0,\eta]$. Since $Y(v=0)=1$ at both shell crossings, we obtain
\begin{equation}
 Y(\sigma)=\frac{\cosh(\sigma-\eta/2)}{\cosh(\eta/2)}.
\end{equation}
Defining $u\equiv\tanh(\eta/2)$, the outward derivatives of $Y$ at the two shell crossings are
\begin{equation}
 -\left.\frac{dY}{d\sigma}\right|_{\sigma=0}
 =\left.\frac{dY}{d\sigma}\right|_{\sigma=\eta}
 =u.
\end{equation}
At each shell crossing, the definitions of $Y$ and $X_B$, together with the continuity of $\dot v$, imply $\dot Y=\dot X_B=r\dot v$, where the derivatives are taken in the outward direction from the vacuum into the BTZ region. Parametrizing each BTZ leg by its proper length $\lambda$, measured outward from the shell, we therefore obtain the same initial conditions for both legs,
\begin{equation}
 X_B(0)=1,\qquad
 \left.\frac{dX_B}{d\lambda}\right|_{\lambda=0}=u,
\end{equation}
independently of their shell-crossing radii. The corresponding solution is
\begin{equation}
 X_B(\lambda)=\cosh\lambda+u\sinh\lambda
 =\sqrt{1-u^2}\cosh(\lambda+\operatorname{artanh}u).
\end{equation}
At the cutoff, $X_B/\Lambda\to\sinh(a\hat t)/a$. The length of each exterior leg is therefore
\begin{equation}
 \lambda_i=\log\frac{2\Lambda\sinh(a\hat t)}a-\frac12\log(1-u^2)-\operatorname{artanh}u+o(1).
\end{equation}
Adding the two legs and the vacuum length $\eta=2\operatorname{artanh}u$, and subtracting the two endpoint divergences, yields \eqref{eq:crossing-length}:
\begin{equation}
 L_{\rm cross}(\hat t,u)=2\log\frac{\sinh(a\hat t)}a-\log(1-u^2),\qquad 0<u<1.
\end{equation}
This result does not assume reflection symmetry. In particular,
\begin{equation}
 L_{\rm cross}-L_{\rm BTZ}(w)=2\log\frac{\sinh(a\hat t)}{\sinh(aw/2)}-\log(1-u^2)>0
 \qquad (\hat t\geq w/2).
\end{equation}
Thus every genuine shell-crossing competitor is longer than the static short geodesic once the latter becomes admissible.

We now exclude competing geodesics lying entirely in the final BTZ region. Horizon crossing and subsequent return to the same exterior are forbidden by the conservation of $E$, since $\dot r=-E$ at the horizon. Horizon tangency requires $E=0$ and $J^2=a^2$, placing the horizon at infinite proper distance. For exterior equal-time geodesics, $E=0$ and the length increases monotonically with the absolute angular separation $|w+2\pi n|$, $n\in\mathbb Z$. Hence, for $0<w<\pi$, the non-winding geodesic is the shortest. These comparisons establish that the HRT length remains at $L_{\rm BTZ}(w)$ for all $\hat t\geq w/2$.

\paragraph{Shell-crossing solutions and endpoint matching.}
Although the preceding length comparison does not require reflection symmetry, determining the HRT evolution before saturation requires an analysis of the crossing branches. We first establish that regular equal-time crossing geodesics have equal shell-crossing radii.

For general crossing radii $s_1,s_2$, the outward-oriented vacuum energies are $E_i^-=(s_j-s_i)/\sinh\eta$ ($j\ne i$). Using the additional BTZ embedding component $Z_B=\sinh(av)+(r/a)\cosh(av)$ and the boundary condition $Z_B/X_B\to\coth(a\hat t)$, we obtain
\begin{equation}
 X_0\equiv a\coth(a\hat t)
 =s_i+\frac{\mu u/(2s_i)-E_i^-}{1+u}.
 \label{eq:hrt-crossing-asymmetry}
\end{equation}
For $s_1\ne s_2$, these equations imply
\begin{equation}
 s_1s_2=\frac{\mu u^2}{2(1+u)},\qquad
 s_1+s_2=\frac{2uX_0}{1+u}.
\end{equation}
The AdS embedding inner product then gives
\begin{equation}
 1-\cos\Delta\phi=\frac{4}{\mu(1-u)},
\end{equation}
which excludes unequal-radius solutions for $\mu\leq2$. For $\mu>2$, the necessary condition $u\leq1-2/\mu$, together with the matching equations, implies
\begin{equation}
 s_{\min}<a,\qquad |E^+|>a,\qquad
 \left.\dot r_+\right|_{s_{\min}}\leq-s_{\max}<0.
\end{equation}
The radial effective potential is strictly positive inside the horizon for $|E^+|>a$. The leg emerging at $s_{\min}$ therefore cannot turn and reach the boundary. This excludes unequal-radius solutions and establishes $s_1=s_2=s$.

For the symmetric crossing solution, $E^-=0$. The shell-crossing conditions and the unit-speed condition give
\begin{equation}
 \dot v=\frac us,\qquad
 \dot r_+=\left(1+s^2-\frac{\mu}{2}\right)\frac us,\qquad
 E^+=-\frac{\mu u}{2s},\qquad
 J^2=s^2-(1+s^2)u^2.
\end{equation}
Let $\Theta(\hat t,u)$ denote the total angular separation between the turning point in the AdS vacuum and one boundary endpoint. It consists of two contributions, $\Theta=\Delta\phi_{\rm AdS}+\Delta\phi_{\rm BTZ}$, where $\Delta\phi_{\rm AdS}$ is the half-angle of the vacuum segment and $\Delta\phi_{\rm BTZ}$ is the angular separation along one BTZ leg. The time and angular matching conditions are then
\begin{align}
 s^2-X_0s+\frac{\mu u}{2(1+u)}&=0,
 \label{eq:hrt-root-matching}\\
 \Theta(\hat t,u)\equiv
 \underbrace{\arctan\frac uJ}_{\Delta\phi_{\rm AdS}}
 +\underbrace{\frac1a\operatorname{arsinh}
 \frac{J\sinh(a\hat t)}{s(1+u)}}_{\Delta\phi_{\rm BTZ}}
 &=\frac w2.
 \label{eq:hrt-angle-matching}
\end{align}
Together with the expression for $J^2$, these equations determine the symmetric shell-crossing geodesic at fixed boundary time $\hat t$ and interval width $w$. For winding branches, $w$ is replaced by $|w+2\pi n|$, with $n\in\mathbb Z$.

\paragraph{Exact saturation time.}
The length comparison above establishes the plateau for $\hat t\geq w/2$. To prove that permanent saturation cannot occur earlier, we examine the branch approaching shell tangency, corresponding to $u\to0^+$. The larger root of \eqref{eq:hrt-root-matching} is
\begin{equation}
 s=\frac12\left[X_0+\sqrt{X_0^2-\frac{2\mu u}{1+u}}\right].
\end{equation}
Substitution into \eqref{eq:hrt-angle-matching} gives
\begin{equation}
 \Theta(\hat t,u)=\hat t+\frac{u^2}{2X_0}+\frac{\mu u^3}{6X_0^3}+O(u^4).
\end{equation}
At fixed $w$, $X_0\to q$ as $u\to0$. Using $\Theta=w/2$ and expanding the exact crossing length then gives \eqref{eq:hrt-near-tangency}:
\begin{equation}
 \begin{aligned}
 \hat t&=\frac w2-\frac{u^2}{2q}-\frac{\mu u^3}{6q^3}+O(u^4),\qquad \qquad 
 L_{\rm cross}-L_{\rm BTZ}(w)=-\frac{\mu u^3}{3q^2}+O(u^4).
 \end{aligned}
\end{equation}
Here the quadratic terms in the length difference cancel between $2\log[\sinh(a\hat t)/\sinh(aw/2)]$ and $-\log(1-u^2)$. The nearby crossing solution is regular, its exterior legs remain outside the horizon, and it satisfies disk homology on a slice obtained by rotating its radial profile and extending the constant-time vacuum portion to the regular axis. Thus admissible extremal geodesics with length strictly below $L_{\rm BTZ}(w)$ exist at times arbitrarily close to $w/2$ from below. Combined with the post-tangency length comparison, this establishes the exact permanent saturation time $\hat t_{\rm EE}=w/2$.

\paragraph{Early-time expansion and branch uniqueness.}
At fixed $a$ and $w$, the early-time condition $J^2\geq0$ excludes the smaller root of \eqref{eq:hrt-root-matching} as $\hat t\to0^+$. The larger root approaches the AdS vacuum configuration with $s\sim1/\hat t$ and $J\to J_0=\cot(w/2)$. Defining $z=1/s$, we expand the unique vacuum-continuous solution of the matching equations as
\begin{equation}
 z=\hat t+\left(\frac\mu4-\frac{a^2}3\right)\hat t^3+O(\hat t^5),\qquad
 u=1-\frac{1+J_0^2}{2}z^2+O(z^4),\qquad J=J_0+O(\hat t^2).
\end{equation}
The variation of the on-shell length with respect to the boundary time is given by the endpoint momentum, $\partial_{\hat t}(L/2)=-E^+=\mu u/(2s)$. Integrating its expansion yields
\begin{equation}
 \Delta(L/2)=\frac\mu4\hat t^2-\frac{\mu(a^2+3+6J_0^2)}{96}\hat t^4+O_a(\hat t^6).
 \label{eq:hrt-short-time}
\end{equation}
The leading quadratic response is independent of $w$, while the quartic term depends on the initial vacuum angular momentum~\cite{HubenyRangamaniTonni}. Both terms enter the early-time genuine multi-entropy calculation.

For the reference equal tripartition ($a=1/4$, $\theta=\pi/3$), the smaller and double roots of \eqref{eq:hrt-root-matching} are excluded by the condition $J^2\geq0$ throughout $0<\hat t<\theta$. Recall that the parameter $u$ is related to the proper length $\eta$ of the vacuum segment and the conserved angular momentum $J$ by
\begin{equation}
 u=\tanh(\eta/2)=\sqrt{\frac{s^2-J^2}{1+s^2}}.
\end{equation}
On the larger root, the total half-angle satisfies
\begin{equation}
 \partial_u\Theta=\frac{u}{J(1-u^2)}>0,
 \label{eq:hrt-angle-monotonicity}
\end{equation}
and increases from $\hat t$ to $\pi/2$. Consequently, the angular matching condition $\Theta=\theta$ admits a unique solution, with no competing winding branches. This establishes the unique pre-saturation HRT branch for the reference tripartition.

\subsection{HRT geodesics in smooth-shell collapse}
\label{app:hrt-smooth}

We now extend the length comparison from the thin shell to the smooth shell, for which the energy injection is supported on $[0,\tau]$. The mass function $M(v)$ increases monotonically from $M=0$ before the injection to $M=\mu$ afterwards. By \eqref{eq:cap}, the static BTZ geodesic first lies entirely in the final BTZ region at $\hat t=\tau+w/2$. Our goal is to show that every genuine shell-crossing geodesic is longer than the static candidate for $\hat t\geq\tau+w/2$.

Motivated by the embedding-coordinate method, we introduce an auxiliary function $X=B'(v)+rB(v)$, where
\begin{equation}
 B''=(M-1)B,\qquad B(\tau)=0,\qquad B'(\tau)=1.
\end{equation}
These terminal conditions ensure $X=1$ at any crossing of $v=\tau$. In the final BTZ region, $B=\sinh[a(v-\tau)]/a$. Inside the smooth shell, comparison with the vacuum solution gives $B(v)<0$ for $0\leq v<\tau$, provided that $\tau<\pi$. Combining the geodesic equations with the auxiliary equation for $B$, we obtain
\begin{equation}
 \ddot X-X=\frac12 M'B\dot v^2\leq0.
\end{equation}
The inequality follows from $M'\geq0$ and $B\leq0$ inside the smooth shell.

We now use this differential inequality to establish a lower bound on the length of shell-crossing geodesics. Let $L_\Lambda$ be the regulated length of a crossing geodesic and $x_\Lambda$ the smaller value of $X$ at its two boundary endpoints. Applying the maximum principle to $\ddot X-X\leq0$ gives
\begin{equation}
 X(\sigma)\geq x_\Lambda
 \frac{\cosh(\sigma-L_\Lambda/2)}{\cosh(L_\Lambda/2)}.
\end{equation}
Since $X=1$ at the two crossings of $v=\tau$, separated by proper length $\eta>0$, we obtain $\cosh(L_\Lambda/2)\geq x_\Lambda\cosh(\eta/2)$. Using $x_\Lambda/\Lambda\to\sinh[a(\hat t-\tau)]/a$ and removing the UV cutoff yields
\begin{equation}
 L_{\rm cross}^{\rm ren}\geq
 2\log\frac{\sinh[a(\hat t-\tau)]}{a}
 +2\log\cosh(\eta/2).
 \label{eq:smooth-crossing-bound}
\end{equation}
For $\hat t\geq\tau+w/2$, every genuine shell-crossing geodesic is therefore longer than the static BTZ short geodesic. Thus, for the smooth shell considered here, the static BTZ geodesic realizes the HRT length,
\begin{equation}
 L_{\rm HRT}(\hat t)=L_{\rm BTZ},
 \qquad \hat t\geq\tau+\frac{w}{2}.
\end{equation}
Earlier saturation is excluded by the strict projected-length deficit in App.~\ref{app:geometric-bounds}.

\subsection{Geometric bounds and late-time saturation of multipartite networks}
\label{app:geometric-bounds}

In this subsection, we develop two complementary geometric projection arguments to establish upper and lower bounds on the maximin length of general multipartite networks and investigate their late-time saturation, independently of the number of boundary anchors and the junction structure. The upper bound follows by projecting the static minimizing network onto an arbitrary admissible disk, whereas the lower bound is obtained by constructing a particular admissible disk and controlling all competing networks on it. Together, these bounds establish asymptotic saturation and, under a suitable geometric condition, exact saturation at finite time. The same projection argument also allows us to determine the exact saturation time of ordinary entanglement entropy.

\paragraph{Global upper bounds from exterior projection.}
A constant-time slice of the static BTZ exterior has induced metric $dr^2/f_B+r^2d\phi^2$. Parametrizing each edge of an \emph{arbitrary} static trial network\footnote{The projection argument applies to any admissible piecewise smooth curve or network entirely contained in a constant-time slice of the static BTZ exterior, including ordinary static HRT curves and Steiner trees, independently of its extremality or junction structure.} by its proper length $\sigma$, we project the network onto an arbitrary admissible disk $\Sigma$ along the timelike fibers of fixed $(r,\phi)$, preserving its boundary anchors and disk homology. Let $r_*$ denote the BTZ tortoise coordinate,
\begin{equation}
 r_*(r)=\frac{1}{2a}\log\frac{r-a}{r+a},
 \qquad \frac{dr_*}{dr}=\frac{1}{f_B},
 \qquad v=T_B+r_*.
\end{equation}
At fixed boundary time $\hat t$, define the time displacement $V(\sigma)=T_B(\sigma)-\hat t$ between the projected and static trial networks, so that the advanced-time coordinate along the projected network is
\begin{equation}
 v=\hat t+V(\sigma)+r_*(r).
\end{equation}
In terms of the BTZ time coordinate $T_B$, the dynamical Vaidya metric can be written as
\begin{equation}
 ds^2=-f_B\,dT_B^2+\frac{dr^2}{f_B}+r^2d\phi^2-(\mu-M(v))dv^2.
\end{equation}
Since $\sigma$ is the proper length along the static trial network, we have
\begin{equation}
 \frac{(r')^2}{f_B}+r^2(\phi')^2=1,
\end{equation}
where primes denote derivatives with respect to $\sigma$. The projection preserves the spatial coordinates $(r,\phi)$ and changes only the time coordinate. The induced line element along the projected network therefore satisfies
\begin{equation}
 \frac{ds_{\rm proj}^2}{d\sigma^2}
 =1-f_B(V')^2-(\mu-M)(V'+r_*')^2
 =1-\mathcal D,
\end{equation}
where,
\begin{equation}
 \mathcal D=f_B(V')^2+(\mu-M)(V'+r_*')^2\geq0.
\end{equation}
The non-negativity of $\mathcal D$ follows from $f_B>0$ in the reference BTZ exterior and $M(v)\leq\mu$ throughout the collapse. Consequently, the time deformation and the difference between the instantaneous and final mass parameters can only reduce the projected length,
\begin{equation}
 L_{\rm proj}=\int\sqrt{1-\mathcal D}\,d\sigma
 \leq L_{\rm static}.
\end{equation}
In particular, let $\mathcal T_\infty$ denote the static minimizing network connecting an arbitrary number of distinct boundary anchors, with length $\Gamma_\infty$. Projecting $\mathcal T_\infty$ onto an arbitrary admissible disk $\Sigma$ gives
\begin{equation}
 \inf_{\mathcal T\subset\Sigma}L(\mathcal T)
 \leq L(\Pi_\Sigma\mathcal T_\infty)
 \leq\Gamma_\infty.
\end{equation}
Taking the supremum over all admissible disks therefore yields the global upper bound
\begin{equation}
 \Gamma_{\rm mm}(\hat t)\leq\Gamma_\infty.
\end{equation}
This bound applies to general multipartite networks, independently of their junction structure, provided that the projection preserves the required boundary and homology conditions. Ordinary HRT geodesics and multipartite Steiner networks are particular applications of this construction. For ordinary HRT geodesics, the bound reduces to $L_{\rm HRT}(\hat t)\leq L_{\rm BTZ}$.

\paragraph{Lower bound from the exterior collar and interior tube.}

\begin{figure}[h!]
 \centering
 \includegraphics[width=0.98\linewidth]{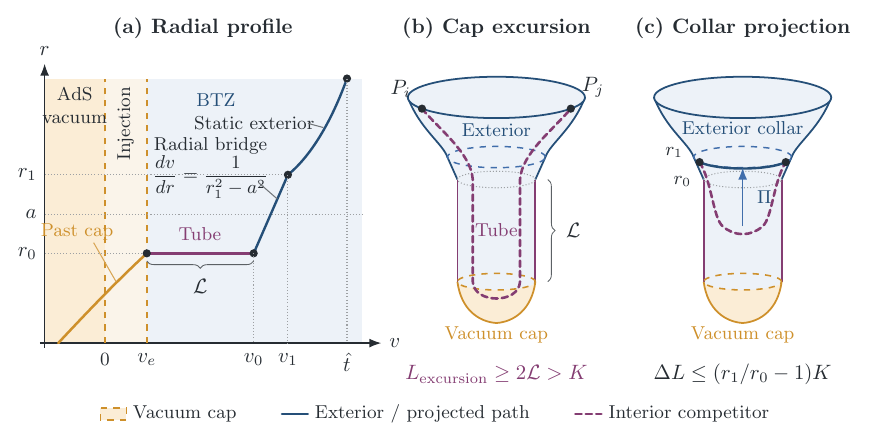}
 \caption{Exterior collar and interior tube construction. (a) Radial profile of the achronal comparison disk in Eddington--Finkelstein coordinates. The static BTZ exterior is connected through a radial bridge to a constant-radius spacelike tube, followed by a regular past cap. (b) A terminal-to-terminal path visiting the cap must traverse the tube twice, paying a length cost of at least $2\mathcal L$. (c) Interior competitors that do not reach the cap are projected radially onto the circle $r=r_1$, with an additional length cost bounded by $(r_1/r_0-1)K$.}
 \label{fig:exterior-collar-tube}
\end{figure}

While the exterior projection provides a global upper bound on $\Gamma_{\rm mm}(\hat t)$, establishing saturation requires a complementary lower bound approaching $\Gamma_\infty$. To this end, we construct an admissible disk $\Sigma_*$ containing an extended spacelike tube inside the black hole, as illustrated in Fig.~\ref{fig:exterior-collar-tube}(a). The construction applies to reduced trees connecting an arbitrary finite number $q\geq 2$ of distinct boundary anchors, independently of their junction structure. Starting from the boundary at time $\hat t$, we follow the constant-time BTZ slice down to $r=r_1>a$. A radial bridge satisfying $dv/dr=(r_1^2-a^2)^{-1}$ then connects the exterior to the interior at $r=r_0<a$. From this point, the disk extends toward earlier advanced times at fixed radius $r=r_0$ until it reaches the end of energy injection at $v=v_e$, forming a spacelike tube. Finally, we attach a regular past cap to close the disk. For a finite-duration shell, the cap follows $dv/dr=(1+r^2)^{-1}$ through the injection layer into the AdS vacuum region, with the radii chosen such that the disk closes smoothly at the regular vacuum axis $r=0$. For this particular construction, each radial piece satisfies $dr/dv>f/2$, whereas future-directed causal curves with $dv>0$ satisfy $dr/dv\leq f/2$, ensuring that the completed disk is achronal.

Having constructed an admissible disk $\Sigma_*$, we obtain a lower bound on the maximin network length by minimizing over all networks on this disk,
\begin{equation}
 \Gamma_{\rm mm}(\hat t)\geq
 \inf_{\mathcal T\subset\Sigma_*}L(\mathcal T).
\end{equation}
To estimate the right-hand side, we note that any network entirely contained in the static exterior has length $L(\mathcal T)\geq\Gamma_\infty$. Thus, it suffices to consider a competing tree $\mathcal T_{\Sigma_*}$ that enters the interior and satisfies
\begin{equation}
 L(\mathcal T_{\Sigma_*})<\Gamma_\infty.
\end{equation}
We first bound the length available to its interior portions. For a network with $q$ distinct boundary anchors at angular positions $\phi_i$, $i=1,\ldots,q$, choose mutually disjoint neighborhoods of the boundary anchors, defined by $r\geq r_c>r_1$ and $|\phi-\phi_i|<\eta$. The competing tree must contain a path exiting each neighborhood. Using the static BTZ exterior metric, the length of each such path is bounded below by $\log(2\Lambda)-C$, where $C=\max\{\log(2r_c),\log(1/\eta)\}$. Since these $q$ paths are mutually disjoint and the regulated static minimum is $q\log(2\Lambda)+\Gamma_\infty+o(1)$, the remaining network length satisfies
\begin{equation}
 L_{\rm rem}(\mathcal T_{\Sigma_*})\leq\Gamma_\infty+qC+o(1).
\end{equation}
We may therefore choose a finite upper bound $K=\Gamma_\infty+qC+1$ for sufficiently large $\Lambda$. With the boundary anchors, $r_c$, and $\eta$ fixed, this bound is independent of the competing tree, the UV cutoff, the boundary time, and the choice of $r_0$ and $r_1$ near the horizon.

We now use the freedom in constructing $\Sigma_*$ to control the competing trees. The proper length of the spacelike tube is
\begin{equation}
 \mathcal L=\sqrt{a^2-r_0^2}\left[
 \hat t-v_e-
 \frac1a\operatorname{artanh}\frac a{r_1}-
 \frac{r_1-r_0}{r_1^2-a^2}\right].
 \label{eq:comparison-tube}
\end{equation}
For fixed $r_0$ and $r_1$, the tube length $\mathcal L$ grows linearly with the boundary time $\hat t$, whereas the upper bound $K$ on the remaining network length is independent of $\hat t$. Therefore, at sufficiently late boundary times, we can always construct an admissible disk $\Sigma_*$ with a spacelike tube satisfying
\begin{equation}
 2\mathcal L>K.
\end{equation}
As illustrated in Fig.~\ref{fig:exterior-collar-tube}(b), if a reduced tree reaches the past cap, it must contain a path connecting two boundary anchors that traverses the tube at least twice, paying a length cost of at least $2\mathcal L$, independently of the number of boundary anchors. This construction thus excludes all competing trees that reach the past cap and whose lengths are smaller than the static minimum.

It remains to consider competing trees that extend below $r=r_1$ without reaching the cap. As illustrated in Fig.~\ref{fig:exterior-collar-tube}(c), we project all portions of $\mathcal T_{\Sigma_*}$ below $r=r_1$ radially onto the circle $r=r_1$, obtaining a network $\mathcal T_{\rm proj}$ entirely contained in the static exterior. Since the angular radius increases by at most a factor of $r_1/r_0$, the change in network length satisfies
\begin{equation}
 \Delta L\equiv L(\mathcal T_{\rm proj})-L(\mathcal T_{\Sigma_*})
 \leq\left(\frac{r_1}{r_0}-1\right)K.
\end{equation}
The same estimate holds for overlapping projected edges when their lengths are counted separately. Since the projected network lies entirely in the static exterior, its length satisfies $L(\mathcal T_{\rm proj})\geq\Gamma_\infty$. Consequently,
\begin{equation}
 L(\mathcal T_{\Sigma_*})\geq
 \Gamma_\infty-\left(\frac{r_1}{r_0}-1\right)K.
\end{equation}
This inequality holds for every competing tree whose length is smaller than $\Gamma_\infty$, while all other trees trivially satisfy the same bound. Taking the infimum over all networks on $\Sigma_*$, we obtain
\begin{equation}
 \Gamma_{\rm mm}(\hat t)\geq
 \inf_{\mathcal T\subset\Sigma_*}L(\mathcal T)
 \geq\Gamma_\infty-\left(\frac{r_1}{r_0}-1\right)K.
\end{equation}

\paragraph{Asymptotic and finite-time saturation.}
Combining the upper bound from exterior projection with the lower bound obtained on $\Sigma_*$, we have
\begin{equation}
 \Gamma_\infty-\left(\frac{r_1}{r_0}-1\right)K
 \leq\Gamma_{\rm mm}(\hat t)
 \leq\Gamma_\infty,
\end{equation}
provided that the tube is sufficiently long to satisfy $2\mathcal L>K$. Since $K$ remains uniformly bounded as $r_0,r_1\to a$, the difference between the upper and lower bounds can be made arbitrarily small by choosing both radii sufficiently close to the horizon and subsequently taking $\hat t$ sufficiently large. This establishes asymptotic saturation,
\begin{equation}
 \lim_{\hat t\to\infty}\Gamma_{\rm mm}(\hat t)=\Gamma_\infty.
\end{equation}

To establish exact saturation at a finite boundary time, suppose that every admissible static network touching the circle $r=r_1$ is longer than the static minimum by at least a positive amount $\delta_{\rm collar}$. Since the projected competing network necessarily touches this circle, we have
\begin{equation}
 L(\mathcal T_{\rm proj})\geq\Gamma_\infty+\delta_{\rm collar},
\end{equation}
and hence
\begin{equation}
 L(\mathcal T_{\Sigma_*})\geq
 \Gamma_\infty+\delta_{\rm collar}
 -\left(\frac{r_1}{r_0}-1\right)K.
\end{equation}
If the radii can be chosen such that
\begin{equation}
 \delta_{\rm collar}>
 \left(\frac{r_1}{r_0}-1\right)K,
\end{equation}
all interior-entering competitors with lengths below the static minimum are excluded. Provided that $\Sigma_*$ contains the static minimizing network, we then obtain
\begin{equation}
 \Gamma_\infty=
 \inf_{\mathcal T\subset\Sigma_*}L(\mathcal T)
 \leq\Gamma_{\rm mm}(\hat t)
 \leq\Gamma_\infty,
\end{equation}
which establishes exact saturation at finite time. These comparisons remain valid after removing the UV cutoff, provided that the positive collar gap survives this limit. 

We will use these geometric comparisons below to establish finite-size saturation bounds and to study unequal partitions and relative cuts.

\paragraph{Exact saturation time of ordinary entanglement entropy for the smooth shell.}
While the exact saturation time $\hat t_{\rm EE}=w/2$ has already been established for the thin shell, we now determine the corresponding saturation time for the reference smooth shell with injection duration $\tau$. The direct extremal comparison in App.~\ref{app:hrt-smooth} establishes saturation for $\hat t\geq\tau+w/2$. To exclude earlier saturation, we establish a strictly positive length deficit that is uniform over all admissible disks.

\begin{figure}[h!]
 \centering
 \includegraphics[width=0.58\linewidth]{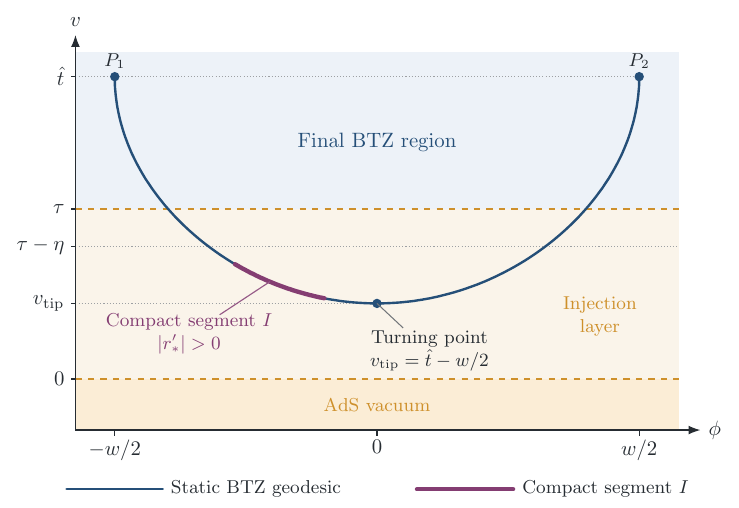}
 \caption{Static BTZ geodesic projected onto the $(\phi,v)$ plane before ordinary entanglement saturation. For $\hat t<\tau+w/2$, the turning point lies at $v_{\rm tip}=\hat t-w/2<\tau$. A compact segment $I$ can therefore be chosen away from the turning point, satisfying $v_{\rm static}<\tau-\eta$ and $|r_*'|>0$. The existence of this segment ensures a strictly positive projected-length deficit uniform over all admissible disks.}
 \label{fig:strict-deficit}
\end{figure}

Here $L_{\rm static}$ denotes the length of the reference geodesic evaluated in the final static BTZ metric, even when its coordinate trajectory extends into the region before the end of energy injection in the dynamical Vaidya spacetime. In contrast, $L_{\rm proj}$ denotes the length of this curve after projection onto an admissible disk $\Sigma$, evaluated in the actual Vaidya metric. As illustrated in Fig.~\ref{fig:strict-deficit}, we choose a compact segment $I$ of the static BTZ geodesic that lies before the end of energy injection and does not contain the turning point, such that
\begin{equation}
 v_{\rm static}=\hat t+r_*<\tau-\eta,
 \qquad |r_*'|>0,
\end{equation}
where $\eta>0$ and $M(v)<\mu$ for $v<\tau$. Upon projection onto an admissible disk, there are two possibilities. If the time displacement reaches $|V|=\eta/2$ along the boundary-anchored leg, the temporal deformation itself produces a length deficit. By the Cauchy--Schwarz inequality,
\begin{equation}
 \int\mathcal D\,d\sigma
 \geq\frac{(\eta/2)^2}{\int d\sigma/f_B}>0.
\end{equation}
Otherwise, the projected compact segment remains in the region where $M(v)<\mu$. Defining $\delta=\mu-M(\tau-\eta/2)>0$, we obtain
\begin{equation}
 \mathcal D\geq\frac{f_B\delta}{f_B+\delta}(r_*')^2.
\end{equation}
Thus, whether the projection substantially displaces the curve in time or leaves it within the region where the mass has not reached its final value, a strictly positive length deficit is unavoidable:
\begin{equation}
 L_{\rm static}-L_{\rm proj}
 \geq\frac12\int\mathcal D\,d\sigma.
\end{equation}

To ensure that the strictly positive length deficit survives the removal of the UV cutoff, we establish an explicit lower bound independent of the choice of admissible disk. Consider a static BTZ chord of angular separation $d$, whose regulated length and turning radius are
\begin{equation}
 \ell_B(d;\Lambda)=2\operatorname{arsinh}\!\left[
 \frac{\Lambda}{a}\sinh\frac{ad}{2}\right],\qquad
 q_\Lambda=\frac{a\cosh(ad/2)}{\sqrt{\sinh^2(ad/2)+(a/\Lambda)^2}}.
 \label{eq:thermal-regulated-chord}
\end{equation}
Along this chord, $f_B=(q_\Lambda^2-a^2)\cosh^2\sigma$, with $\sigma=0$ at the turning point. Using
\begin{equation}
 \int\frac{d\sigma}{f_B}\leq\frac{2}{q_\Lambda^2-a^2},
\end{equation}
the length deficits in the two cases discussed above are bounded below by
\begin{equation}
 \begin{aligned}
 \epsilon_{1,\Lambda}
 &=\frac{\eta^2(q_\Lambda^2-a^2)}{16},\\
 \epsilon_{2,\Lambda}
 &=\frac12\int_I
 \frac{f_B\delta}{f_B+\delta}(r_*')^2\,d\sigma,
 \end{aligned}
\end{equation}
where $I$ denotes the compact segment satisfying the conditions above. Since $q_\Lambda\to a\coth(ad/2)>a$ as $\Lambda\to\infty$, the first bound satisfies
\begin{equation}
 \lim_{\Lambda\to\infty}\epsilon_{1,\Lambda}
 =\frac{\eta^2a^2}{16\sinh^2(ad/2)}>0.
\end{equation}
The second bound also has a strictly positive limit, since the integrand converges to a strictly positive function on the fixed compact segment $I$. Consequently, defining $\epsilon_\Lambda=\min\{\epsilon_{1,\Lambda},\epsilon_{2,\Lambda}\}$, we obtain
\begin{equation}
 L_{\rm proj}\leq L_{\rm static}-\epsilon_\Lambda,
 \qquad
 \epsilon_\infty\equiv
 \lim_{\Lambda\to\infty}\epsilon_\Lambda>0.
\end{equation}
Thus, the length deficit remains strictly positive after removing the UV cutoff and is uniform over all admissible disks.

For a short arc of angular width $w<\pi$, the turning point of the static BTZ geodesic lies at advanced time $v_{\rm tip}=\hat t-w/2$. Therefore, whenever $\hat t<\tau+w/2$, the turning point lies before the end of energy injection, ensuring the existence of a compact segment $I$ satisfying the above conditions, as illustrated in Fig.~\ref{fig:strict-deficit}. Taking the supremum over all admissible disks~\cite{Wall,MarolfWallWang} and removing the UV cutoff therefore gives
\begin{equation}
 L_{\rm HRT}(\hat t)=\sup_\Sigma\inf_{\gamma\subset\Sigma}L(\gamma)
 \leq\sup_\Sigma L_{\rm proj}(\Sigma)
 \leq L_{\rm static}-\epsilon_\infty
 <L_{\rm static}=L_{\rm BTZ},
 \qquad \hat t<\tau+\frac{w}{2},
\end{equation}
Combined with the saturation established by the direct extremal comparison, this determines the exact saturation time of ordinary entanglement entropy for the reference smooth shell,
\begin{equation}
 \hat t_{\rm EE}=\tau+\frac{w}{2}.
\end{equation}
The thin-shell result $\hat t_{\rm EE}=w/2$ is recovered in the limit $\tau\to0$.

\section{Tripartite Steiner networks and large-system scaling}
\label{app:tripartite-networks}

In this appendix, we provide the supplementary derivations and geometric proofs for tripartite genuine multi-entropy, including the optimality of the symmetric radial network, the saturation value and bounds on the saturation time, the geometric confinement mechanism when one subsystem covers at least half the boundary circle, and the scaling behavior in the large-system limit. We use $\hat t=t/R$, $\tilde t=\hat t/\theta$, and $\xi=a\hat t$. For three equal arcs, $\theta=\pi/3$, $\ell=R\theta$, and $4G_Ns_{\rm th}\ell=a\theta$. The common cutoff is removed before taking the large-$a$ limit, and all lengths are renormalized unless otherwise specified.

\subsection{Radial network: exact solution, optimality and early dynamics}
\label{app:radial-dynamics}

In this subsection, we derive the exact solution for the symmetric radial network and establish its maximin optimality through upper and lower length bounds. We then use this solution to derive the quartic onset of GM and establish its continued growth after ordinary entanglement saturation for the reference parameters.

\paragraph{Symmetric Y-shaped geodesic network.}
The three radial legs have $E^-=J=0$ in the vacuum. The three radial legs meet at the center $r=0$ with mutual angles of $2\pi/3$. Their outward-pointing unit tangent vectors sum to zero, ensuring that the network is stationary under variations of the junction position. Let $s$ denote the shell-crossing radius and define $b=\sqrt{1+s^2}$. Parametrizing each leg by its proper length $\sigma$ increasing from the junction towards the boundary, we obtain the following relations on the AdS side of the shell:
\begin{equation}
 v=\arctan r-\arctan s,\qquad \dot r_-=b,\qquad \dot v_-=1/b,\qquad L_{\rm vac}=\operatorname{arsinh}s.
\end{equation}
The matching conditions of App.~\ref{app:thin-exact-hrt} give $e=p_v=-E^+=\mu/(2b)$, $\dot v_+=1/b$ and $\dot r_+=b-e$. The BTZ first integral $\dot r^2=r^2-a^2+e^2$ yields, with proper length $\lambda$ measured from the shell,
\begin{equation}
 r(\lambda)=s\cosh\lambda+(b-e)\sinh\lambda,\qquad L_{\rm BTZ,ren}=-\log(s+b-e).
\end{equation}
The latter follows by subtracting $\log(2\Lambda)$ from the length at $r=\Lambda$.

To determine $s$ at a given boundary time, set $\chi=1/\dot v=d\sigma/dv$. The radial unit-speed condition and \eqref{eq:hrt-advanced-time} give
\begin{equation}
 \frac{dr}{dv}=\frac{\chi^2+f}{2},\qquad \frac{d\chi}{dv}=r\chi,\qquad \frac{dX}{dv}=\frac{X^2+1-M(v)}2,\quad X=r+\chi.
\end{equation}
In BTZ, the Riccati equation with $X(\hat t)=\infty$ gives $X(v)=a\coth[a(\hat t-v)/2]$. At the shell, $X_s=X(0)=s+b$, so $2b=X_s+X_s^{-1}$. Hence
\begin{equation}
 e^{L_{\rm leg}}=e^{L_{\rm vac}+L_{\rm BTZ,ren}}=\frac{s+b}{s+b-e}=\frac{X_s^2+1}{X_s^2-a^2}=1+\frac{\mu}{a^2}\sinh^2(a\hat t/2)=F_Y(\hat t).
\end{equation}
Differentiating gives $\partial_{\hat t} L_{\rm leg}=e$ (equivalently the endpoint momentum variation), establishing \eqref{eq:geo-FY}. The optimality of this branch are addressed below.

\paragraph{Maximin optimality.}
We first establish the upper bound $\Gamma_{\rm mm}\leq 3L_{\rm leg}$. On any admissible disk $\Sigma$, the three radial sections connecting the boundary anchors to the regular center form a trial tree. The minimal network length on $\Sigma$ cannot exceed the length of this trial tree. It therefore suffices to show that each radial section has length at most $L_{\rm leg}$.

Parametrize each radial section outwards by $\lambda$, with $p=dv/d\lambda$ and $q=dr/d\lambda$. Using a timelike radial flow $\partial_v-\beta\partial_r$ with $f+2\beta>0$, the outward orientation requires $q+\beta p\geq0$. Together with the achronality condition $p(2q-fp)\geq0$, this implies $p\geq0$, with $q\geq0$ when $p=0$. We can therefore use the advanced time $v$ to parametrize the radial section wherever $p>0$. Its length density is
\begin{equation}
 \mathcal L_r(r,r')=\sqrt{2r'-r^2-1+M(v)},\qquad r'=\frac{dr}{dv}.
\end{equation}

We take one radial leg of the symmetric Y-shaped geodesic network constructed above as the reference geodesic, denoted by $r_{\rm ref}(v)$, and define $\chi_{\rm ref}=\mathcal L_r(r_{\rm ref},r_{\rm ref}')$. The radial geodesic equation gives $\chi_{\rm ref}'=r_{\rm ref}\chi_{\rm ref}$. Since $\mathcal L_r$ is concave in $(r,r')$, its tangent plane at the reference geodesic provides an upper bound,
\begin{equation}
 \mathcal L_r(r,r')-\chi_{\rm ref}
 \leq\frac{(r-r_{\rm ref})'-r_{\rm ref}(r-r_{\rm ref})}{\chi_{\rm ref}}
 =\frac{d}{dv}\left(\frac{r-r_{\rm ref}}{\chi_{\rm ref}}\right).
\end{equation}
The same inequality extends to constant-$v$ segments using the homogeneous length density.

Let $s$ be the shell-crossing radius of an arbitrary trial radial section on $\Sigma$, and $s_{\rm ref}$ that of the reference geodesic belonging to the symmetric Y-shaped network. Integrating the above inequality from the shell to the common regulated boundary endpoint gives
\begin{equation}
 L_{\rm BTZ}^{\rm trial}-L_{\rm BTZ}^{\rm ref}
 \leq-\frac{s-s_{\rm ref}}{\sqrt{1+s_{\rm ref}^2}},
\end{equation}
where we have used $\chi_{\rm ref}(0)=\sqrt{1+s_{\rm ref}^2}$. In the vacuum region, the radial length is bounded by that of a constant-global-time section. By the concavity of $\operatorname{arsinh}s$,
\begin{equation}
 L_{\rm vac}^{\rm trial}-L_{\rm vac}^{\rm ref}
 \leq\operatorname{arsinh}s-\operatorname{arsinh}s_{\rm ref}
 \leq\frac{s-s_{\rm ref}}{\sqrt{1+s_{\rm ref}^2}}.
\end{equation}
The shell-crossing terms cancel when the vacuum and BTZ contributions are added, yielding
\begin{equation}
 L_{\rm leg}^{\rm trial}\leq L_{\rm leg}=L_{\rm vac}^{\rm ref}+L_{\rm BTZ}^{\rm ref}.
\end{equation}
Since this bound holds for all three radial sections on any admissible disk, minimizing over networks on each disk and then maximizing over disks gives
\begin{equation}
 \Gamma_{\rm mm}
 =\sup_\Sigma\inf_{\mathcal N\subset\Sigma}L(\mathcal N)
 \leq\sup_\Sigma\sum_{i=1}^3 L_{{\rm leg},i}^{\rm trial}(\Sigma)
 \leq3L_{\rm leg}.
\end{equation}
The same concavity argument applies to finite-duration shells with a regular reference radial geodesic.

For the reverse comparison, rotate the stationary leg into an admissible disk with metric $d\sigma^2+r(\sigma)^2d\phi^2$, where $\sigma=0$ at the regular center. For $r(\sigma)\ge\sigma$, define $H_i=\sigma\cos(\phi-\phi_i)$, where $\phi_i$ are the three anchor angles. Then
\begin{equation}
 |\nabla H_i|^2=\cos^2(\phi-\phi_i)+\frac{\sigma^2}{r(\sigma)^2}\sin^2(\phi-\phi_i)\le1,\qquad \sum_{i=1}^3 H_i=0.
\end{equation}
For a spanning tree with a common branch point $P$ and regulated anchors $P_i$, its three paths satisfy $\operatorname{len}(P\to P_i)\ge H_i(P_i)-H_i(P)$. Summing cancels the branch-point terms and gives a regulated total length at least $3\sigma_\Lambda$, where $\sigma_\Lambda$ is the proper length from the center to $r=\Lambda$ on the disk. Subtracting $3\log(2\Lambda)$ and removing the cutoff yields the lower bound $\Gamma_{\rm mm}\geq3L_{\rm leg}$. Combining this with the upper bound $\Gamma_{\rm mm}\leq3L_{\rm leg}$ established above, we obtain
\begin{equation}
 \Gamma_{\rm mm}=3L_{\rm leg}.
\end{equation}
Thus, the symmetric Y-shaped geodesic network realizes the maximin value whenever the calibration condition $r(\sigma)\geq\sigma$ is satisfied.

It remains to verify the condition $r(\sigma)\geq\sigma$ required by the calibration. In the vacuum region, this follows directly from $r=\sinh\sigma\geq\sigma$. In the BTZ region, the exact radial solution gives $\sigma=L_{\rm leg}+\log(r+dr/d\sigma)$, with $(dr/d\sigma)^2=r^2+e^2-a^2$. Using $L_{\rm leg}=\log F_Y(\hat t)$, we obtain
\begin{equation}
 r-\sigma\geq r-\log\bigl(r+\sqrt{r^2+e^2-a^2}\bigr)-\log F_Y(\hat t).
\end{equation}
To obtain a lower bound independent of $r$, we minimize the right-hand side with respect to $r$. For $e^2<1+a^2$, its derivative $1-1/\sqrt{r^2+e^2-a^2}$ vanishes at the minimum $r_m=\sqrt{1+a^2-e^2}$. Hence
\begin{equation}
 r-\sigma\geq B(\hat t)=r_m-\log(1+r_m)-\log F_Y(\hat t),\qquad r_m=\sqrt{1+a^2-e^2}.
 \label{eq:geom-slack}
\end{equation}
Therefore, $B(\hat t)\geq0$ is a sufficient condition for the symmetric Y-shaped geodesic network to be maximin optimal. This condition holds at sufficiently early times for every fixed $a$. For $a=1/4$, $B(\hat t)$ decreases monotonically and $B(1.083)>7.37\times10^{-5}>0$, establishing $\Gamma_{\rm mm}=3L_{\rm leg}$ throughout $0<\hat t\leq1.083$. 

\paragraph{Early growth and evolution after ordinary saturation.}
In the vacuum the radial length is zero after subtraction, while $L_X(0)=2\log\sin\theta$ by \eqref{eq:vacuum-geodesic}. Thus
\begin{equation}
 4G_N GM^{(3)}(0)=-3\log\sin\theta=\delta_Y=3\log(2/\sqrt3).
\end{equation}
Expanding $\log F_Y$ in the early-time limit $\hat t\to0^+$ at fixed $a$ and using \eqref{eq:hrt-short-time}, we obtain
\begin{equation}
 \Delta L_{\rm leg}=\frac\mu4 \hat t^2-\frac{\mu(a^2+3)}{96}\hat t^4+O(\hat t^6),\qquad
 \Delta(L_X/2)=\Delta L_{\rm leg}-\frac{\mu J_0^2}{16}\hat t^4+O(\hat t^6).
\end{equation}
The radial calibration holds at early times. With $J_0=\cot\theta$ and $3J_0^2=1$, the genuine subtraction gives $4G_N\Delta GM^{(3)}=\mu \hat t^4/16+O(\hat t^6)$, as in \eqref{eq:geo-gm-quartic}.

Before ordinary entanglement saturation, the ordinary HRT geodesic has a half-opening angle of $\theta=\pi/3$, whereas extending a radial leg of the Y-shaped network through the center gives a geodesic with a half-opening angle of $\pi/2$, corresponding to $u_Y=s_Y/\sqrt{1+s_Y^2}$. We therefore have
\begin{equation}
 \Theta(u_{\rm HRT})=\theta=\frac{\pi}{3}
 <\frac{\pi}{2}=\Theta(u_Y).
\end{equation}
Provided that the short-arc HRT geodesic and the radial solution lie on the larger-root branch of \eqref{eq:hrt-root-matching}, $\Theta(u)$ is strictly increasing ($d\Theta/du>0$) and $s(u)$ is strictly decreasing ($ds/du<0$) at fixed $\hat t$. We therefore obtain
\begin{equation}
 u_{\rm HRT}<u_Y,\qquad s_{\rm HRT}>s_Y,
\end{equation}
where $s_{\rm HRT}$ and $s_Y$ are the shell-crossing radii of the ordinary HRT geodesic and the radial leg, respectively. It follows that
\begin{equation}
 \partial_{\hat t}(L_X/2)=\frac{\mu u_{\rm HRT}}{2s_{\rm HRT}}<\frac{\mu u_Y}{2s_Y}=e=\partial_{\hat t}L_{\rm leg}.
\end{equation}
Whenever the symmetric radial network is maximin optimal, the growth rate of GM before ordinary entanglement saturation is therefore
\begin{equation}
 4G_N\partial_{\hat t}GM^{(3)}
 =3\left[\partial_{\hat t}L_{\rm leg}-\partial_{\hat t}(L_X/2)\right]
 =\frac{3\mu}{2}\left(\frac{u_Y}{s_Y}-\frac{u_{\rm HRT}}{s_{\rm HRT}}\right)>0.
 \label{eq:before-sat--}
\end{equation}
After ordinary entanglement saturation, the ordinary entropy contribution becomes stationary, and the optimal radial network gives $4G_N\partial_{\hat t}GM^{(3)}=3e>0$.

For the reference value $a=1/4$, both the short-arc HRT geodesic and the radial solution lie on the larger-root branch of \eqref{eq:hrt-root-matching} throughout $0<\hat t<\theta$, while the symmetric radial network remains maximin optimal throughout $0<\hat t\leq1.083$. Consequently, GM increases monotonically both before and during a finite time interval after ordinary entanglement saturation, with
\begin{equation}
    \partial_{\hat t}GM^{(3)}>0,\qquad 0<\hat t\leq1.083.
\end{equation}

\subsection{GM saturation value and bounds on the saturation time}
\label{app:gm-saturation}

In this subsection, we determine the late-time saturation value of GM from the minimal Steiner tree in the final BTZ geometry and establish bounds on its saturation time.

\paragraph{Saturation value from the static Steiner tree.}
On a constant-time slice of the BTZ exterior, the metric takes the form $d\rho^2+\cosh^2\rho\,d\chi^2$, where $r=a\cosh\rho$ and $\chi=a\phi$. The covering coordinates $(X,Z)=e^\chi(\tanh\rho,\operatorname{sech}\rho)$ map the geometry into the hyperbolic upper half-plane, as illustrated in Fig.~\ref{fig:static-steiner-triangle}(a). For fixed boundary lifts, the sum of the Busemann distances is convex in the junction position and is minimized when the three legs meet at $120^\circ$. Denoting the regulated leg lengths by $d_i$, the hyperbolic law of cosines (Fig.~\ref{fig:static-steiner-triangle}(b)) gives
\begin{equation}
 \cosh D_{ij}=\cosh d_i\cosh d_j+\tfrac12\sinh d_i\sinh d_j,
 \qquad D_{ij}=d_i+d_j+\log(3/4)+o(1).
\end{equation}
Summing over pairs and subtracting the common boundary divergences yields the half-perimeter formula~\cite{HarperTakayanagiTsuda,Anegawa}
\begin{equation}
 \Gamma=\tfrac12\sum_{i<j}L_{ij}+\delta_Y
 =\frac12(L_{12}+L_{23}+L_{31})+3\log\frac{2}{\sqrt3}.
 \label{eq:half-perimeter}
\end{equation}
This formula does not require equal subsystem sizes and therefore applies equally to \emph{unequal tripartitions}, with the $L_{ij}$ evaluated in the perimeter-minimizing lift. For the special case of an equal tripartition, the lifted length $L_{\rm BTZ}(d)=2\log[\sinh(ad/2)/a]$ increases with the lifted separation $d>0$. Thus consecutive anchors, with lifted separations $2\theta,2\theta,4\theta$ for the three sides, minimize the perimeter. It follows that
\begin{equation}
 \Gamma_\infty=L_s+\tfrac12 L_l+\delta_Y,\qquad
 4G_N GM_\infty^{(3)}
 =\Gamma_\infty-\tfrac32 L_s
 =\log[2\cosh(a\theta)]+\delta_Y,
\end{equation}
where $L_s=L_{\rm BTZ}(2\theta)$ and $L_l=L_{\rm BTZ}(4\theta)$ on the covering space. This gives \eqref{eq:geo-gm-final}.

To establish that $\Gamma_\infty$ indeed determines the late-time value of the dynamical maximin network, we use the geometric comparison methods developed in App.~\ref{app:geometric-bounds}. The exterior projection of the static Steiner tree onto any admissible disk gives the global upper bound $\Gamma_{\rm mm}(\hat t)\leq\Gamma_\infty$. Conversely, the exterior collar and interior tube construction gives a lower bound at sufficiently late times,
\begin{equation}
 \Gamma_\infty-\left(\frac{r_1}{r_0}-1\right)K
 \leq\Gamma_{\rm mm}(\hat t)\leq\Gamma_\infty.
\end{equation}
Since $K$ remains uniformly bounded as $r_0,r_1\to a$, the difference between the upper and lower bounds can be made arbitrarily small. We therefore obtain
\begin{equation}
 \lim_{\hat t\to\infty}\Gamma_{\rm mm}(\hat t)=\Gamma_\infty.
\end{equation}
This establishes that $\Gamma_\infty$ is indeed the late-time saturation value of $\Gamma_{\rm mm}$.

\paragraph{Lower bound on the GM saturation time.}
The radial comparison $\Gamma_{\rm mm}\leq3\log F_Y(\hat t)$ provides a lower bound on the GM saturation time without requiring the symmetric Y-shaped network to be optimal. Define the contact time $\hat t_c$ by
\begin{equation}
 3\log F_Y(\hat t_c)=\Gamma_\infty.
\end{equation}
Substituting the explicit expressions for $F_Y$ and $\Gamma_\infty$ gives
\begin{equation}
 \hat t_c=\frac1a\operatorname{arcosh}\left[\frac{1-a^2+(4a/\sqrt3)\sinh(a\theta)[2\cosh(a\theta)]^{1/3}}{1+a^2}\right],
\end{equation}
which is \eqref{eq:gm-contact-main}. For every finite $a>0$, the radial solution remains regular up to $\hat t_c$, as $X_s=a\coth(a\hat t/2)>1$ throughout this interval. Moreover, $3\log F_Y(\theta)<\Gamma_\infty$ implies $\hat t_c>\theta$. Since the ordinary entropy contribution is stationary for $\hat t\geq\theta$, the radial upper bound excludes GM saturation for $\theta\leq\hat t<\hat t_c$. Therefore,
\begin{equation}
 t_{\rm GM}\geq R\hat t_c>t_{\rm EE}.
\end{equation}

\begin{figure}[h!]
\centering
\includegraphics[width=0.78\linewidth]{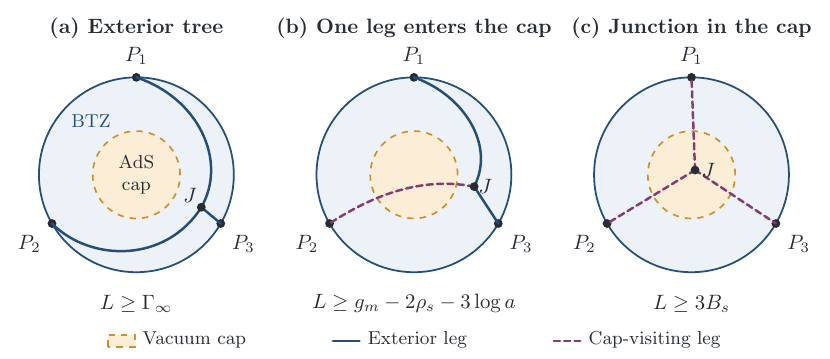}
\caption{Cap construction used to bound the GM saturation time from above. The admissible disk is obtained by gluing a constant-time BTZ exterior to a vacuum AdS cap at the shell $v=0$. Panel (a) shows a network that remains entirely in the BTZ region. Panel (b) shows a competitor with one leg entering the cap. Panel (c) shows a competitor whose junction lies in the cap, or equivalently a configuration with at least two legs entering the cap. The cap construction provides lower bounds on the lengths of the latter two types of competitors, which eventually exceed the static Steiner value $\Gamma_\infty$.}
\label{fig:cap-comparison}
\end{figure}

\paragraph{Upper bound on the GM saturation time.}
We construct an admissible disk by gluing a constant-time BTZ exterior to a vacuum AdS cap at the shell $v=0$, as shown in Fig.~\ref{fig:cap-comparison}. The matching radius is $r_s=a\coth(a\hat t)$. In the coordinates $r=a\cosh\rho$ and $\chi=a\phi$, the matching surface is located at
\begin{equation}
 \rho_s=\log\coth\frac{a\hat t}{2}.
\end{equation}

To exclude competitors that still enter the vacuum cap, it is enough to distinguish two cases. If the junction lies in the cap, or if at least two legs enter the cap, the total renormalized length is bounded below by
\begin{equation}
 L_{\rm cap}^{(1)}\ge 3B_s,
 \qquad B_s=-\rho_s-\log a.
\end{equation}
If only one leg enters the cap, minimizing the remaining two exterior legs gives the lower bound
\begin{equation}
 L_{\rm cap}^{(2)}\ge g_m-2\rho_s-3\log a, \qquad g_m=\rho_m+2\log(C\cosh\rho_m-\sinh\rho_m),
\end{equation}
where
\begin{equation}
 \rho_m=\operatorname{artanh}\!\left[\max\!\left(0,\frac{2-C}{2C-1}\right)\right],
 \qquad
 C=\cosh(a\theta).
\end{equation}
Both lower bounds increase with $\hat t$.

Meanwhile, the static Steiner tree fits entirely in the BTZ region once
\begin{equation}
 \hat t\ge \hat t_{\rm fit},
 \qquad
 \hat t_{\rm fit}
 =\frac1a\operatorname{artanh}\!\left[
 \frac{2\sinh(2a\theta)}{2\cosh(2a\theta)+1}
 \right].
\end{equation}
Once the above lower bounds for cap-entering competitors exceed the static value $\Gamma_\infty$, the static Steiner tree realizes the maximin value. This gives
\begin{equation}
 \begin{split}
 z_\star&=\max\left\{ae^{\Gamma_\infty/3},
 a^{3/2}e^{(\Gamma_\infty-g_m)/2}\right\},\\
 \frac{t_{\rm GM}}{R}
 &\le \hat t_+^{\rm cap}
 :=\max\left\{\hat t_{\rm fit},
 \frac{2}{a}\operatorname{artanh}z_\star\right\},
 \qquad z_\star<1.
 \end{split}
 \label{eq:finite-cap-sharpened}
\end{equation}
For the reference black hole with $a=1/4$, we obtain
\begin{equation}
 \hat t_{\rm fit}\simeq1.389,\qquad
 \hat t_c\simeq1.442,\qquad
 \hat t_+^{\rm cap}\simeq3.291.
\end{equation}
Combining the lower and upper bounds gives
\begin{equation}
 1.442<\frac{t_{\rm GM}}{R}<3.291.
 \label{eq:finite-cap-reference}
\end{equation}

The upper bound in \eqref{eq:finite-cap-sharpened} is finite only when $z_\star<1$. Although this condition holds for the reference black hole with $a=1/4$, it fails for sufficiently large $a$, since
\begin{equation}
 ae^{\Gamma_\infty/3}
 =\frac{2}{\sqrt3}\sinh(a\theta)[2\cosh(a\theta)]^{1/3}
 \longrightarrow\infty
 \qquad (a\to\infty).
\end{equation}
The cap construction therefore does not establish finite-time saturation for arbitrary black hole sizes. More generally, the exterior collar and interior tube construction developed in App.~\ref{app:geometric-bounds} allows us to exclude interior-entering competitors while leaving the static Steiner tree unaffected. For every finite $a>0$, provided that the positive collar gap condition is satisfied, this construction establishes that GM reaches its exact final value within a finite time.

\subsection{Upper bound on the GM saturation time when one subsystem covers at least half the circle}
\label{app:partition-cap-bounds}

We now establish the upper bound $t_{\rm GM}\leq t_{\rm EE}$ for partitions in which the largest subsystem covers at least half the boundary circle ($z\geq\pi$). For ordered angular widths $x\leq y\leq z$ with $z\geq\pi$, the three boundary anchors $P_1,P_2,P_3$ lie within a single arc $AB$ of angular width $W=x+y=2\pi-z\leq\pi$. The final static Steiner tree is entirely contained in the short cap $\mathcal C_{AB}$ bounded by this arc and its static HRT geodesic $\gamma_{AB}$.

For thin-shell collapse, the last ordinary entropy saturation time is $\hat t_{\rm EE}=W/2$. Since the turning point of $\gamma_{AB}$ is $q=a\coth(aW/2)$, every point in the short cap satisfies
\begin{equation}
 v=\hat t+r_*(r)\geq\hat t+r_*(q)
 =\hat t-\frac{W}{2}.
\end{equation}
Thus, for $\hat t>\hat t_{\rm EE}$, the entire short cap lies within the final BTZ region.

\begin{figure}[h!]
 \centering
 \includegraphics[width=0.65\linewidth]{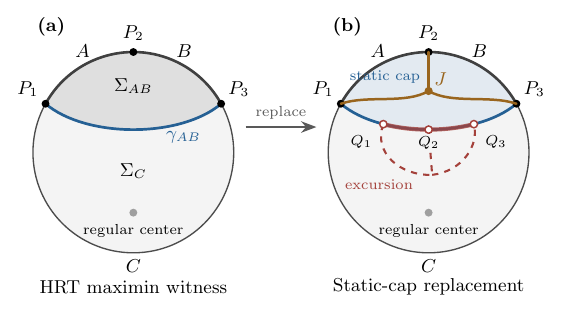}
 \caption{Geometric confinement of the Steiner tree in a short-cap configuration. (a) An HRT maximin disk $\Sigma_{\rm HRT}$ is divided by the globally minimizing geodesic $\gamma_{AB}$ into $\Sigma_{AB}$ and $\Sigma_C$. (b) Replacing $\Sigma_{AB}$ with the static BTZ cap $\mathcal C_{AB}$ gives a new admissible disk $\widetilde\Sigma$. Any connected subtree extending outside the cap (red dashed lines) can be replaced by the segment of $\gamma_{AB}$ between its outermost intersection points $Q_1$ and $Q_3$ without increasing the total length.}
 \label{fig:short-cap-confinement}
\end{figure}

Under the assumption that the ordinary HRT maximin value~\cite{Wall,MarolfWallWang} is attained on a complete achronal disk in our admissible class, there exists a disk $\Sigma_{\rm HRT}$ on which $\gamma_{AB}$ is globally minimizing, as illustrated in Fig.~\ref{fig:short-cap-confinement}(a). The disk is divided by $\gamma_{AB}$ into two regions,
\begin{equation}
 \Sigma_{\rm HRT}=\Sigma_{AB}\cup_{\gamma_{AB}}\Sigma_C.
\end{equation}
We replace $\Sigma_{AB}$ by the static BTZ cap $\mathcal C_{AB}$ while keeping $\Sigma_C$ unchanged, obtaining
\begin{equation}
 \widetilde\Sigma
 =\mathcal C_{AB}\cup_{\gamma_{AB}}\Sigma_C.
 \label{eq:static-cap-replacement}
\end{equation}
To see that this replacement preserves achronality, recall that the fixed-$(r,\phi)$ curves are timelike throughout the exterior $r>a$, since $f(v,r)\geq r^2-a^2>0$. Any timelike curve connecting the interiors of $\mathcal C_{AB}$ and $\Sigma_C$ must cross a timelike fiber through $\gamma_{AB}$. Depending on whether this crossing lies to the past or future of the corresponding point on $\gamma_{AB}$, the curve would violate the achronality of either $\mathcal C_{AB}$ or $\Sigma_{\rm HRT}$. Thus $\widetilde\Sigma$ remains achronal. The replacement also preserves the boundary anchoring, disk topology and regular center.

Consider a competing Steiner tree on $\widetilde\Sigma$ with a connected subtree $\mathcal T_{\rm out}$ extending outside the static cap, as illustrated by the red dashed lines in Fig.~\ref{fig:short-cap-confinement}(b). Let $Q_1,Q_3$ denote its outermost intersection points along $\gamma_{AB}$. Since every subsegment of $\gamma_{AB}$ is minimizing on $\Sigma_{\rm HRT}$, we have
\begin{equation}
 L(\mathcal T_{\rm out})
 \geq L_{\mathcal T_{\rm out}}(Q_1\to Q_3)
 \geq L(\gamma_{AB}[Q_1,Q_3]).
 \label{eq:cap-subtree-comparison}
\end{equation}
Replacing $\mathcal T_{\rm out}$ by $\gamma_{AB}[Q_1,Q_3]$ preserves connectivity, including the intermediate intersection point $Q_2$, without increasing the total length. Applying this replacement to every connected subtree outside the cap confines the entire Steiner optimization to $\mathcal C_{AB}$. Since the static cap contains the final minimizing Steiner tree, it follows that
\begin{equation}
 \inf_{\mathcal T\subset\widetilde\Sigma} L_{\rm ren}(\mathcal T)
 =
 \inf_{\mathcal T\subset\mathcal C_{AB}} L_{\rm ren}(\mathcal T)
 =\Gamma_\infty.
\end{equation}
The disk $\widetilde\Sigma$ therefore provides a lower bound on the maximin network length. Combining this bound with the exterior projection upper bound established in App.~\ref{app:geometric-bounds}, we obtain
\begin{equation}
 \Gamma_\infty\leq\Gamma_{\rm mm}(\hat t)
 \leq\Gamma_\infty,
 \qquad \hat t>\hat t_{\rm EE}.
\end{equation}
Hence $\Gamma_{\rm mm}(\hat t)=\Gamma_\infty$. Since all ordinary HRT lengths have already saturated, the half-perimeter formula gives
\begin{equation}
 4G_N GM^{(3)}(t)
 =\Gamma_\infty-\frac12\sum_{i=A,B,C}L_{i,\infty}
 =\delta_Y,
 \qquad t>t_{\rm EE}.
\end{equation}
We therefore establish
\begin{equation}
t_{\rm GM}\leq t_{\rm EE},\qquad z\geq\pi.
\end{equation}
This argument does not rely on the thin-shell junction conditions and extends to smooth-shell collapse once the entire short cap lies within the final BTZ region. For energy injection ending at $v=\tau$, the corresponding static-cap condition is $\hat t\geq \tau+W/2$.

The mechanism underlying this result is the geometric confinement of the multipartite network by the minimizing HRT geodesic. Once this confinement is established, the optimization of the Steiner tree becomes independent of the remaining collapse geometry.

\subsection{GM in the large-system limit}
\label{app:large-system-limit}

In this subsection, we investigate the scaling of multipartite entanglement in the large-system limit at fixed final temperature and fixed partition ratios. We derive the asymptotic behavior of the relevant geometric lengths and saturation times, and compare the equilibration of GM with that of ordinary entanglement entropy. 

\paragraph{Scaling at fixed thermal time.}
We first consider the large-system limit on the thermal time scale $t\sim T_f^{-1}\ll\ell$, keeping $\xi=a\hat t=2\pi T_ft>0$ fixed as $a\to\infty$. The matching equations \eqref{eq:hrt-root-matching} and \eqref{eq:hrt-angle-matching} yield two asymptotic roots,
\begin{equation}
 \frac{s_-}{a}\to\frac12\tanh(\xi/2),\qquad
 \frac{s_+}{a}\to\frac12\coth(\xi/2).
\end{equation}
The smaller root is excluded because it corresponds to a geodesic moving inward below the horizon and unable to reach the boundary. The larger root gives the physical HRT solution. Meanwhile, for sufficiently large $a$, the condition $B(\hat t)>0$ in \eqref{eq:geom-slack} is satisfied, ensuring that the symmetric Y-shaped network remains maximin optimal.

Expanding the HRT half-length in \eqref{eq:crossing-length} and the radial leg length in powers of $a^{-2}$ at fixed $\xi$, we obtain
\begin{align}
 \Delta(L_X/2)
 &=2\log\cosh\frac{\xi}{2}
 +\frac{1}{a^2}\left[
 \tanh^2\frac{\xi}{2}
 -\cot^2\theta\frac{\sinh^4(\xi/2)}{\cosh^2(\xi/2)}
 \right]+O_\xi(a^{-4}),\\
 \Delta L_{\rm leg}
 &=2\log\cosh\frac{\xi}{2}
 +\frac{1}{a^2}\tanh^2\frac{\xi}{2}
 +O_\xi(a^{-4}).
\end{align}
The two length increments coincide at leading order and first differ at order $a^{-2}$. Using $3\cot^2\theta=1$ for three equal arcs, the genuine subtraction yields
\begin{equation}
 4G_N\Delta GM^{(3)}
 =\frac{\sinh^4(\xi/2)}{a^2\cosh^2(\xi/2)}
 +O_\xi(a^{-4}).
 \label{eq:gm-fixed-thermal-time}
\end{equation}
Thus, on the thermal time scale $t\sim T_f^{-1}$, the leading geometric contributions cancel, leaving an $a^{-2}$-suppressed GM response. This expansion is valid for fixed positive $\xi$ but is not uniform as $\xi$ grows with $a$.

\paragraph{Macroscopic scaling before ordinary entanglement saturation.}
We now consider the macroscopic time scale $t\sim\ell$, taking $a\to\infty$ at fixed $\tilde t=\hat t/\theta$. To determine the leading extensive contributions to the ordinary HRT length and the Steiner network length, we establish matching lower and upper bounds.

\begin{figure}[htbp]
 \centering
 \includegraphics[width=0.75\linewidth]{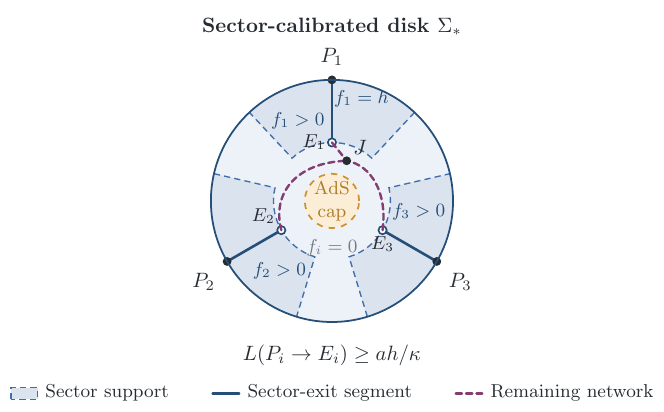}
 \caption{Sector calibration for the macroscopic lower bound. The achronal comparison disk $\Sigma_*$ contains three disjoint sectors associated with the boundary anchors $P_i$. Each network segment connecting $P_i$ to its first sector-exit point $E_i$ pays a length cost of at least $ah/\kappa$ before UV subtraction. The disjointness of the sectors ensures that these length costs are additive.}
 \label{fig:sector-calibration}
\end{figure}

For the lower bounds, we construct an achronal disk with three disjoint boundary sectors, as illustrated in Fig.~\ref{fig:sector-calibration}. For $0<h<\min(\hat t,\theta)$, we introduce
\begin{equation}
 f_i^0(v,\phi)=\min\left\{(v-d_0)_+,[h-(d_{S^1}(\phi,\phi_i)-\eta)_+]_+\right\},
\end{equation}
where $d_{S^1}$ denotes the angular distance on the circle, and $\eta,d_0>0$ are sufficiently small. After smoothing, the resulting calibration functions $f_i$ have disjoint angular supports, equal $h$ near their respective boundary anchors, vanish outside their sectors and near the shell, and satisfy $|f_{i,v}|+|f_{i,\phi}|=|\partial_v f_i|+|\partial_\phi f_i|\leq1$.
The comparison disk is constructed by choosing an interior graph $r=a\sqrt z$, where
\begin{equation}
 z=\frac{Q}{P+Q},\qquad
 P=\sum_i\sqrt{f_{i,v}^2+\epsilon^2},\qquad
 Q=\sum_i\sqrt{f_{i,\phi}^2+\epsilon^2},
\end{equation}
with $\epsilon>0$ a small regularization parameter. The induced metric takes the leading-order form
\begin{equation}
 \frac{ds_\Sigma^2}{a^2}=(1-z)dv^2+z\,d\phi^2+O(a^{-1}).
\end{equation}
Joining the interior graph to the static exterior and the vacuum cap gives a complete achronal disk on which the calibration functions satisfy
\begin{equation}
 |\nabla_\Sigma(af_i)|\leq\kappa,\qquad
 \kappa=\sqrt{1+6\epsilon}+O(a^{-1}).
\end{equation}
Consequently, any path connecting a boundary anchor to the exterior of its sector must incur a length cost of at least
\begin{equation}
 L\geq\frac{a|\Delta f_i|}{\kappa}=\frac{ah}{\kappa},
\end{equation}
before UV subtraction. Since the sectors are disjoint, these length costs are additive. An ordinary HRT curve must leave two sectors, while a tripartite Steiner network must leave all three. Accounting for the subleading UV subtraction, taking $a\to\infty$, followed by $\epsilon\to0$ and letting $h$ approach $\min(\hat t,\theta)$ from below, we obtain
\begin{equation}
 \begin{aligned}
 \liminf_{a\to\infty}\frac{\Gamma_{\rm mm}(\theta\tilde t)}{a\theta}
 &\geq3\min(\tilde t,1),\qquad\qquad
 \liminf_{a\to\infty}\frac{L_X(\theta\tilde t)}{a\theta}
 \geq2\min(\tilde t,1).
 \end{aligned}
 \label{eq:geo-gm-scaled-sectors}
\end{equation}

For the upper bounds, we use the radial length comparison established in App.~\ref{app:radial-dynamics}, according to which each radial section connecting a boundary anchor to the regular center on any admissible disk $\Sigma$ has length at most $L_{\rm leg}$. By joining three radial sections at the center, we obtain a trial tripartite network, while joining two radial sections gives a trial curve for ordinary entanglement entropy. Applying the corresponding maximin prescriptions yields
\begin{equation}
 \Gamma_{\rm mm}\leq3L_{\rm leg},\qquad L_X\leq2L_{\rm leg}.
\end{equation}
At fixed $\tilde t>0$, the radial leg length satisfies
\begin{equation}
 \lim_{a\to\infty}\frac{L_{\rm leg}(\theta\tilde t)}{a\theta}
 =\lim_{a\to\infty}\frac{\log F_Y(\theta\tilde t)}{a\theta}
 =\tilde t.
\end{equation}
The lower and upper bounds therefore coincide for $0\leq\tilde t\leq1$. Together with the exact saturation of ordinary entanglement entropy at $\tilde t=1$, this yields
\begin{equation}
 \begin{aligned}
 \lim_{a\to\infty}\frac{L_X(\theta\tilde t)}{a\theta}
 &=2\min(\tilde t,1),\qquad \tilde t\geq0,\\
 \lim_{a\to\infty}\frac{\Gamma_{\rm mm}(\theta\tilde t)}{a\theta}
 &=3\tilde t,\qquad 0\leq\tilde t\leq1.
 \end{aligned}
\end{equation}
Using $4G_Ns_{\rm th}\ell=a\theta$ and defining $\Delta S_X(t)=S_X(t)-S_X(0)$, we obtain the leading extensive contribution to ordinary entanglement entropy,
\begin{equation}
 \lim_{a\to\infty}\frac{\Delta S_X(\ell\tilde t)}{s_{\rm th}\ell}
 =2\min(\tilde t,1),\qquad \tilde t\geq0.
\end{equation}
Ordinary entanglement entropy thus grows linearly in time at leading extensive order and saturates at $\Delta S_X=2s_{\rm th}\ell+o(s_{\rm th}\ell)$. In contrast, the leading extensive contributions to the two geometric lengths cancel in the genuine subtraction,
\begin{equation}
 4G_N GM^{(3)}
 =\Gamma_{\rm mm}-\frac32L_X=o(a),
 \qquad 0\leq\tilde t\leq1.
\end{equation}
These results establish \eqref{eq:ordinary-macroscopic-time} and \eqref{eq:gm-pre-saturation-scaling}.

\begin{figure}[htbp]
 \centering
 \includegraphics[width=0.96\linewidth]{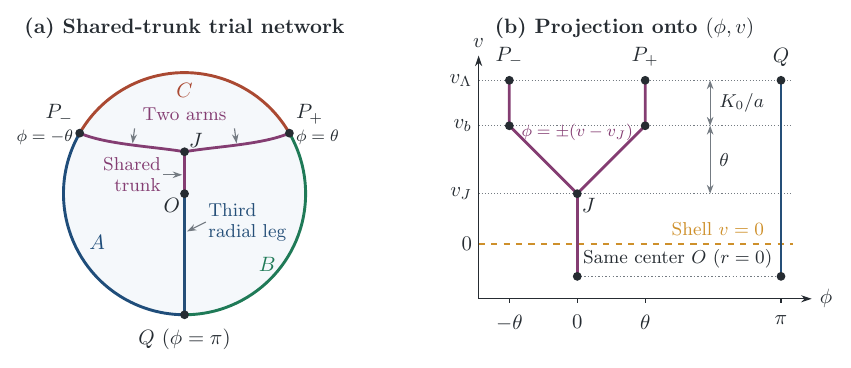}
 \caption{Trial network used to establish the upper bound on the maximin length at macroscopic times. (a) Two arms connecting $P_-$ and $P_+$ share a radial trunk from the center $O$ to the junction $J$, while the third leg connects $O$ to $Q$. (b) Projection of the trial network onto the $(\phi,v)$ plane. The two arms follow $\phi=\pm(v-v_J)$ between $v_J$ and $v_b$, before continuing radially to the boundary anchors.}
 \label{fig:shared-trunk}
\end{figure}

\paragraph{Shared-trunk upper bound after ordinary entanglement saturation.}
For $\tilde t>1$, we construct a trial network on any admissible disk by allowing two arms to share a common radial trunk, as illustrated in Fig.~\ref{fig:shared-trunk}. Set $K_0=\log3$, $v_b=v_\Lambda-K_0/a$ and $v_J=v_b-\theta>0$, where $v_\Lambda\to\hat t$ is the cutoff time. The trial network consists of a radial leg at $\phi=\pi$, a radial trunk at $\phi=0$ extending from the center to $v_J$, and two arms extending from the junction $(v_J,\phi=0)$ along opposite angular directions, following $\phi=\pm(v-v_J)$ for $v_J\leq v\leq v_b$. At $v=v_b$, the two arms reach $\phi=\pm\theta$, respectively, and then extend radially at fixed $\phi$ to their corresponding boundary anchors.

On each surface $\phi=\Phi(v)$, the induced two-dimensional metric is $2\,dv\,dr+H\,dv^2$, where $H=-f+r^2\Phi'^2$. Writing $p=dv/d\lambda$ and $q=dr/d\lambda$, the outward orientation gives $p\geq0$ by the argument in App.~\ref{app:radial-dynamics}. Since $|\Phi'|\leq1$, we have $H\leq a^2$ in the BTZ region. The length density therefore satisfies
\begin{equation}
 \sqrt{p(2q+Hp)}\leq ap+q/a,
 \label{eq:gm-scale-path-bound}
\end{equation}
as the right-hand side is nonnegative and its square exceeds $p(2q+a^2p)$ by $q^2/a^2$.

Let $s$ and $r_J$ denote the radii of the trunk at the shell and the junction, respectively. Integrating \eqref{eq:gm-scale-path-bound} gives the trunk length bound
\begin{equation}
 L_{\rm trunk}\leq\operatorname{arsinh}s+av_J+(r_J-s)/a.
\end{equation}
At $v_b$, each arm lies at $r_b\leq2a$, since otherwise the remaining advanced time $K_0/a$ would exceed $\int_{r_b}^{\Lambda}2\,dr/(r^2-a^2)$. Applying \eqref{eq:gm-scale-path-bound} until the arm reaches $r=2a$, and bounding the remaining length by the static radial length, gives
\begin{equation}
 L_{{\rm arm},i}\leq a\theta+K_0+(2a-r_J)/a-\log a-\operatorname{arcosh}2
\end{equation}
after UV subtraction. Combining the two arms with their shared trunk, and using $\sup_{s\geq0}(\operatorname{arsinh}s-s/a)=O(\log a)$, yields
\begin{equation}
 L_{\rm trunk}+\sum_{i=1}^2L_{{\rm arm},i}\leq a(\hat t+\theta)+O(\log a).
\end{equation}
The remaining radial leg contributes at most $\log F_Y(\hat t)=a\hat t+O(1)$. Since this trial construction applies to every admissible disk, we obtain $\Gamma_{\rm mm}\leq a(2\hat t+\theta)+O(\log a)$. Combining this with the global upper bound $\Gamma_{\rm mm}\leq\Gamma_\infty$ established in App.~\ref{app:geometric-bounds}, where $\Gamma_\infty=4a\theta+o(a)$ follows from the static Steiner length derived in App.~\ref{app:gm-saturation}, gives
\begin{equation}
 \limsup_{a\to\infty}\frac{\Gamma_{\rm mm}(\theta\tilde t)}{a\theta}
 \leq\min(4,2\tilde t+1),\qquad \tilde t>1.
 \label{eq:geo-gm-scaled-upper}
\end{equation}

\paragraph{Graded-disk lower bound after ordinary entanglement saturation.}

\begin{figure}[h!]
 \centering
 \includegraphics[width=0.98\linewidth]{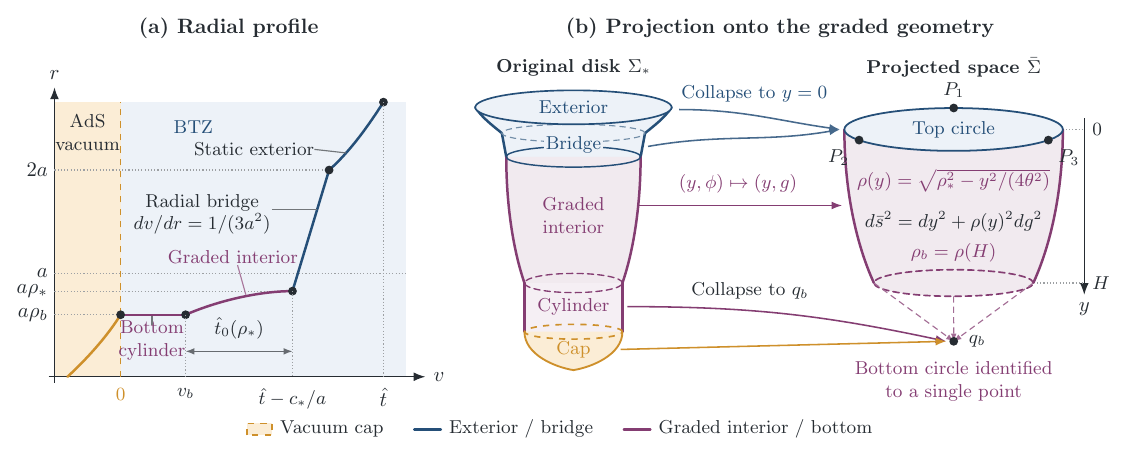}
 \caption{Graded-disk construction for the macroscopic lower bound after ordinary entanglement saturation. (a) Radial profile of the achronal comparison disk in Eddington--Finkelstein coordinates. The static BTZ exterior is connected through a radial bridge to the graded interior, followed by a constant-radius cylinder and a vacuum cap. (b) Geometric projection of the comparison disk. The exterior and radial bridge are projected onto the top circle at $y=0$, while the graded interior retains its radial profile with the compressed angular coordinate $g$. The bottom cylinder and vacuum cap are collapsed to a single point at $y=H$. The resulting projected geometry provides a lower bound on the network length.}
 \label{fig:graded-disk}
\end{figure}

To complement the upper bound obtained above, we construct an achronal comparison disk with a graded interior geometry, as illustrated in Fig.~\ref{fig:graded-disk}. Starting from the boundary, we follow the constant-time BTZ slice down to $r=2a$ and then enter the black hole interior through a radial bridge satisfying $dv/dr=1/(3a^2)$. The bridge terminates at $r=a\rho_*$, with $0<\rho_*<1$, at advanced time $v=\hat t-c_*/a$, where $c_*=\operatorname{artanh}(1/2)+(2-\rho_*)/3$.

We parametrize the graded interior by a depth coordinate $y$, with $y=0$ at the inner end of the radial bridge and $y=H$ at the bottom of the graded region. The radial profile is chosen as
\begin{equation}
 r=a\rho(y),\qquad
 \rho(y)=\sqrt{\rho_*^2-\frac{y^2}{4\theta^2}},
 \qquad 0\leq y\leq H,
 \qquad H=\frac{26}{19}\theta\rho_*.
 \label{eq:gm-scale-graded-profile}
\end{equation}
As $y$ increases, the dimensionless radius decreases continuously from $\rho(0)=\rho_*$ to $\rho(H)=\rho_b=8\sqrt3\rho_*/19$. We choose the advanced-time profile to satisfy
\begin{equation}
 dv=-\frac{dy}{\sqrt{1-\rho(y)^2}},
\end{equation}
so that the leading-order induced metric in the graded interior is $ds_\Sigma^2/a^2=dy^2+\rho(y)^2d\phi^2+O(a^{-1})$. The advanced-time interval required to traverse the graded interior from $y=0$ to $y=H$ is therefore
\begin{equation}
 \hat t_0(\rho_*)=\int_0^H\frac{dy}{\sqrt{1-\rho(y)^2}}
 =2\theta\operatorname{arsinh}
 \left(\frac{13\rho_*}{19\sqrt{1-\rho_*^2}}\right).
 \label{eq:gm-scale-graded-duration}
\end{equation}
Including the advanced-time interval $c_*/a$ required by the static exterior and radial bridge, this construction is possible whenever $\hat t\geq\hat t_0(\rho_*)+c_*/a$. We use the remaining advanced-time interval to extend the disk at constant radius $r=a\rho_b$ to the shell at $v=0$, and then close it with a vacuum cap, as illustrated in Fig.~\ref{fig:graded-disk}(a). The completed disk is achronal by the argument in App.~\ref{app:geometric-bounds}.

To establish a lower bound on the network length, we introduce a compressed angular coordinate $g$ by collapsing the angular neighborhoods $|\phi-\phi_i|<\alpha$, with $\alpha=1/a$. After factoring out the overall scale $a$, the interior network lengths are bounded from below by their projected lengths in the metric
\begin{equation}
 d\bar s^2=dy^2+\rho(y)^2dg^2.
\end{equation}
The exterior and radial bridge are projected onto the top circle, while the bottom cylinder and vacuum cap are collapsed to a point. The three disjoint UV prefixes are accounted for separately.

We distinguish two classes of projected networks according to whether they reach the bottom of the graded interior. For a network that avoids the bottom, its total angular variation is at least $4(\theta-\alpha)$, while its total radial variation is at least $2y_m$, where $y_m$ is the maximal depth reached by the network. Combining these two contributions gives
\begin{equation}
 \bar L_{\rm tree}\geq
 \sqrt{4y_m^2+16(\theta-\alpha)^2\rho(y_m)^2}
 \geq4(\theta-\alpha)\rho_*.
\end{equation}
The chosen radial profile ensures that the reduction in angular length at greater depth is compensated by the additional radial length cost. For a network that reaches the bottom, the radial excursions provide an additional length cost. If the junction lies at the bottom or at least two legs visit it, the length is bounded below by $3H$. If only one leg reaches the bottom, the combined radial and angular contributions give a lower bound of $2H+\sqrt3(\theta-\alpha)\rho_b$. Our choice of $H$ and $\rho_b$ ensures that
\begin{equation}
 \bar L_{\rm tree}\geq
 \min\left\{3H,\,2H+\sqrt3(\theta-\alpha)\rho_b\right\}
 \geq4(\theta-\alpha)\rho_*.
\end{equation}
Thus, both classes of networks satisfy the same lower bound.

Restoring the overall scale $a$ and including the subleading UV contributions, the maximin prescription gives
\begin{equation}
 \frac{\Gamma_{\rm mm}(\hat t)}a
 \geq4(\theta-a^{-1})\rho_*
 -\frac{3(\log a+\operatorname{arcosh}2)}a,
 \qquad \hat t\geq\hat t_0(\rho_*)+c_*/a.
 \label{eq:gm-scale-graded-finite}
\end{equation}
Taking $a\to\infty$ at fixed $\tilde t$, followed by letting $\hat t_0(\rho_*)$ approach $\theta\tilde t$ from below, and inverting \eqref{eq:gm-scale-graded-duration}, we obtain the continuous lower bound
\begin{equation}
 \liminf_{a\to\infty}\frac{\Gamma_{\rm mm}(\theta\tilde t)}{a\theta}
 \geq\frac{4\sinh(\tilde t/2)}
 {\sqrt{\sinh^2(\tilde t/2)+(13/19)^2}}
 =B_{\rm gr}(\tilde t).
 \label{eq:app-gm-scaled-graded}
\end{equation}
For $\tilde t>1$, the ordinary entropy contribution to the genuine subtraction is $3a\theta+o(a)$. Combining the graded-disk and sector lower bounds with the shared-trunk and static upper bounds, we obtain
\begin{equation}
 \max\{0,B_{\rm gr}(\tilde t)-3\}
 \leq\liminf_{a\to\infty}G_a(\tilde t)
 \leq\limsup_{a\to\infty}G_a(\tilde t)
 \leq\min\{1,2(\tilde t-1)\},
\end{equation}
which reproduces \eqref{eq:geo-gm-scale-band}. Since $G_a(\infty)\to1$ and $\limsup_{a\to\infty}G_a(\tilde t) <1$ for $1<\tilde t<3/2$, GM cannot saturate at any fixed $\tilde t$ in this interval for sufficiently large $a$. Therefore,
\begin{equation}
 \liminf_{\ell\to\infty}\frac{t_{\rm GM}}{t_{\rm EE}}\geq\frac32,
\end{equation}
as stated in \eqref{eq:geo-gm-saturation-delay}.

\section{Four-party Steiner networks}
\label{app:four}

In this appendix, we derive the static values, the early-time expansion and the saturation bounds of four-party GM for four equal arcs.

\subsection{Static four-party genuine multi-entropy}
\label{app:four-static}

For four distinct cyclic regions, the interface network must contain a tree connecting all four boundary anchors. There are two possible noncrossing pairings, including the degenerate configuration in which the two junctions coincide~\cite{HarperTakayanagiTsuda}. For a fixed pairing, let $D_\perp$ denote the common perpendicular distance between the two geodesics joining the paired anchors, and let $u_1,u_2$ be the distances of the junctions from their respective geodesics. The excess length of the tree over the two geodesics is
\begin{equation}
 C(D_\perp)=
 \min_{\substack{u_1,u_2\geq0\\u_1+u_2\leq D_\perp}}
 \left[2\log\cosh u_1+2\log\cosh u_2+D_\perp-u_1-u_2\right].
 \label{eq:fourvertex}
\end{equation}
Here the first two terms are the excess lengths of the outer legs, while the remaining terms give the internal edge length. For four ordered ideal endpoints $x_1<x_2<x_3<x_4$, the common perpendicular distance for the pairing $(12)(34)$ is determined by the cross ratio
\begin{equation}
 \eta=\frac{(x_2-x_1)(x_4-x_3)}
 {(x_3-x_1)(x_4-x_2)},
 \qquad
 D_\perp=2\operatorname{arcosh}\frac{1}{\sqrt{\eta}}.
 \label{eq:four-pair-distance}
\end{equation}
For four equal arcs, using $x=\tan(\phi/2)$ in the AdS vacuum and $x=e^{a\phi}$ on the BTZ cover gives
\begin{equation}
 \eta=X^{-2},\qquad
 X=\begin{cases}
 \sqrt2 & \text{in the AdS vacuum},\\
 2\cosh(a\pi/4) & \text{in BTZ}.
 \end{cases}
\end{equation}
For four cyclically ordered boundary anchors $(1,2,3,4)$, the two noncrossing pairings $(12)(34)$ and $(14)(23)$ are degenerate in the AdS vacuum. In BTZ, additional angular winding cannot reduce the network length, so it suffices to consider four consecutive lifts with angular coordinates $(0,\pi/2,\pi,3\pi/2)$ in the hyperbolic cover. On these lifts, the pairing $(12)(34)$ minimizes the network length, with both pair-geodesics spanning an angular interval of $\pi/2$, whereas the pairing $(14)(23)$ involves angular intervals of $3\pi/2$ and $\pi/2$.

For the minimizing pairing in both geometries, $D_\perp=2\operatorname{arcosh}X>\log3$. By strict convexity and exchange symmetry, the minimum in \eqref{eq:fourvertex} lies in the interior of the constraint region and satisfies
\begin{equation}
 2\tanh u_1=2\tanh u_2=1,
 \qquad
 u_1=u_2=\frac12\log3,
\end{equation}
which is equivalent to the $2\pi/3$ junction-angle condition. The two junctions are thus separated by an internal edge of length $D_\perp-\log3$. Substituting the extremal values into \eqref{eq:fourvertex}, we obtain
\begin{equation}
 C(D_\perp)=D_\perp+4k-\log3,
 \qquad k=\log\frac{2}{\sqrt3}.
\end{equation}

Let $L_{\rm q}$ and $L_{\rm h}$ denote the quarter-circle and semicircle geodesic lengths in the corresponding static geometry. Using \eqref{eq:fourvertex} and the half-perimeter formula \eqref{eq:half-perimeter}, we obtain
\begin{equation}
 \begin{aligned}
 \Gamma_4&=2L_{\rm q}+D_\perp+4k-\log3,\\
 Y_{\rm adj}&=L_{\rm q}+\frac12 L_{\rm h}+3k,\\
 Y_{\rm opp}&=2L_{\rm q},
 \end{aligned}
 \label{eq:four-static-quarter}
\end{equation}
where $Y_{\rm adj}$ and $Y_{\rm opp}$ are the optimized lengths for adjacent and opposite mergers, respectively. Substituting these lengths together with $B_{22}=2L_{\rm h}+2L_{\rm q}$ into \eqref{eq:fourdefinition} at $\kappa=1/3$, we find that the genuine subtraction exactly cancels the four outer legs, leaving the internal edge length in \eqref{eq:fourequalend},
\begin{equation}
 \widehat G_*=\Gamma_4-\frac13(4Y_{\rm adj}+2Y_{\rm opp})+\frac13 B_{22}=D_\perp-\log3.
\end{equation}

\subsection{Early-time expansion}
\label{app:four-early-time}

At early times, the shell intersects only the outer legs of the network. We first evaluate their length increments on the rotationally symmetric reference disk constructed from the radial solution of App.~\ref{app:radial-dynamics}. Its induced metric is
\begin{equation}
 d\ell^2=\frac{dr^2}{f_{\rm ref}(r)}+r^2d\phi^2,
 \qquad
 f_{\rm ref}(r)=
 \begin{cases}
 1+r^2,&r<r_s,\\
 1+r^2-\mu+e^2,&r>r_s,
 \end{cases}
 \label{eq:four-ref-disk}
\end{equation}
where $r_s$ is the shell-crossing radius of the reference radial geodesic, and $e$ is its conserved Killing momentum in the BTZ region, satisfying
\begin{equation}
 e=\frac{\mu}{2\sqrt{1+r_s^2}},
 \qquad r_s^{-1}=\hat t+O_a(\hat t^3).
\end{equation}

For a unit-speed leg with angular momentum $J=r^2d\phi/d\ell$, define
\begin{equation}
 H(r)=\frac{1}{\sqrt{f_{\rm ref}(r)}}-\frac{1}{\sqrt{1+r^2}},
 \qquad
 A(\hat t)=\int_{r_s}^{\infty}H(r)\,dr=\log F_Y(\hat t).
\end{equation}
For each outer leg $i$, comparing with the vacuum leg leaving the same junction with the same angular momentum $J_i$, the changes in the endpoint angle and the tail length are
\begin{equation}
 \begin{aligned}
 \delta\phi_i
 &=\int_{r_s}^{\infty}
 \frac{J_iH(r)}{r^2\sqrt{1-J_i^2/r^2}}\,dr
 =\frac{\mu J_i}{8r_s^4}+O_a(r_s^{-6}),\\
 \delta\ell_{i,\rm tail}
 &=\int_{r_s}^{\infty}
 \frac{H(r)}{\sqrt{1-J_i^2/r^2}}\,dr
 =A(\hat t)+\frac{\mu J_i^2}{16r_s^4}+O_a(r_s^{-6}).
 \end{aligned}
 \label{eq:four-tail}
\end{equation}
Keeping the boundary anchor fixed introduces an additional length correction $-J_{i,0}\delta\phi_i$, where $J_{i,0}=\partial_{\phi_i}\ell_{i,\rm vac}$ is the vacuum angular momentum of the $i$-th leg. Evaluating the response at $J_i=J_{i,0}$, we obtain the length increment of each outer leg,
\begin{equation}
 \Delta\ell_{i,\rm ref}=\delta\ell_{i,\rm tail}-J_{i,0}\delta\phi_i
 =A(\hat t)-\frac{\mu J_{i,0}^2}{16}\hat t^4+O_a(\hat t^6).
 \label{eq:four-leg-increment}
\end{equation}
The $O(\hat t^4)$ junction displacement affects the optimized length only at $O(\hat t^8)$ by stationarity of the vacuum network. Summing over all boundary ends, we obtain the total length increment of a geometric network $\mathcal N$ on the reference disk,
\begin{equation}
 \Delta\Gamma_{\mathcal N}^{\rm ref}
 =N_{\rm end}A(\hat t)
 -\frac{\mu\hat t^4}{16}
 \sum_{i=1}^{N_{\rm end}}J_{i,0}^2
 +O_a(\hat t^6),
 \label{eq:four-network-increment}
\end{equation}
where $N_{\rm end}$ is the number of boundary ends. The network response thus consists of a universal radial contribution and a geometry-dependent quartic contribution determined by the vacuum angular momenta.

We next show that the maximin optimization does not modify the quartic term. Let $\Gamma_4^{\rm ref}$ denote the minimum on the reference disk. The lower bound $\Gamma_4\geq\Gamma_4^{\rm ref}$ follows directly from the maximin definition. To establish the upper bound, we project the reference network onto an arbitrary admissible disk along the timelike normals, preserving its connectivity. In the normal coordinates $(\tau,\sigma,\phi)$, the metric takes the form
\begin{equation}
 ds^2=-d\tau^2+\cos^2\tau\,d\sigma^2+r(\tau,\sigma)^2d\phi^2.
\end{equation}
Writing $r_0=r(0,\sigma)$ and $e_0=-\partial_\tau r(0,\sigma)$, the radial equation and $M'(v)\geq0$ imply
\begin{equation}
 r(\tau,\sigma)\leq r_0\cos\tau-e_0\sin\tau,
 \qquad |\tau|<\pi/2,
\end{equation}
where $e_0=0$ inside the shell and $e_0=e$ outside. For a unit reference tangent with squared angular component $\beta=J^2/r_0^2$, the lifted length satisfies
\begin{equation}
 \left(\frac{d\ell_{\rm lift}}{d\ell_{\rm ref}}\right)^2\leq (1-\beta)\cos^2\tau
 +\beta\left(\cos\tau-\frac{e_0}{r_0}\sin\tau\right)^2\leq 1+\frac{\beta^2(e_0/r_0)^2}{1-\beta(e_0/r_0)^2}.
\end{equation}
The lift cannot increase the length inside the shell, while the total excess outside the shell is bounded by
\begin{equation}
 O_a\left(e^2\int_{r_s}^{\infty}r^{-7}\,dr\right)
 =O_a(\hat t^8),
\end{equation}
where the angular momenta remain bounded as the reference networks approach their vacuum configurations. Therefore,
\begin{equation}
 \Gamma_4^{\rm ref}\leq\Gamma_4
 \leq\Gamma_4^{\rm ref}+O_a(\hat t^8).
 \label{eq:four-ref-comparison}
\end{equation}
This establishes that the maximin optimization does not modify the quartic term. The same comparison applies to the merged tripartitions and ordinary bipartitions, so their length increments through quartic order are all given by \eqref{eq:four-network-increment}.

For a quarter-circle geodesic, $|J_{i,0}|=1$, while for a semicircle $J_{i,0}=0$. Differentiating the vacuum tripod half-perimeter gives the angular momenta $(-1/2,0,1/2)$ for an adjacent merger. For the four-terminal tree, differentiating the two pair-geodesic lengths and the common perpendicular distance in \eqref{eq:four-pair-distance} gives $|J_{i,0}|=1-1/\sqrt2$ for each outer leg. The multiplicities and the geometric quantities entering \eqref{eq:four-network-increment} are summarized below:
\begin{equation}
 \setlength{\arraycolsep}{6pt}
 \renewcommand{\arraystretch}{1.15}
 \begin{array}{c|cccc}
 &\Gamma_4&Y_{\rm adj}&Y_{\rm opp}&B_{22}\\ \hline
 \text{multiplicity}&1&4&2&1\\
 N_{\rm end}&4&3&4&8\\
 \sum_i J_{i,0}^2&6-4\sqrt2&1/2&4&4
 \end{array}.
\end{equation}
Substituting these geometric data into the genuine combination at $\kappa=1/3$, the universal radial contribution is determined by the weighted sum of the numbers of boundary ends,
\begin{equation}
 \left[4-\frac13(4\times3+2\times4)+\frac83\right]A(\hat t)=0.
\end{equation}
The universal radial contribution thus cancels exactly, and the leading response is entirely determined by the geometry-dependent quartic contribution,
\begin{equation}
 \Delta\widehat G_*
 =\frac{\mu(\sqrt2-1)}{4}\hat t^4+O_a(\hat t^6),
\end{equation}
which establishes \eqref{eq:four-early-main}.

\subsection{Saturation bounds}
\label{app:four-deficit}

For each merged tripartition $X:Y:Z$, we assume that its three HRT lengths can be realized on a common stable disk. Since each interface enters two perimeters, the maximin length satisfies
\begin{equation}
 2Y_{ij}\geq L_X+L_Y+L_Z.
\end{equation}
Summing over the six mergers, each single-arc entropy occurs three times and each balanced bipartition occurs twice. Hence
\begin{equation}
 2\sum_{i<j}Y_{ij}\geq3B_{31}+2B_{22}.
\end{equation}
Substituting this inequality into \eqref{eq:fourdefinition} at $\kappa=1/3$ gives
\begin{equation}
 \widehat G_*\leq\Gamma_4-\frac12 B_{31}.
 \label{eq:four-perimeter-main}
\end{equation}

Four radial sections meeting at the regular center provide an admissible trial network on every disk. The radial comparison of App.~\ref{app:radial-dynamics} therefore gives
\begin{equation}
 \Gamma_4(\hat t)\leq4\log F_Y(\hat t).
\end{equation}
For $\hat t\geq\pi/4$, the four single-arc entropies have saturated, so $B_{31}=4L_{\rm q}$. Consequently,
\begin{equation}
 \widehat G_*(\infty)-\widehat G_*(\hat t)
 \geq\widehat G_*(\infty)-4\log F_Y(\hat t)+2L_{\rm q}.
\end{equation}
For $a=1/4$, using \eqref{eq:cap} and \eqref{eq:fourequalend}, we find
\begin{equation}
 4\log F_Y(4/5)
 =4\log\left[1+17\sinh^2(1/10)\right]
 <\widehat G_*(\infty)+2L_{\rm q}.
\end{equation}
Since $F_Y(\hat t)$ is increasing, the saturation deficit is strictly positive throughout $\pi/4<\hat t\leq4/5$, establishing \eqref{eq:fourdeficit}.

\section{Entanglement wedge cross sections}
\label{app:relative-cuts}

For three equal arcs with $\theta=\pi/3$, we first derive the early-time expansion of the Markov gap. We then construct the radial cross section after the saturation of ordinary entanglement entropy, identify the contributions of the two shell crossings to its growth, and establish the interval over which it remains optimal against competing extremal cuts.

\subsection{Early-time expansion}
\label{app:gap-early}

In the vacuum, the perpendicular from $Q$ ends at the turning point of $\gamma_C$. Displacing its endpoint by a proper distance $\lambda$ along $\gamma_C$ increases the geodesic length by $\log\cosh\lambda$. Reflection symmetry ensures that the first variation with respect to $\lambda$ vanishes at the turning point throughout the evolution, while the positive second variation in the vacuum ensures that it remains a local minimum at sufficiently early times. The free endpoint therefore remains at the turning point on the stable branch continuous from the vacuum. At early times, the turning point lies in AdS with radial coordinate $r=J_C$. The endpoint variation $J_C=\partial_w L_{\rm HRT}(w,\hat t)|_{w=2\theta}$ and \eqref{eq:ordinary-short-time} give, with $J_0=\cot\theta$,
\begin{equation}
 J_C=J_0+\frac{\mu}{8}J_0(1+J_0^2)\hat t^4+O_a(\hat t^6).
\label{eq:gap-early-turning point}
\end{equation}
Thus, the free endpoint follows the turning point of $\gamma_C$, whose radial position first changes at fourth order.

Let $s$ and $s_Y$ denote the shell radii of $\gamma_C$ and the radial leg of App.~\ref{app:radial-dynamics}, respectively. In vacuum time $T=v-\arctan r$, the turning point of $\gamma_C$ and the center of the radial leg are located at $-\arctan s$ and $-\arctan s_Y$. Since $1/s$ and $1/s_Y$ agree through cubic order by \eqref{eq:hrt-root-matching} and \eqref{eq:geo-FY}, the time mismatch is $\delta T=O_a(\hat t^5)$. The first variation of the geodesic length with respect to the endpoint time is proportional to the vacuum Killing energy, which vanishes for the radial leg. The resulting length correction is therefore quadratic in $\delta T$ and does not affect the quartic expansion. Extending the radial leg through the center to the turning point of $\gamma_C$ then gives
\begin{equation}
 L_{\rm EW}=\log F_Y+\operatorname{arsinh}J_C+O_a(\hat t^6).
 \label{eq:gap-early-length}
\end{equation}

Using \eqref{eq:gap-early-turning point}, the early-time expansion of the cross section becomes
\begin{equation}
 \Delta L_{\rm EW}
 =\Delta\log F_Y
 +\frac{\mu}{8}J_0\sqrt{1+J_0^2}\,\hat t^4
 +O_a(\hat t^6),
\end{equation}
where $\Delta$ denotes the change relative to the vacuum. The first term describes the response of the boundary leg to the infalling shell, while the second arises from the displacement of the turning point of $\gamma_C$.

For three equal arcs, $\theta=\pi/3$ and $J_0=1/\sqrt{3}$. Substituting the early-time expansions of $F_Y$ and $L_C$ from \eqref{eq:gm-radial-early} and \eqref{eq:ordinary-short-time} into \eqref{eq:quantities}, we obtain
\begin{equation}
 4G_N\Delta h
 =2\Delta L_{\rm EW}-\Delta L_C
 =\frac{5\mu}{24}\hat t^4+O_a(\hat t^6).
 \label{eq:gap-early}
\end{equation}
The universal quadratic contributions of the boundary legs cancel in the Markov gap, leaving a quartic response that depends on the angular momentum of the HRT geodesic and the displacement of its turning point.

\subsection{Radial cross section and its optimality}
\label{app:relative-optimality}

Once the ordinary entropies have saturated, the subsequent evolution of the Markov gap is entirely governed by the EWCS. We first construct the radial extremal cut crossing the shell twice and derive its length and time derivative. We then establish its optimality against competing extremal cuts for $a=1/4$ and $\theta<\hat t<13/10$.

For $\hat t>\theta$, the turning point of $\gamma_C$ lies at $q=a\coth U$ and $v=\hat t-\theta$, with $U=a\theta$. On the radial branch crossing the shell twice, let $s_Q$ and $s_q$ denote the shell radii on the legs ending at $Q$ and the turning point, respectively. The vacuum diameter connecting the two shell crossings has length
\begin{equation}
 \eta=2\operatorname{arsinh}\sqrt{s_Qs_q},
 \qquad
 \nu=\tanh(\eta/2),
 \qquad
 \partial_{s_i}\eta=\frac{\nu}{s_i}.
 \label{eq:gap-diameter}
\end{equation}
The last derivative determines the momentum $p_r=\dot v$ at each crossing, with proper length oriented from the shell towards the corresponding endpoint.

On the two exterior legs, the variables $X_\pm=r\pm1/\dot v$ obey
\begin{equation}
 \frac{dX_\pm}{dv}=\frac{X_\pm^2-a^2}{2}.
\end{equation}
Denoting the shell values of $X_+$ by $x$ and $y$ on the legs ending at $Q$ and $q$, respectively, the matching condition \eqref{eq:gap-diameter} gives the corresponding values of $X_-$ as $-1/y$ and $-1/x$. The pole of $X_+$ at $Q$ determines $x$. On the other leg, evolving $X_-$ from the shell to the turning point and imposing $X_++X_-=2q$ determines $X_q=X_+(\hat t-\theta)$. Evolving $X_+$ back to the shell then fixes $y$. With $T=a\hat t$ and $\zeta=\tanh[(T-U)/2]$, we obtain
\begin{equation}
 \begin{gathered}
 x=a\coth(T/2),\qquad
 X_q=2q+\frac{1/x+a\zeta}{1+\zeta/(ax)},\qquad
 y=\frac{X_q+a\zeta}{1+X_q\zeta/a},\\
 2s_Q=x-1/y,\qquad
 2s_q=y-1/x,\qquad
 e^\eta=xy.
 \end{gathered}
 \label{eq:gap-hits}
\end{equation}

On each exterior leg, the embedding coordinate $X_B$ of \eqref{eq:hrt-embedding-components} evolves from the shell as $\cosh\sigma+\nu\sinh\sigma$. At the turning point, $X_B=A_0=\sinh T/\sinh U$. Subtracting the boundary divergence $\log(2\Lambda)$ only at $Q$, the lengths of the two exterior legs satisfy
\begin{equation}
 e^{L_Q}=\frac{\sinh T}{a(1+\nu)},
 \qquad
 e^{L_q}=\frac{A_0+\sqrt{A_0^2-1+\nu^2}}{1+\nu}.
 \label{eq:gap-exterior-legs}
\end{equation}
Combining \eqref{eq:gap-hits} and \eqref{eq:gap-exterior-legs}, the total renormalized length $L_{\rm rad}=L_Q+\eta+L_q$ becomes
\begin{equation}
 \begin{aligned}
 L_{\rm rad}(\hat t)
 &=\log\frac{N_+(\hat t)N_-(\hat t)}{2a^3\sinh U},\\
 N_\pm(\hat t)
 &=\mu\cosh(a\hat t\pm U/2)-(1-a^2)\cosh(U/2),
 \end{aligned}
 \label{eq:gap-radial-length}
\end{equation}
which reproduces \eqref{eq:geo-ew-closed}. Let $\hat t_c$ denote the first time at which $L_{\rm rad}(\hat t_c)=L_{\rm stat}$, as defined in \eqref{eq:gap-contact-main}. For $a=1/4$, we obtain $\hat t_c\simeq1.451$. Throughout the interval $\theta<\hat t\leq\hat t_c$, both shell radii exceed $a$. The axis crossing occurs at $v_{\rm axis}=-\arctan[2s_Qs_q/(s_Q+s_q)]$ and satisfies $v_{\rm axis}+\pi>\hat t+\theta$, placing the radial cut on the $AB$ side of $\gamma_C$.

To identify the origin of the growth of $L_{\rm rad}$, we vary $\hat t$ at fixed shifted coordinate $\bar v=v-\hat t$. In these coordinates, both $Q$ and $\gamma_C$ are stationary, and orthogonality removes the boundary contribution from sliding the free endpoint along $\gamma_C$. The only explicit time dependence of the metric is therefore contained in the mass step $M(\bar v+\hat t)$. The first variation of the extremal length gives
\begin{equation}
 \partial_{\hat t}L_{\rm rad}
 =\frac{\mu}{2}\int d\sigma\,\delta(v)\dot v^2.
\end{equation}
At each transverse shell crossing, the delta function supplies a Jacobian $1/|\dot v_i|$, leaving a positive contribution proportional to $|\dot v_i|$. By the endpoint variation of the vacuum diameter and the continuity of the radial momentum $p_r=\dot v$ across the shell, \eqref{eq:gap-diameter} gives $|\dot v_i|=\partial_{s_i}\eta=\nu/s_i$. We therefore obtain
\begin{equation}
 \partial_{\hat t}L_{\rm rad}
 =\frac{\mu}{2}\sum_{i=Q,q}|\dot v_i|
 =\frac{\mu\nu}{2}\left(\frac{1}{s_Q}+\frac{1}{s_q}\right)>0.
 \label{eq:geo-gap-variation}
\end{equation}
Thus, although the two crossings have opposite signs of $\dot v$ along the oriented cross section, both contribute positively to its growth.

It remains to establish the optimality of the radial cut. Following the geometric comparison strategy used for tripartite GM, we classify the competing regular extremal cuts according to whether they enter the vacuum region. Any extremal cut lying entirely in BTZ is static and has length at least $L_{\rm stat}$. Since $L_{\rm rad}<L_{\rm stat}$ throughout the interval considered, such cuts cannot compete with the radial solution. For the remaining nonradial cuts crossing the shell twice, the shell matching conditions, orthogonality to $\gamma_C$, and the angular separation between the endpoints impose simultaneous constraints on the Killing energies in the static regions and the conserved angular momentum. Combining analytic bounds with interval arithmetic, we find that these constraints admit no nonradial solution for $a=1/4$ and $\theta<\hat t<13/10$. The radial cut is therefore the shortest regular extremal cut throughout this interval. Under the relative maximin assumptions of Sec.~\ref{sec:geo-thin-gap}, combining this optimality result with \eqref{eq:geo-gap-variation} gives
\begin{equation}
 L_{\rm EW}=L_{\rm rad},
 \qquad
 4G_N\partial_{\hat t}h
 =2\partial_{\hat t}L_{\rm rad}>0,
 \qquad
 \frac{\pi}{3}<\hat t<\frac{13}{10},
 \quad a=\frac14.
 \label{eq:gap-optimal-growth}
\end{equation}
This establishes \eqref{eq:geo-gap-window}: the Markov gap continues to grow after the mutual information has saturated, with its growth governed by the two shell crossings of the optimal cross section.

\bibliographystyle{JHEP}
\bibliography{references}

\end{document}